# SAGE: Synthetic Aging for a Grid Environment

Stephen J. Harris[1], Paolo Esquivel[2], and Paul Gasper[3]

1. Lawrence Berkeley National Lab, Berkeley, CA 94720
2. Private Consultant
3. National Lab of the Rockies, Boulder, CO 80401

## ABSTRACT

Long operating records for grid-scale batteries rarely include publicly available, validated measurements of health and performance. This shortage limits the data available to evaluate financial forecasts and train diagnostic models. We present SAGE, Synthetic Aging for a Grid Environment, which runs on a standard laptop and which supplies synthetic records by simulating hourly operation over the entire life (up to decades) of battery energy storage systems (BESS). All parameter values are given in an external configuration file. SAGE generates electricity prices with a daily price pattern that can be fixed or variable over the BESS lifetime, and it simulates how weather and imperfect forecasts affect charging decisions, temperature, degradation and revenue. SAGE uses one simulated battery to choose a charging schedule for the whole fleet. It updates that battery's condition as it ages and selects charging times either to minimize electricity costs alone or to account for both electricity costs and degradation. Each module in the fleet follows that schedule within its own physical limits, but manufacturing variability and temperature differences within a rack produce different histories under the same market conditions. We demonstrate SAGE with two example fleets of 1,000 modules, each module rated at 1 MW and 6.1 MWh, using calendar and cycling aging parameters from a published model for lithium iron phosphate cells. The fleets have the same module characteristics, prices and weather but use different rules to choose when to charge. With container air near 25 °C and retirement at 80% of initial energy capacity, degradation-aware charging increases mean simulated life from 13.4 to 14.4 years for our choice of parameters compared to price-only charging. The longer-lived fleet earns less revenue: mean operating revenue per service year falls from $40,900 to $37,200, and mean lifetime operating revenue falls from $549,000 to $536,000. Analogous paired comparisons can help assess other economic choices. For example, we compared heating, ventilation and air-conditioning units that keep container air within ±1.0 °C and ±2.2 °C of the setpoint in 99% of hours. The tighter unit adds 0.047 years of service and $1,700 of lifetime revenue per module, which an owner can compare with the additional cost of the equipment and the electricity it uses. SAGE documents details about battery operation, with and without configurable sensor noise, while computing lifetime and performance for large fleets.

Keywords: battery energy storage system; synthetic data generation; degradation modeling; state of health; grid-scale storage; verification

## 1. INTRODUCTION

Developing reliable controls, estimating battery health and managing fleets all require an understanding of how grid-scale battery energy storage systems (BESS) operate and degrade over many years[1-3], but the public records needed for that work remain limited[4-6]. We do not know of a public grid-scale record that spans a decade or more and provides a continuously known state of health.

For BESS operation, the relevant “capacity” is the energy the system can discharge, measured in kilowatt-hours, and this work uses that definition, with state of health as the remaining fraction of initial energy capacity. Charge capacity in ampere-hours alone, used by battery scientists, does not specify that energy[7, 8]. Figgener et al. report several years of home-storage measurements and estimate both charge capacity and energy capacity[6]. Dubarry et al. report three years of utility-system operation, including system energy-capacity tests in kilowatt-hours and estimates of module charge capacity in ampere-hours[9]. Aitio and Howey instead infer health from internal resistance, which is neither a charge capacity nor an energy capacity. Zhao et al. review methods for diagnosing battery health from field data, rather than providing a further dataset with a single capacity definition[6, 10, 11].

Synthetic data can help address this shortage of long-term data on state of health by supplying operating histories in which the simulated states and assumptions are known. Researchers can use these histories to repeat tests of algorithms, vary assumptions, and compare physical and financial performance[4, 12-14]. Existing synthetic data generators for power and energy applications[1, 13, 15, 16] provide inputs such as loads, network models, duty cycles and charging sessions. SAGE, Synthetic Aging for a Grid Environment, simulates prices, weather and forecasts and combines them with models of battery fleet operation and aging to generate operating histories over a battery's lifetime.

A synthetic history that covers a decade or more should also represent how the market changes during that time[17]. As generation around midday grows, prices tend to fall during those hours and can rise at other times, changing the daily price pattern over the battery's life[18]. Forecast errors can affect both revenue and degradation because charging and discharging decisions determine the battery's exposure to temperature and state of charge. Since operators forecast the daily price pattern from historical data, their forecasts can lag the changes[19].

SAGE runs on a standard laptop, and users specify parameter values in an external configuration file. SAGE uses one simulated battery to choose a charging schedule for the whole fleet and updates that battery's condition as it ages. It selects charging times either to minimize electricity costs alone or to account for both electricity costs and degradation. Each module in the fleet follows the shared schedule within its own capacity, efficiency and temperature limits. Manufacturing variability and differences in rack position allow nominally identical modules to age differently even though they receive the same operating commands.

We describe SAGE's equations and numerical implementation, then compare two example fleets that differ only in their charging rule. This comparison examines how accounting for degradation changes service life, delivered energy and operating revenue. Both fleets use a fixed daily price pattern that is the same in every simulated year; the evolving price model of Section 2.4 is not used in any reported result. We also compare the modeled conditions with published field records to establish what further evidence validation would require. A companion paper[20] examines how the results depend on parameter choices and price structure.

## 1.1 Literature Review

Synthetic data generators in energy applications range from tools that reproduce the electrical conditions imposed on a system to models that supplement measured operating records[4, 14-16, 21-23].

Much of this work concerns electrical loads and network connections used to test power flow algorithms. Krishnan et al.[13], for example, used statistical measures to check whether synthetic distribution feeders reproduce the complexity of real utility networks. Lahariya et al.[15] generated electric vehicle charging sessions from measured patterns, using an exponential distribution for the times between arrivals and Gaussian mixture models for connection durations and required energy. Synthetic load and price histories support tests of power flow and storage operation[13, 24]. To study aging, these operating histories must be coupled to a model of how battery condition changes with use[17, 25, 26].

Recorded or simulated operation can provide the charging and discharging patterns for these tests. Moy et al.[1] used K-means clustering and principal component analysis to construct representative duty cycles from simulated peak shaving dispatches, retaining the frequency content and power variability of those dispatches. Moy and Onori later calculated a cost-optimal dispatch from recorded power-system data and converted it into duty cycles for laboratory tests of second-life cells, which are cells retired from vehicles and reused for grid storage[27]. Cells aged first on a driving profile and then on those grid duty cycles form a public dataset[28]. Repeating such a duty cycle fixes each hourly power command before simulation. Calculating a schedule from a price forecast instead allows operation to change with the market and forecast quality.

Generative adversarial networks and variational autoencoders can also generate load profiles and battery trajectories[16, 29]. Predictions outside the conditions represented in the training or calibration data require additional justification. Physical constraints can restrict model behavior, but do not by themselves establish accuracy under new conditions[22, 29]. That accuracy matters when the generated histories are used to optimize operation with degradation in mind or to plan over many years[30]. This limitation also applies to SAGE's use of laboratory aging models to simulate years of grid operation.

Laboratory experiments usually test individual cells at constant current and within a fixed state-of-charge window, sometimes with poorly controlled cell temperature. Since these protocols do not reproduce the operating conditions and dispatch variability of grid storage[9, 31], comparisons of laboratory and field aging must recognize these differences[9, 32].

Even under common operating conditions, batteries do not all age alike. Manufacturing variability[33, 34], temperature gradients[2, 35] and differences in operating history give a fleet a distribution of degradation trajectories and lifetimes[2, 36-39]. Harris et al.[40], for example, tested 24 nominally identical commercial pouch cells with one cycling protocol. After almost 600 cycles, the cells retained between 45 and 85% of their initial capacity, and their charge-capacity curves had crossed repeatedly, making life difficult to predict by extrapolating those curves. Baumhöfer et al. found analogous behavior[41]. In field installations, temperature gradients can reach 9 degrees Celsius[42], capacity differences can widen over time[9], and repair and replacement histories can add further differences among modules[9].

Differences among modules and interactions among connected cells are distinct modeling problems. Connecting cells changes how each one ages[43-45], and tests on identical cells can miss the limits that weaker cells impose on a pack[2, 5, 30, 38, 46]. Piombo et al. tested modules of four parallel cells under 54 combinations of interconnection resistance, temperature, chemistry and cell age[47]. Interconnection resistance contributed most to differences in cell performance, while adding an aged cell made a module less balanced. Fasolato et al. used those measurements to build an electrochemical model of the modules[38]. Because fade and lifetime depend nonlinearly on operating conditions, a cell at the average condition need not reproduce the population mean or describe the distribution of retirement times[5]. SAGE represents variation among modules, but does not analyze interactions among cells within a module.

Graner et al.[48, 49] represented a residential storage system using two cells exposed to different operating conditions. They trained probabilistic models on published cell-aging data to predict distributions of state of health and time to a chosen threshold. The two cells were exposed to the lowest and highest recorded current and temperature, assuming equal current among parallel cells. All three available field capacity measurements fell within the reported intervals. In the first of these studies, the two mean predictions differed by 1.4 percentage points of state of health at the end of the record and by about 230 days in the time to 90% state of health. This approach bounds the effect of the recorded operating conditions without modeling the pack's individual cells.

Synthetic data also let researchers specify the underlying degradation when developing and testing health estimators with limited measured records[10, 12]. Dubarry et al. tested an estimator against experimental cells and additional synthetic degradation cases[50]. Their thermodynamic model combines loss of lithium inventory with loss of active material at each electrode. Kinetic effects and blended electrodes require additional parameters. The method was later extended to large synthetic training sets for machine-learning diagnosis across several chemistries[12], allowing tests over a broad range of modeled cases with less dependence on any one aging protocol.

Studies of grid-scale storage valuation and operation must also account for uncertain electricity prices[51, 52]. They use operating rules, deterministic optimization, stochastic programming, model predictive control and reinforcement learning[19, 53-58] to optimize participation in markets such as energy trading, balancing and ancillary services[25, 59-61].

The forecasts used in these decisions include machine-learning price prediction, while multi-agent reinforcement learning is used for adaptive bidding[53, 62-65]. A stationary price process represents uncertainty within a fixed statistical structure[66], to which forecast noise and bias can be added. Studies of changing markets report that growing photovoltaic generation lowers prices around midday[18, 67]. Forecast accuracy can change as the daily price pattern changes[66].

Operating decisions also affect battery condition, so many storage valuation studies include degradation and physical operating constraints[19, 51, 61]. Their aging models range from detailed electrochemical descriptions based on laboratory measurements to simpler formulations of the main effects of temperature, state of charge, throughput and operating history[2, 68, 69]. Many of these models predict only the loss of charge capacity, although the operating decisions that remain feasible over many years depend on usable energy and power. SAGE uses the empirical model of Gasper et al.[70] for a commercial lithium iron phosphate cell. It combines calendar loss, long-term cycling loss and a break-in term, and its coefficients were fitted to the aging data of Naumann et al.[71], [72]. It also describes only charge capacity, and Section 2.9 states how SAGE applies it to energy capacity. Its fitted coefficients are public in the authors' BLAST-Lite code[73], and a linearized form of the model has been used to include degradation costs in storage optimization[74].

Some studies account for this decline by including a semi-empirical aging penalty in the economic objective of mixed-integer linear programming or rolling-horizon optimization[17, 19, 51, 75]. Movahedi et al.[76] expressed the tradeoff in vehicle-to-grid services as "extra throughput versus days lost": whether the additional service is worthwhile depends on which aging mechanism dominates. In these coupled models, physical degradation, market changes and forecast errors can all affect performance, making their separate effects difficult to identify.

Long-term storage contracts also require assumptions about operation. In a recorded interview, the chief executive of Jupiter Power identified capacity testing, cycling rights and degradation as issues in these contracts, and explained that pricing them requires assumptions about dispatch operation and duty cycle[77].

SAGE's purpose is to provide controlled operating histories for comparing diagnostic methods, economic assumptions and operating choices under explicitly stated assumptions.

# 2. METHODS

## 2.1 Design Philosophy

*2.1.1 Scheduling and physical execution.* SAGE uses a separate simulated reference battery to choose one charge and discharge schedule for the fleet. The reference battery has nominal manufacturing quality and a mean rack position, and it remains the planning reference throughout the simulation. Its state of charge and accumulated degradation are updated after each day. The reference is not selected from the fleet or recalculated from the fleet average. Each fleet module follows the shared commands with its own physical state and aging history. Section 2.6 defines how the scheduler compares candidate charging times.

*2.1.2 Explicit parameterization.* All model parameters come from an external configuration file. Before simulation, the code checks required entries, individual bounds and specified combinations of parameters. The file parameter_provenance.csv records each parameter's class and its source or derivation, where applicable (Section 2.15). Every random-number generator receives an explicit seed (Section 2.3), so the reported simulations do not depend on default seeds.

*2.1.3 Simulated states and measurements.* SAGE exports computed physical states and measurements with configurable sensor noise. These records allow controlled tests of algorithms against known simulated states to see how much noise each algorithm can tolerate. Section 2.13 defines the measurements and their restrictions.

The baseline parameters specify one operating scenario for purposes of illustration. We do not claim that these parameters are valid or optimal for any specific system. Researchers studying particular chemistries, markets, local weather or operating strategies should choose parameters appropriate to their application. Section 2.14 describes the companion sensitivity study that varies parameter values.

## 2.2 Scope and Simplifications

*2.2.1 Charging physics and grid import costs.* In energy arbitrage, a battery buys energy when the price is low and sells it when the price is high. We represent discharge by one block per day at constant requested power. During discharge the scheduler requests the configured rated power, while stored energy, temperature and availability determine actual delivery. The nominal energy satisfies the service requirement at retirement described in Section 2.15.

Charging arrangements, on the other hand, depend on equipment, contracts, transmission constraints and the generation or load sharing the site. Limits on grid imports and opportunities to use otherwise curtailed generation can change the cost and timing of charging[52, 78]. SAGE represents one charging permission interval per day (Section 2.6). Daily charging energy depends on each module's current state and realized duty cycle. Charging is represented by an energy balance with prescribed efficiency and a temperature limit. Import tariffs, congestion charges, the use of curtailed generation, and co-location benefits are outside the current scope. A battery whose charging economics differ materially from the wholesale price would require added analysis.

*2.2.2 Spatial electrochemistry within cells.* SAGE applies cell-derived aging relationships to an equivalent storage module. It does not resolve gradients within electrodes.

*2.2.3 Sub-hourly transient dynamics.* The hourly timestep does not resolve fast temperature changes. SAGE uses a quasi-steady approximation: cell temperature in each hour equals the steady temperature predicted from that hour's heat generation and surroundings. Section 2.8.4 discusses the omitted thermal inertia.

*2.2.4 Ancillary service market participation.* The current implementation covers energy arbitrage. Ancillary services, the frequency regulation and reserve products that a battery can also sell, would require additional market models.

We restrict the present study to energy arbitrage so that the effects of the daily price structure can be examined for one source of revenue.

Published revenue benchmarks use different definitions. Modo Energy's benchmark for PJM Interconnection estimates revenue from energy trading and frequency regulation for a virtual battery[79]. Modo's New York reference price combines energy-arbitrage and capacity components and assumes 100% round-trip efficiency[80]. A comparison with SAGE would have to account for these differences.

*2.2.5 Cell-to-cell interactions.* SAGE represents differences among modules through manufacturing variability and rack position. It does not model interactions among cells connected in series or parallel, including the limits a weak cell can impose on a pack.

Each module charges independently toward its upper state-of-charge limit, subject to its charging power and temperature limits. SAGE does not divide a shared charging supply among modules.

*2.2.6 Chemistry scope.* SAGE calculates the prices and weather, dispatch operation, stored energy, temperature and degradation separately. A change of chemistry requires a corresponding aging model and appropriate physical parameters. The baseline configuration uses the capacity model for Sony/Murata lithium iron phosphate cells by Gasper et al.[70] At rated power, the baseline module would empty its usable state-of-charge window in 5.22 hours when new (a rate of C/5.22) and in 4.03 hours at the retirement threshold (C/4.03). Section S6 of the Supplementary Information gives these rates and distinguishes energy-based rates from laboratory rates based on charge capacity.

*2.2.7 Capital and fixed operating costs.* SAGE does not require a battery purchase price. Following the revenue-based approach of Kumtepeli et al.[17], it assigns a fixed price to capacity loss for dispatch decisions. The degradation-aware rule of Section 2.6 applies that price to the total capacity loss predicted for each charging candidate.

We call this price the degradation price. It is a dollar penalty on capacity loss, applied so that the charging schedule accounts for both electricity cost and degradation. In the baseline, most of the degradation is calendar loss (Section 3.1), which is accelerated at high state of charge. We calculate this penalty by dividing the reference battery's simulated operating revenue, after subtracting charging costs and without discounting future earnings, by its total capacity loss. For example, earning $500,000 while losing 20 percentage points of capacity would give a penalty of $25,000 per percentage point lost. A charging option predicted to cause 0.001 percentage points of loss would then have $25 added to its electricity cost when comparing charging times. We begin with a trial penalty and simulate the reference battery using the charging times selected with that penalty. We then calculate a new penalty from the simulated revenue and capacity loss. If it differs from the trial value, we repeat the simulation using the new value. If successive values alternate without converging, we test the midpoint of the last two (Section S5.2). We stop when the two values differ by 0.03% or less. Accounting ends at retirement or 25 years, whichever comes first. The baseline reference reaches 80% state of health within 25 years (Section 3.1), so its calibration covers its completed simulated service life. We then hold the penalty fixed for all fleet modules. This rule does not establish that the charging schedule maximizes lifetime revenue, but it is simple and plausible.

SAGE does not model financing, insurance, maintenance, or the other fixed costs of ownership, because these are particular to each installation and are not determined by the modeled battery physics and market structure. The economic output of SAGE is operating revenue net of the cost of charging. Capacity fade is also reported, so users can apply their own price to it afterward. Users can value capacity loss using the installed cost of restoring it through replacement or added storage[74]. This cost includes the required equipment, labor, testing, and commissioning. In short-duration commercial and industrial installations on the customer side of the utility meter, the remaining costs of a complete installation can exceed the cost of the storage modules[81].

All energy actually imported or exported is traded at the realized prices, which are not known when the scheduling decisions are made. Outages or physical limits reduce the energy traded. SAGE does not model cleared bids, delivery obligations or shortfall penalties. This simplified price-taking experiment uses statistics from day-ahead data.

*2.2.8 Late-life acceleration*. A knee is a marked increase in the rate of capacity loss. Field evidence for a distinct knee in fleet-average capacity remains limited. Thingvad et al. reported apparent acceleration in a working vehicle fleet[82], while Figgener et al.[6] could not clearly identify knees in home storage systems. Limited follow-up may end before later acceleration occurs, and replacing degraded batteries may obscure it in fleet averages. These observations do not establish that degradation will remain gradual throughout service.

Individual batteries may develop knees at different ages[83], producing a more gradual change in the fleet average. The capacity model of Section 2.9 includes smooth calendar and cycling curves and a separate cycling break-in term. It does not represent an individual late-life knee-onset mechanism. A knee in a simulated capacity record would therefore need to be explained by the equations and operating history that produced it.

## 2.3 Sequence of Calculations

SAGE first generates the hourly electricity prices and outdoor temperatures that actually occur over the whole simulation period, which we call the price and weather history (Figure 1). A real operator must plan each day before its prices are known, so the scheduler does not use a day's realized values to choose that day's times. The scheduler uses forecasts instead, which differ from the realized values (Section 2.5). It chooses the charging and discharging times for each day in turn, using a simulated reference battery and that day's forecasts (Sections 2.1.1 and 2.6). SAGE completes this schedule for the whole period before it simulates any fleet module.

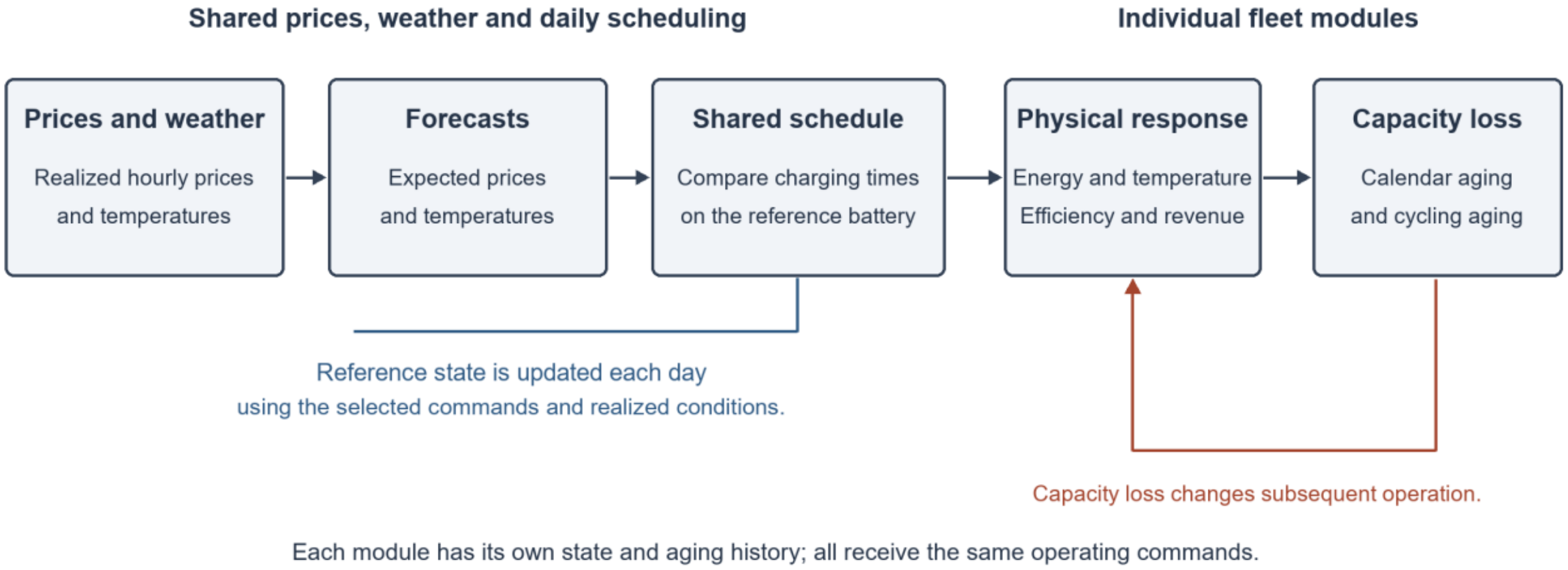

Figure 1. The sequence of calculations in SAGE. The price and weather model generates prices and outdoor temperatures, and the forecast model gives the prices and temperatures that the scheduler expects. The scheduler uses the reference battery to compare charging choices. Each fleet module then follows the selected commands subject to its own physical limits. The physical calculations update stored energy, efficiency, temperature, degradation and revenue.

SAGE treats each module as a price taker, whose charging and discharging do not change market prices. It can therefore generate the whole price and weather history before it simulates any operation. The prices and temperatures come from equations whose parameters are set in the configuration file, plus random variation (Sections 2.4 and S3). The random numbers come from a generator started from a fixed number called the seed, so repeating a run with the same parameters and seed reproduces the same series. The file parameter_provenance.csv records how each price parameter was set and the market record where one was used.

SAGE simulates each module one year at a time. The state of charge, cell temperature and accumulated capacity loss at the end of one year become the starting state for the next. Each simulation year is a fixed 8,760 hours, and Section S12.1 explains how it relates to the calendar. Section 2.15 gives the modules' power rating and energy capacity and how the capacity was chosen. Section 3.2 describes how we checked these calculations.

## 2.4 Stochastic Generation of Prices and Weather

SAGE generates two synthetic hourly series, one for outdoor air temperature and one for electricity price. The outdoor temperature parameters are assumed values, and the price parameters are described later in this section. The temperature series is an annual mean plus three terms: a cosine over the year, a cosine over the day, and weather noise drawn independently in each hour (Table 1).

Table 1. The outdoor temperature series and the forecast price of the static price model, the price expected by the scheduler. Symbols are defined beside each equation; the realized price equations are in Sections S3.2 and S3.5, and baseline values are in Table S1 and in the configuration file.

| | |
| --- | --- |
| $T_{\text{out}}(t) = \bar{T}_{\text{out}} + A_{\text{seas}} \cos\left(\frac{2\pi\,[d(t) - d_{\text{peak}}]}{365}\right) + A_{\text{diur}} \cos\left(\frac{2\pi\,[h(t) - h_{\text{peak}}]}{24}\right) + \varepsilon_{\text{out}}(t) \qquad (1)$ | where $d(t)$ is the day of year, $h(t)$ is the hour of day, $\bar{T}_{\text{out}}$ is the annual mean outdoor temperature (22 °C in the baseline), $A_{\text{seas}}$ and $A_{\text{diur}}$ are the seasonal and daily amplitudes (12 °C and 6 °C). $d_{\text{peak}}$ is the day of maximum temperature (day 200), $h_{\text{peak}}$ is the hour of maximum temperature (14:00), and $\varepsilon_{\text{out}}(t) \sim N(0, \sigma_{\text{out}}^2)$ with $\sigma_{\text{out}} = 2$ °C. The two cosines set the maxima at $d_{\text{peak}}$ and $h_{\text{peak}}$. This series affects both the container temperature of Section 2.8 and the weather term of Equation (2). |
| $\hat{P}_{\text{base}}(t) = m(t)\, p_{\text{base}}(h(t)) + \beta_{\text{cdd}}\, \widehat{\text{CDD}}(t) + \beta_{\text{hdd}}\, \widehat{\text{HDD}}(t) \qquad (2)$ | where $m(t)\, p_{\text{base}}(h(t))$ is the deterministic seasonal and daily base of the realized price, the hourly profile $p_{\text{base}}$ scaled by the month's factor $m$ (Section S3.2). $\widehat{\text{CDD}}$ and $\widehat{\text{HDD}}$ are the cooling and heating degree terms of the realized price, with the same couplings $\beta_{\text{cdd}}$ and $\beta_{\text{hdd}}$, evaluated at the forecast outdoor temperature rather than the temperature that occurs. The forecast does not contain any scarcity term. Equation (2) gives the forecast price before the noise of Equation (4) is added. |
| $P_{\text{fc}}(t) = \text{clip}\left[\hat{P}_{\text{base}}(t) + \varepsilon_{\text{fc}}(t),\ P_{\text{min}}, P_{\text{max}}\right] \qquad (3)$ | where $P_{\text{min}}$ and $P_{\text{max}}$ are the price floor and ceiling of Section S3.5, zero and $5,000/MWh in the static model, the same bounds that clip the realized price. Equation (3) gives the forecast price that the scheduler uses. |
| $\varepsilon_{\text{fc}}(t) \sim N\left(0, \sigma_{\text{fc}}^2(t)\right), \qquad \sigma_{\text{fc}}(t) = f \, c_m \, \hat{P}_{\text{base}}(t) \qquad (4)$ | where $c_m$ is the month's coefficient of variation, 0.30 in every month of the baseline, the same coefficient that sets the width of the realized price's noise. The added-noise fraction $f$ is 0.1766 in the baseline, retained from an earlier configuration rather than estimated from forecast data. It is named forecast_skill_fraction in the configuration file. At f = 1, the added forecast noise uses the same relative scale as the market volatility term. A fraction of 0 would remove the added error without making the forecast equal to the realized price, which has volatility and scarcity spikes the forecast does not contain (Section S4). |

(Section S3.1 states why the weather noise is drawn independently in each hour rather than persisting from one hour to the next.)

Four coefficients, which determine the hourly and temperature dependence of scarcity-event occurrence, were fitted to records from the Electric Reliability Council of Texas (ERCOT)[84, 85]. Section S3.5 and the provenance record give the fit details.

The price parameters specify an ERCOT-inspired day-ahead scenario[86]. They are not a fit of every feature of that market.

The *static price model* adds cooling and heating degree terms to its base (Table 1), so both hot and cold hours can increase the price. Section S3.6 distinguishes the historical price record from statistics of a generated scenario.

Hourly wholesale prices have a heavier upper tail than a Gaussian distribution, and rare scarcity events can contribute a large share of annual revenue. SAGE adds positive spikes drawn from a scaled Pareto distribution. The upper price bound of the static model (Table 1) is chosen from the ERCOT offer cap used to construct the scenario. Sections S3.5 and S3.6 describe the price model and the interpretation of generated prices.

The *evolving* price *model* gives the price as the sum of a monthly baseline, four daily shape terms, ordinary volatility, and scarcity events, clipped between a price floor and a ceiling. The shape terms (basis functions) describe an evening peak, a winter morning peak, a midday price minimum, and a smaller late-evening rise. Over time, the evening peak occurs later, the midday minimum decreases, and the late-evening rise increases. The winter morning peak varies with season and temperature, without an assigned long-term trend. These changes specify a scenario rather than any prediction for how a particular market will develop. Sections S3.3 to S3.5 give the equations, and Table S1 lists the coefficients.

In both price models, scarcity is sampled independently between hours, conditional on the configured probabilities. Adjacent spike hours can occur, but the model does not contain a persistent episode state (Section S3.6). It therefore cannot represent continuing scarcity caused by an ongoing event.

The reference calculation and fleet comparisons in Section 3 use the static price model, which can be compared with a historical price record (Section S3.6). This paper does not report a fleet comparison under the evolving price model. We cannot know whether the evolving price model accurately predicts the future.

## 2.5 Price and Temperature Forecasts

For the static price model, Equations (2) to (4) of Table 1 give the forecast price. It has the same seasonal and daily base as the realized price. It also has the same terms for hot and cold weather, with the same coefficients, but those terms use a forecast outdoor temperature. The forecast temperature is the realized outdoor temperature plus a random error, whose standard deviation of 1.5 °C in the baseline is assumed. The scheduler's simulations of the reference battery use a forecast of container-air temperature, calculated from this outdoor forecast with a separate assumed error (Table S1).

The forecast is the model's own expected daily pattern with a deliberate error added. The size of that error is proportional to how much the price typically varies in that hour, larger in expensive hours and smaller in cheap ones. The added-noise fraction $f$ in Equation (4) controls the standard deviation of the random noise added to the forecast. It is a configurable parameter without an empirical source (Section S4).

Realized prices include additional volatility and scarcity events whose timing and magnitudes are excluded from the forecast. Their statistical distributions are specified in the configuration. Section S4 lists the sources of forecast error that remain when the added noise is removed. It also describes forecasts for the evolving price model.

## 2.6 Charging and Discharge Scheduling

SAGE schedules one discharge block per day, with a configured duration and constant power request. It selects the period, four hours in the baseline configuration, with the highest sum of hourly forecast prices, without accounting for degradation state or physical constraints. Requested power remains fixed when duration changes. A shorter block reduces requested daily energy. Its effect on total loss depends on the resulting depth, cycling exposure, temperature and state-of-charge history.

Charging is permitted during one continuous interval before discharge. A module's charging and discharging efficiencies fall as it ages and are lowest at retirement (Section 2.10). An old module therefore needs more charging time than a new one to replace the same discharge energy. The interval must be long enough for a module at retirement, which makes it long enough throughout the module's service. Actual charging stops when the module reaches its upper state-of-charge limit.

The minimum charging time is calculated from discharge power and duration, charging power and both end-of-life efficiencies. It is five hours for the baseline configuration. The selected permission interval can be longer, and the energy accepted by each module determines how much of it is used. For a partly used hour, SAGE records the average charging power.

The baseline dispatch window extends from 00:00 to 21:00, set by dispatch_window_start and dispatch_window_end. Discharge may begin only after the window opens and after the minimum charging time has passed since midnight. With five hours for charging and four for discharge, discharge may begin at any hour from 05:00 through 17:00. In the baseline, the end of the window does not constrain the schedule. Discharge begins at 16:00 or 17:00 on every day of the 25-year schedule, because forecast prices are highest in the late afternoon and early evening. We checked this by extending the window to midnight: the reference battery's schedule, revenue and retirement time were unchanged. The window's starting time does not limit charging.

Both charging rules simulate every candidate start time from the reference battery's current state, using forecast prices and temperatures. The *price rule* minimizes the predicted electricity purchase cost. The *degradation-aware rule* adds the configured degradation price multiplied by the day's predicted total capacity loss: calendar, long-term cycling and break-in loss, evaluated on that same candidate trajectory. After selecting the schedule, SAGE simulates the reference battery's day using realized conditions. The resulting state of charge and accumulated losses determine the starting state for the next day.

A candidate is acceptable if, according to the forecast, it fills the reference battery to its upper state-of-charge limit before discharge begins. Each charging rule chooses among the acceptable candidates. On a day when every candidate leaves the battery short of that limit, SAGE chooses the candidate with the greatest predicted discharge energy. Ties are broken first by the higher state of charge at the start of discharge, then by the lower value of the quantity the rule minimizes.

The reference battery reaches retirement when its state of health falls to 0.80, the retirement threshold. Fleet modules differ from the reference in quality and rack position, and some remain in service after it retires, so the schedule must continue. From that day

SAGE approximates the reference by holding its capacity and efficiencies at their retirement values. Its capacity losses continue to accumulate, which gives the degradation-aware rule a predicted loss to price each day. Each fleet module follows the schedule until its own state of health reaches the same threshold.

In the calibrated baseline, the planning reference reaches retirement within the 25-year schedule and subsequently uses this hold. The separate reference trajectory used to calibrate the degradation price stops at its own retirement (Section 3.1).

Each hour has a small probability of an unscheduled outage, $10^{-4}$ in the baseline, equivalent to about one hour per module-year. All fleet modules experience the same outage hours and cannot charge or discharge during them. Energy scheduled for an outage hour is not delivered later. SAGE does not model recovery after an outage.

## 2.7 State of Charge Dynamics

Table 2 lists the battery equations, and the text gives the choices and calibrations that produce them. The table and the text together define the symbols.

Table 2. Governing equations of the battery model. Equations (12) and (14) state constant-stress calendar and break-in curves. Equation (13) gives the continuation used when stress changes, and Equation (15) gives the long-term cycling update. Its stress coefficient is Equation (16) in Section 2.9.2. Section S8 supplies the source coefficients and stress definitions.

| Equation | Definition |
| --- | --- |
| $\mathrm{SOC}(t + \Delta t) = \mathrm{SOC}(t) - \frac{P_{\mathrm{grid,dis}}(t)\,\Delta t}{\eta_{\mathrm{dis}}(t)\,E_{\mathrm{cap}}(t)} + \frac{P_{\mathrm{grid,chg}}(t)\,\eta_{\mathrm{chg}}(t)\,\Delta t}{E_{\mathrm{cap}}(t)} \quad (5)$ | Equation (5) gives the state of charge as a function of time, where $P_{\mathrm{grid,dis}}$ is the power delivered to the grid during discharge. $P_{\mathrm{grid,chg}}$ is the power drawn from the grid during charge, and $\eta_{\mathrm{dis}}$ and $\eta_{\mathrm{chg}}$ are the discharge and charge efficiencies. $E_{\mathrm{cap}}$ is the module's current total energy capacity in kWh, the nominal |

| Equation | Definition |
| --- | --- |
| | energy multiplied by state of health, which normalizes the state of charge. |
| $T_{\text{amb}}(t) = T_{\text{setpoint}} + \alpha\left(T_{\text{outdoor}}(t) - \overline{T_{\text{outdoor}}}\right) + \varepsilon(t) \qquad (6)$ | where $T_{\text{setpoint}}$ is the container-air setpoint, 25 degrees Celsius in the baseline, and $\alpha$ is the fraction of the outdoor temperature deviation applied to container-air temperature, 0.0833 in the baseline. $\varepsilon(t)$ is noise representing control imprecision. Its standard deviation, the noise amplitude, is given in Table S1. Realized temperature spans depend on the seed and observation period (Section S7.1). The control noise is not sensor error: it enters the actual temperature of the cells, and therefore the aging, rather than only the temperature the operator reads. Setting $\alpha$ to zero removes the attenuated outdoor signal and leaves control imprecision, the rack offset and operating heat in place. Setting the noise amplitude to zero removes control imprecision only. A larger noise amplitude models noisier control rather than less cooling capacity. |
| $T_{\text{cell}}(t) = T_{\text{amb}}(t) + \Delta T_{\text{static}} + \Delta T_{\text{oper}}(t) \qquad (7)$ | where $T_{\text{cell}}$ is the cell temperature, $T_{\text{amb}}$ is the container-air temperature of Equation (6), $\Delta T_{\text{static}}$ is the static rack offset of |

| Equation | Definition |
| --- | --- |
| | Equation (8) and $\Delta T_{oper}$ is the operating rise of Equation (9). |
| $\Delta T_{\text{static}} = g \, \Delta T_{\text{gradient}} \qquad (8)$ | where $g$ is vertical position within the rack, 0 at the bottom and 1 at the top, and $\Delta T_{\text{gradient}}$ is the total temperature difference between bottom and top. With a configured gradient of 5 degrees Celsius, a module at the top operates 5 degrees warmer than a module at the bottom, and a module at mid-height operates 2.5 degrees warmer. |
| $\Delta T_{\text{oper}}(t) = K_T \, P_{\text{heat}}(t) \qquad (9)$ | where $K_T$ is the coefficient calibrated in Section 2.8.2 and $P_{heat}$ is the heat rate of Equation (10). |
| $P_{\text{heat}}(t) = P_{\text{grid,dis}}(t) \left[ \frac{1}{\eta_{\text{dis}}(t)} - 1 \right] + P_{\text{grid,chg}}(t) \left[ 1 - \eta_{\text{chg}}(t) \right] \qquad (10)$ | where the grid powers and efficiencies are those of Equation (5). |
| $\text{SOH}(t) = 1 - Q_{\text{loss,cal}}(t) - Q_{\text{loss,cyc}}(t) \qquad (11)$ | In Equation (11), the calendar loss is the loss accumulated through Equations (12) and (13), and the cycling loss is the sum of the long-term loss of Equation (15) and the break-in loss of Equation (14). Each fleet module retires when its state of health reaches or falls below the threshold, and its final state of health is recorded as |

| Equation | Definition |
| --- | --- |
| | calculated and is not raised to the threshold. Calendar loss advances hourly. Cycling loss advances at the end of each day, including the final partial day of a module that retires during that day. |
| $q_{\text{cal}}(\tau) = m_{\text{cal}} q_1 \tanh\left[\frac{(q_2 \tau)^{q_3}}{2}\right] \qquad (12)$ | At constant stress, $\tau$ is elapsed time in days, $q_1$ is the upper limit of the source calendar curve and $q_3$ its shape exponent. Both depend on temperature and state of charge through the source equations in Section S8.1. The timescale coefficient $q_2$ has units of inverse days. The multiplier $m_{cal} = s_{cal}/q_f$ combines the declared calendar scale with module quality. |
| $x_* = f_\theta^{-1}(q/m), \qquad q^+ = m f_\theta(x_* + \Delta x) \qquad (13)$ | For a source curve $f\theta$ at the current stress $\theta$, $x^*$ is the exposure that gives the already accumulated loss $q$. The next increment $\Delta x$ advances that curve from $x^*$. The multiplier $m$ is that of Equation (12) for calendar loss and that of Equation (14) for break-in loss. Calendar exposure is time and cycling exposure is equivalent full cycles. Section S8.2 specifies the calendar continuation when accumulated loss reaches or exceeds the new upper limit. |

| Equation | Definition |
| --- | --- |
| $q_{\mathrm{b}}(F) = m_{\mathrm{c}} q_7 \tanh\left[\frac{(q_8 F)^{q_9}}{2}\right] \quad (14)$ | The break-in curve uses exposure F, the coefficients $q_7$, $q_8$ and $q_9$ of the source authors' implementation ($q_4$, $q_5$ and $q_6$ in their paper), and $m_c = s_c/q_f$. Its amplitude $q_7$ depends on state of charge and daily depth. It advances only when daily exposure meets the configured break-in threshold (Section S8.3). The cycling multiplier is the cycling scale divided by module quality. |
| $q_{\ell}^{+} = \left[q_{\ell}^{1/\beta_{\mathrm{g}}} + m_{\mathrm{c}}^{1/\beta_{\mathrm{g}}} a(D, C) \Delta F\right]^{\beta_{\mathrm{g}}} \quad (15)$ | Here $q\ell$ is long-term cycling loss, $\Delta F$ is daily cycling exposure, $\beta_g$ is the source exponent, and a(D,C) is defined in Equation (16). D is the daily state-of-charge range and C is the average of the day's mean charging and mean discharging rates, based on nominal energy (Section 2.9.2). The full constant-stress curve is $q_{\ell} = m_c[a(D, C)F]^{\beta_g}$. |
| $\eta_{\mathrm{dis}}(t) = \eta_{\mathrm{dis,BOL}} - \left(\eta_{\mathrm{dis,BOL}} - \eta_{\mathrm{dis,EOL}}\right) \frac{1 - \mathrm{SOH}(t)}{1 - \mathrm{SOH}_{\mathrm{EOL}}} \quad (17)$ | The subscripts BOL and EOL, for beginning and end of life, mark the values for a new module and for a module at the retirement threshold. The charge efficiency follows the same relation (Section 2.10). |

| Equation | Definition |
| --- | --- |
| $qfactor = exp(s^2/2 + s \cdot z),\ s^2 = ln(1 + \sigma qual^2),\ z \sim N(0,1)$ (18) | where z is a standard normal draw and $\sigma_{qual}$ is the coefficient of variation of Section 2.12.1. The quality factor is the $q_f$ of Equations (12) and (14). |
| $g \sim \mathcal{U}(0, 1)$ (19) | Symbols in the accompanying text. |
| $\mathrm{SOC}_{\mathrm{meas}}(t) = \mathrm{clip}(\mathrm{SOC}_{\mathrm{true}}(t) + \varepsilon_{\mathrm{SOC}}, 0, 1)$ (20) | Symbols in the accompanying text. |
| $\mathrm{SOH}_{\mathrm{meas}}(t) = \mathrm{clip}(\mathrm{SOH}_{\mathrm{true}}(t) + \varepsilon_{\mathrm{SOH}}, 0, 1)$ (21) | Symbols in the accompanying text. |
| $T_{\mathrm{cell,meas}}(t) = T_{\mathrm{cell,true}}(t) + \varepsilon_T$ (22) | where $\varepsilon_{\mathrm{SOC}} \sim \mathcal{N}(0, \sigma_{\mathrm{SOC}}^2)$, $\varepsilon_{\mathrm{SOH}} \sim \mathcal{N}(0, \sigma_{\mathrm{SOH}}^2)$, and $\varepsilon_T \sim \mathcal{N}(0, \sigma_T^2)$. State of charge and state of health are clipped to the interval from 0 to 1 because values outside it are physically meaningless; temperature does not require clipping. Baseline noise levels of $\sigma_{\mathrm{SOC}} = 0.02$, $\sigma_{\mathrm{SOH}} = 0.01$, and $\sigma_T = 0.5$ degrees Celsius are assumed values chosen as plausible for commercial battery management systems; the provenance record does not cite any measurement for them. |
| $V_{term}(t) = OCV_{aged}(SOC, SOH) + h\, s(t) - I(t)R_0[1 + r_{EOL} \frac{1-SOH}{1-SOH_{EOL}}]$ (23) | The hysteresis amplitude h is per direction. Its branch s(t) is −1 during and after discharge, +1 during and after charge, and |

| Equation | Definition |
| --- | --- |
| | is held during rest; initially it is zero. $R_0$ is the beginning-of-life resistance. The fraction $r_{EOL}$ sets its growth at the retirement threshold $SOH_{EOL}$ . Current is positive on discharge. The current is the module's grid power divided by the cell's open-circuit voltage, without a conversion from module to cell (Sections 2.13 and S10). |

The power drawn from the battery during discharge is $P_{\text{batt}}(t) = P_{\text{grid,dis}}(t)/\eta_{\text{dis}}(t)$. We take the timestep Δt to be one hour. In an hour without charging or discharging, both grid power terms are zero and the state of charge is unchanged.

The baseline state-of-charge limits remain at 5% and 95% of current energy capacity throughout module life. As capacity decreases, less energy is available between those limits.

## 2.8 Temperature Model

The container-air temperature $T_{\text{amb}}$ is the air temperature inside the battery container, regulated by its cooling system (Table 2). We choose a container-air setpoint of 25 degrees Celsius. Gräf et al.[42] report nearly constant inner-container air near this temperature in a commercial storage system at Herdecke, Germany. Cell temperature is determined by the container air, the static offset associated with rack position and the rise caused by operation.

*2.8.1 Static temperature offset.* Warm air rises in the container, so modules near the top of a rack operate at higher temperatures than modules near the bottom (Table 2). Section 3.3 discusses the temperature differences reported at Herdecke. The companion study addresses variation in the configured gradient.

*2.8.2 Heat generated during operation.* When a battery charges or discharges, part of the energy is dissipated as heat through internal resistance. SAGE converts this heat into a temperature rise (Table 2).

Decreasing efficiency increases the heat released for the same delivered grid power. That heat raises cell temperature through Equation (9), changing the calendar-aging coefficients and the subsequent capacity loss. Cycling loss also responds indirectly through the realized depth and throughput.

Since we do not model the internal cell dynamics, we calibrate the coefficient $K_T$ from a configured temperature rise, 2 degrees Celsius in the baseline, at the rated discharge power and beginning-of-life efficiency. Because $K_T$ multiplies the heat rate, temperature rise depends on power and efficiency. Section S7.2 describes how this rise changes with age and which calibration must be reconsidered if rated power changes.

*2.8.3 Temperature safety constraint.* SAGE limits charging and discharging power so that operating heat does not raise cell temperature above the configured maximum. Forecast temperatures determine the power limit based on temperature for a discharge block; realized conditions determine each hour's safety limit. When the surroundings alone reach or exceed the limit, permitted power is zero. The model does not actively cool the cell. Counters for reduced discharge power distinguish thermal limits from insufficient stored energy; these counters do not record reductions in charging power (Section S7.3).

*2.8.4 Thermal time constants and transients.* The quasi-steady calculation produces an immediate temperature rise when operation generates heat. Its accuracy depends on the thermal time constant of the cell and its surroundings, which we have not established here. Actual cells may be cooler at the start of an operating block and warmer after it ends. The net effect of these transients on degradation remains unquantified (Section S7.2).

Higher rates, sub-hourly cycling, closely spaced dispatch events or weaker cooling would require a separate assessment of this approximation. A model with thermal mass would be needed to retain heat between operating periods. Efficiency depends on state of health but not current, so increasing rate at the same state of health does not change the modeled heat per kilowatt-hour. Heat equals the difference between grid power and the power the cells store or deliver. The model omits reversible reaction heat, which is released in one current direction and absorbed in the other.

Calendar aging uses the mean of consecutive cell temperatures and the state of charge at each hour's end. The final temperature of a day or year is retained for the next interval. This averaging specifies numerical integration without adding thermal inertia. Cycling stress is calculated from each day's realized hourly history (Section S8.3). Sections 3.2 and S12.2 report implementation and saved-output checks; they do not establish a bound on accumulated numerical error over a module's service life.

## 2.9 Degradation Model

The capacity model, called the source model below, is the complete Gasper et al. formulation for Sony/Murata lithium iron phosphate cells.[70] It combines calendar loss, long-term cycling loss and a separate cycling break-in term. Its fitted coefficient groups use cell-aging data from Naumann et al.[71], [72], including additional records supplied to the model authors. Section S8 gives the 2022 publication and the exact source-code version. The source describes *charge*-capacity loss. SAGE applies the same fractional loss to *energy*-capacity and approximates charge throughput using energy throughput. We note that charge and energy capacity need not decline in proportion[7]. For lithium iron phosphate cells, loss of lithium inventory can lower the energy delivered per ampere-hour[8].

*2.9.1 Calendar aging.* Calendar aging is the capacity a battery loses with time, whether or not it is used. In the source model, the calendar loss at a constant temperature and state of charge follows a curve that rises with time toward an upper limit (Equation (12)). Temperature and state of charge set both the height of that limit and how quickly the curve approaches it. The source model first converts state of charge to the potential of the graphite anode, and evaluates the curve's coefficients from that potential. SAGE uses this anode potential only to calculate aging. It is separate from the full-cell voltage that SAGE generates for its exported measurements.

Temperature and state of charge change from hour to hour, so a single curve cannot give the loss. Each hour, SAGE takes the loss accumulated so far and finds the time at which the curve for that hour's conditions reaches the same loss. It then calculates the loss one hour later on that curve (Equation (13)). Under constant conditions, this reproduces the source curve exactly. When conditions change, the loss already accumulated is kept, and the new conditions affect only the loss added from then on.

Under some conditions, the upper limit of the new curve lies at or below the loss already accumulated. SAGE then keeps the accumulated loss and does not add calendar loss for that hour, as the source authors' archived SimSES code does[87]. Calendar loss resumes when later conditions raise the limit above the accumulated loss. Section S8.2 records the sources of this rule and of the coefficients.

Calendar loss is zero when a module enters service, and SAGE does not add an assumed age from manufacture. The calendar scale multiplies the whole curve. At its baseline value of one, SAGE uses the source curve unchanged. Each module's quality factor divides the curve, so a module of higher quality loses less capacity. A scale other than one describes a different scenario; it is not a new fit to the source data.

Temperature and state of charge affect calendar loss only through the fitted functions $q_1$ and $q_3$. SAGE therefore does not use a single activation energy for calendar aging or a separate exponential factor for state of charge. The calendar inputs of the earlier model, for reference fade and its horizon, exponent, activation energy, state-of-charge factor and formation age, are inactive (Table S1).

The coefficients are copied at full precision from the source authors' implementation[73]. They are not adjusted to give a chosen lifetime or a chosen field fade rate. The cycling scale is also one in the baseline.

The source aging study lasted about 900 days. Its calendar tests held cells at fixed conditions between 0 and 60 degrees Celsius and between 0 and 100% state of charge.

Using these curves for 25 years assumes that their shape still holds long after the tests ended. The upper limit of the curve is a property of the fitted equation. It is not a capacity limit that anyone has observed over decades.

*2.9.2 Cycling aging.* Cycling aging is the capacity a battery loses through charging and discharging. In the source model, the long-term cycling loss grows with the amount of cycling a battery has accumulated (Equation (15)). How fast it grows depends on the depth D and rate C of the cycles, through the stress coefficient

$$a(D, C) = |a_0 + a_1 D + a_2 \exp(D^2 C^3)| \qquad (16)$$

Under constant depth and rate, the loss is proportional to the accumulated cycling raised to a power of about 1.13, so it grows slightly faster than in direct proportion. Equation (16) keeps the three fitted coefficients of the source authors' implementation, and their practice of taking the absolute value. Table S1 gives the coefficients at full precision. Section S8.3 records the range of the source data and how SAGE calculates the depth and rate from each day's operation.

SAGE calculates three quantities from each day's operation. The depth is the range of the state of charge over the day, including its value at the start of the day. The rate is the average battery-side power, the power entering or leaving the cells, in the hours of charging, divided by the nominal energy, and likewise for discharging; on a day with both, the two averages count equally. The accumulated cycling grows by the energy passing through the battery in both directions, divided by twice the nominal energy, so one complete charge and discharge of the nominal energy counts as one equivalent full cycle. As for calendar aging, each day's loss continues from the loss already accumulated, and earlier days are not recalculated at the new day's depth and rate.

A rate of 1C would fill the battery in one hour. The source cycling tests ran at rates from 0.2C to 2C, measured as charge rather than energy. The baseline module has 1,000 kW of rated grid power and 6,100 kWh of nominal energy, a rate of 0.164 per hour. The rate SAGE uses differs slightly from this, because it uses battery-side power and averages over partly used hours. SAGE's rates therefore lie below the slowest source test, and comparing them with the source data requires a conversion from energy to charge (Section S8.3).

A separate break-in term (Equation (14)) adds loss on days of heavy cycling. SAGE applies it only on days with at least two equivalent full cycles, the threshold of the source paper, and averages its amplitude over the hourly state of charge at that day's depth. The source authors' archived BLAST code uses a different threshold (Section S8.3). Temperature does not enter the cycling terms directly. It still affects cycling loss through its effects on capacity, efficiency and the module's operating history.

In the baseline, a module charges and discharges once a day, so it never reaches two equivalent full cycles in a day. Break-in loss is therefore zero in every calibration evaluation and in all 2,000 modules of the four-hour comparison. Long-term cycling loss remains active (Section S8.3).

*2.9.3 Additive capacity loss.* SAGE keeps three separate totals of capacity loss: calendar loss, long-term cycling loss and break-in loss. Each is updated from its own previous value, and the three add to give the total loss. One cycling scale multiplies both cycling terms. A module's state of health is one minus its total loss, and its energy capacity is its nominal energy multiplied by its state of health. The three totals affect one another only through operation: lost capacity lowers a module's efficiencies and changes the state of charge it reaches, and these changes alter its temperature and the stresses on which all three depend. From the source, SAGE takes the capacity-loss model only. SAGE's efficiency fade (Section 2.10), thermal model (Section 2.8) and exported resistance signal (Section 2.13) are SAGE's own relations. Section S8.5 states what this division into three terms covers.

## 2.10 Efficiency Fade

Efficiency measures how much energy a module loses in passing it through. The discharge efficiency is the energy delivered to the grid divided by the energy taken from the cells. The charge efficiency is the energy stored in the cells divided by the energy drawn from the grid. In SAGE, both fall in a straight line as the state of health falls, from 0.95 when the module is new to 0.917 at the retirement threshold of 0.80 (Table 2). A full charge and discharge therefore returns about 90% of the energy drawn from the grid when the module is new, and about 84% at retirement. These values, the straight line and the equality of the charge and discharge efficiencies are chosen scenario assumptions, not measurements (Table 3). he efficiency fade is separate from the resistance growth that SAGE uses for its exported signals (Section 2.13). SAGE does not derive one from the other.

## 2.11 End-of-Life Criterion

A module retires when its state of health reaches or falls below the configured retirement threshold, $\mathrm{SOH}(t) \leq \mathrm{SOH}_{\mathrm{EOL}}$. The baseline value of 0.80 is a convention for ending service, and laboratory studies and specifications also commonly use it[71, 88]. A cell test that stops at this value does not define when a grid installation retires. The temperature limit can reduce power but does not itself retire a module (Section 2.8.3). We do not know of a field study reporting an observed distribution of service lives for deployed lithium iron phosphate grid storage.

The simulation stops at 25 years, and SAGE does not retire or replace a module that is still in service then. For these modules, we report the remaining capacity, the three totals of capacity loss (Section 2.9.3), and the energy and revenue over the observed period. Their retirement times are right-censored, meaning that each is known only to be later than 25 years.

## 2.12 Fleet Simulation and Heterogeneity

All modules receive the same prices, weather, outage hours and operating commands, so the spread of their results shows how modules differ from one another under one price and weather history. This spread does not sample market uncertainty. Even with the same seed, a longer requested simulation period can change the generated series from their beginning (Section S12.1). Paired comparisons of operating policies therefore use equal simulation periods, and we check that the two runs have identical price and weather series and identical random draws for each module.

*2.12.1 Manufacturing quality factor.* Each module receives a quality factor (Equation (18)), drawn at random from a lognormal distribution, that represents manufacturing variation (Table 2). The inverse of this factor multiplies each complete loss curve. The inverse has a mean of one, and its standard deviation divided by its mean, the coefficient of variation $\sigma_{qual}$, is 0.02 in the baseline. Section S9 distinguishes the variation in this multiplier from the resulting distribution of service lives.

*2.12.2 Rack position.* Each module is given a vertical position in its rack, drawn at random from a uniform distribution between 0 at the bottom and 1 at the top (Table 2).

The position sets the static temperature offset of Equation (8). This offset represents the lasting temperature differences between positions in the container that a field study reports, but not short-lived effects of airflow[42]. We take the offset to be proportional to height as a simplification. We did not fit it to the temperatures that the field study reports for each pack position.

## 2.13 Measurement and Export Model

SAGE exports the states it calculates and measurements with added sensor noise (Table 2). For each retained module, the export contains an hourly record of state of charge, state of health, temperature, actual grid power, revenue, and measurement signals. The baseline retains the records of all 1,000 modules. The summary for each module records whether it retired or was right-censored (Section 2.11). The exported value lifespan_years is the time the module was observed in service, until it retired or the simulation ended. The export also contains the three capacity losses separately and identifies the code and parameters that produced it (Section S12.3).

SAGE also exports current and voltage signals, with noise of configurable magnitude. SAGE calculates the open-circuit voltage from a curve of voltage against state of charge. The exported current is the actual grid power divided by the cell's open-circuit voltage, without any conversion from module to cell or any efficiency loss. The terminal voltage is the open-circuit voltage plus a hysteresis term, minus the signed current multiplied by the resistance, as Equation (23) states. The hysteresis term is a voltage of fixed size that raises the terminal voltage during and after charging and lowers it during and after discharging. The product of the exported current and terminal voltage therefore does not equal the grid power or the battery-side power. SAGE calculates these signals from the simulated state in each hour and never uses them in its own calculations, so the parameters of the open-circuit voltage curve change the exported signals without changing any simulated state, service life or revenue. These signals can be used to test how an algorithm responds to their assumed signal and noise rules. They cannot establish the accuracy of a physical state-of-charge estimator, including coulomb counting, which adds up the current over time, because the exported current lacks a consistent charge-capacity scale.

SAGE's simulated current sensor has three errors. Each reading has a random error proportional to the current. Each module's sensor also has a fixed offset, drawn once for that module, and a drift that changes slowly at random from hour to hour (Table S1). The offset and the drift do not depend on the current, so the sensor reports a small current even when the module is at rest. A state-of-charge estimate that adds up the measured current over time therefore accumulates an error that grows with time. The simulated terminal voltage changes with age in two ways (Equation (23)). The resistance rises with the loss of state of health, by 14.7% at the retirement threshold in the baseline, so the voltage drop it causes grows; with no current, there is no drop and the resistance has no effect. The open-circuit voltage falls with the loss of state of health, by up to 0.033 V at retirement, but only at states of charge above 0.5 in the baseline, so below that point an aged module shows the same open-circuit voltage as a new one (Table S1).

As a module ages, SAGE lowers its open-circuit voltage at these higher states of charge, by an amount that grows with state of charge. This is the direction of change associated with loss of lithium inventory in lithium iron phosphate cells. SAGE calculates both the resistance growth and this change in the curve from the same state of health. These two signals therefore do not give independent evidence of separate degradation mechanisms. Section S10 gives the equations for these signals and their physical restrictions.

## 2.14 Sensitivity Analysis

A companion paper[20] examines how SAGE's results change with its parameter values and with the structure of prices. Each comparison in that paper must state which aging model was run, which parameters were active, the distributions they were sampled from and the observation period. That paper uses a Gaussian-process surrogate, a statistical model that approximates SAGE's results. Comparing the surrogate with SAGE tests this approximation. Such a comparison does not validate the aging law itself against measured batteries.

## 2.15 Simulation Parameters

Table 3 lists the main baseline parameters. Each module has a nominal energy capacity of 6,100 kWh and a discharge power of 1,000 kW. We chose this capacity so that a module at retirement can still supply a full four-hour discharge block. At 80% state of health, with the 5 to 95% state-of-charge window and a discharge efficiency of 11/12 (about 0.917), the smallest capacity that can do so is 6,061 kWh. Rounding up to 6,100 kWh lets 4,026 kWh reach the grid when the module discharges from its upper to its lower state-of-charge limit, against the 4,000 kWh required. This calculation assumes that the module is fully charged to its upper limit and that the temperature limit and outages do not reduce power (Section S6). Every configuration compared in this paper uses this same module, and the energy that actually reaches the grid depends on the operating history.

Table 3. Selected baseline settings from the configuration file sage_params.csv. Table S1 lists the complete configuration, including the full groups of fitted coefficients, the operating parameters and the inactive settings from earlier versions of SAGE. Values marked retrieved are copied from the source authors' implementation of the aging model (Section 2.9), or from their paper where the table says so, and values marked chosen define the scenario. Values marked assumed were set for this study without a source, and values marked convention follow a definition. Units marked source convention are those of the source fit (Section S8). The degradation price is calculated for the specified simulation period by the procedure of Section S5.2. The initial accumulated loss is set in the code and is not an entry in sage_params.csv. Simulations use the configuration values at full precision.

| Parameter | Value | Units | Source |
| --- | --- | --- | --- |
| *Module and dispatch* | | | |
| capacity_kwh | 6100 | kWh | chosen; above service minimum |
| P_dis | 1000 | kW | assumed |
| num_discharge_hours | 4 | h | chosen |
| SoC_min_BOL | 0.05 | fraction | chosen |
| SoC_max_BOL | 0.95 | fraction | chosen |
| initial_soc | 0.5 | fraction | assumed |
| *Calendar aging* | | | |
| calendar_model | gasper2022 | selector | chosen |
| calendar_loss_scale | 1 | 1 | chosen |
| gasper_q2 | $1.30510 \times 10^{-4}$ | $\text{day}^{-1}$ | retrieved |
| gasper_q1_b0 to b2 | Table S1 | source convention | retrieved |
| gasper_q3_b0 to b4 | Table S1 | source convention | retrieved |
| gasper_anode_* | Table S1 | source convention | retrieved |
| Initial accumulated loss | 0 | fraction | convention |
| *Cycling aging* | | | |

| **Parameter** | **Value** | **Units** | **Source** |
| --- | --- | --- | --- |
| cycle_model | gasper2022 | selector | chosen |
| gasper_beta | 1.1285 | 1 | retrieved |
| cycle_loss_scale | 1 | 1 | chosen |
| *Temperature* | | | |
| container_baseline | 25 | °C | chosen; Section 2.8 |
| container_attenuation | 0.0833 | 1 | assumed |
| vertical_temp_gradient_C | 5 | °C | assumed |
| calibrated_temp_rise_rated | 2 | °C at rated power | chosen |
| phys_T_ref_kelvin | 298.15 | K | convention |
| *Fleet heterogeneity* | | | |
| sigma_manufacturing_quality | 0.02 | 1 | assumed |
| *Efficiency and end of life* | | | |
| eta_discharge_bol | 0.95 | fraction | chosen |
| eta_discharge_eol | 0.9167 | fraction | chosen |
| eta_charge_bol | 0.95 | fraction | chosen |
| eta_charge_eol | 0.9167 | fraction | chosen |
| SoH_EOL | 0.8 | fraction | convention |

| Parameter | Value | Units | Source |
| --- | --- | --- | --- |
| gasper_a0, a1, a2 | Table S1 | source convention | retrieved |
| gasper_q7_*, q8, q9 | Table S1 | source convention | retrieved |
| gasper_breakin_efc_per_day | 2 | equivalent full cycles per day | retrieved; source paper |
| degradation_price_usd_per_unit_fade | $2.655 million | $ per unit of fractional capacity loss (100 percentage points) | calculated; Section S5.2 |

# 3. RESULTS

Results for the baseline configuration come from the SAGE notebook and calibrated parameter file whose SHA-256 hashes begin with 433EE151D1EF1C3E and 3DAB9E4EA34F92CA (Section S12.3). This configuration uses the complete Gasper et al. capacity model, 6,100 kWh of nominal energy, and degradation-aware charging that prices the total predicted capacity loss (Section 2.6).

## 3.1 Reference Trajectory and Charging Comparison

The calibration reference is the simulated reference battery whose revenue and capacity loss set the degradation price (Section 2.2.7). It has a quality factor of one and the mean rack position, at mid-height. With the container-air setpoint of 25 degrees Celsius, it reaches the 80% retirement threshold after 125,712 hours, or 14.35 years (Table 4). This is the completed simulated service life of one reference battery, not a mean over the fleet.

At retirement, the calibration reference has lost 15.8 percentage points of its initial capacity to calendar aging and 4.2 points to long-term cycling aging. Calculated from the unrounded losses, calendar and cycling aging account for about 78.9% and 21.1% of the total loss. Both losses come from one simulated history, in which the two kinds of aging occur together.

Table 4. The calibration reference, with a quality factor of one and the mean rack position. Losses are fractions of initial capacity. This simulated reference battery is not part of the fleet.

| Quantity | Value | Definition |
| --- | --- | --- |
| Service life | 14.35 years | 125,712 hourly steps; retired at 80% |
| State of health | 0.800 | Retained fraction of initial capacity |
| Calendar loss | 0.158 | Accumulated over the same history |
| Long-term cycling loss | 0.042 | Break-in loss is zero |

| Quantity | Value | Definition |
| --- | --- | --- |
| Total capacity loss | 0.200 | Calendar plus both cycling terms |
| Operating revenue | $531,099 | Undiscounted; after charging cost |

We compare degradation-aware charging with price-only charging, the price rule of Section 2.6, on two fleets of 1,000 matched modules, one for each rule. Matched modules have the same randomly drawn quality factor and rack position (Section 2.12). Both fleets use the same 25-year price and weather history, nominal energy and four-hour discharge, so the charging rule is the only input that differs. Every module reaches the 80% retirement threshold within 25 years, and the service lives in Table 5 are therefore completed simulated lifetimes.

Degradation-aware charging increases the mean service life from 13.4 to 14.4 years. Every module stays in service longer under degradation-aware charging than its matched module under price-only charging. The increase averages 0.968 years, and its 5th to 95th percentile range is 0.927 to 1.00 years. The spread of retirement times in Figure 3a shows how modules differ within this one shared price and weather history. It does not measure uncertainty across markets or across possible weather histories. Figure 3c shows how state of health varies across each fleet before any of its modules retires. At ten years, the 5th to 95th percentiles span 82.6 to 85.0% under degradation-aware charging and 81.6 to 84.1% under price-only charging. These widths of 2.4 and 2.5 percentage points come from manufacturing quality and rack position alone.

Table 5. Four-hour fleets in which every module retires, with 1,000 modules for each charging rule. Energy and revenue are summed without discounting until each module retires, and retired modules are not replaced. Revenue is net of the cost of charging and excludes capital and fixed operating costs. Revenue per service year is the mean, over modules, of each module's revenue divided by its own service life. Losses are in percentage points of initial capacity.

| Quantity | Degradation-aware | Price-only |
| --- | --- | --- |
| Retired / right-censored | 1,000 / 0 | 1,000 / 0 |
| Mean service life (years) | 14.4 | 13.4 |
| Median service life (years) | 14.3 | 13.4 |
| 5th–95th percentile service life (years) | 12.7–16.2 | 11.7–15.3 |
| Mean calendar loss (points) | 15.8 | 16.0 |
| Mean long-term cycling loss (points) | 4.23 | 3.97 |
| Break-in loss (all modules) | 0 | 0 |
| Mean delivered grid energy (GWh) | 21.0 | 19.6 |
| Mean operating revenue ($) | 536,000 | 549,000 |
| Mean operating revenue per service year ($/year) | 37,200 | 40,900 |

Over their longer service, degradation-aware modules supply a mean of 1.41 GWh more energy to the grid than their matched price-only modules. Their operating revenue over the whole service life is $13,300 lower on average (from the unrounded means), and their mean revenue per service year is $3,700 lower. Both revenue measures are lower for the degradation-aware module in every pair. The degradation price, set by the simple rule of Section 2.2.7, therefore gives a longer life without maximizing the revenue measures reported here. These comparisons do not assign a capital cost, a replacement policy or a residual value to either rule.

The same paired design can measure the value of an equipment choice. We ran the degradation-aware fleet again with a heating, ventilation and air-conditioning (HVAC) unit that holds the container air within ±1.0 °C of the setpoint at the 0.5th and 99.5th percentiles, instead of the baseline's ±2.2 °C. To represent it, we multiplied two terms of Equation (6) by 0.45. The first is the fraction of the difference between the outdoor temperature and its annual mean that is added to the container-air temperature, which fell from 0.0833 to 0.0375. The second is the control noise, which fell from 0.5 to 0.225 °C. Seeds, module draws, prices, the charging rule and the degradation price were unchanged (Section S12.5). The scheduler's forecast of container air kept its baseline noise, and the rule chose a different charging hour on 84 of 9,125 days. Every module stayed in service longer and earned more revenue over its life than with the baseline unit. The gain in service life averages 0.047 years, about 17 days, and its 5th to 95th percentile range is 0.039 to 0.055 years. Mean lifetime operating revenue rose by $1,700 per module (0.3%) and delivered energy by 69 MWh, while revenue per service year fell by $8. At these settings the gain is small, and an owner can compare it with the difference in price between the two units and in the electricity they consume, which SAGE does not model.

Figure 4 compares signals that a battery management system records with the true state of each module in the degradation-aware fleet (Section S12.6). At ten years, the modules' true state of health has a standard deviation of 0.77 percentage points. A single reading at the end of the year includes the 1-point measurement noise of Table 2 and correlates 0.64 with the true value. The mean of the year's hourly readings correlates 1.00, so averaging recovers the ranking of modules that one reading does not resolve. The terminal voltage at the end of each day's discharge, averaged over the year, correlates 0.98 with true state of health, as the signal rules of Section 2.13 prescribe. The rise of each day's maximum cell temperature above container air, averaged over the year, correlates −0.91, because rack position sets this rise and modules higher in the rack run hotter and age faster. The price-only fleet gives the same correlations within 0.03. SAGE treats each module as one unit, so these are differences between modules. A management system also reports the spread among the cells of a string, which SAGE does not represent.

After five years of service, degradation-aware modules retain on average 1.45 percentage points more capacity than their matched price-only modules. After ten years, the difference is 0.98 points. All 1,000 pairs are still in service at both ages. At ten years, the degradation-aware modules' calendar loss is lower by 0.90 points and their cycling loss by 0.077 points. Their larger cycling loss at retirement in Table 5 comes from a longer operating history and does not mean that cycling loss is faster at the same age.

Figure 2 shows the prices common to both rules and the different charging histories of one matched pair, module 999 under each rule, during the first week of July of the first service year. Figure 3b shows the same module's calendar and cycling losses over its service life. We chose module 999 and the displayed week before looking at their simulated histories. The fleet comparisons use all 1,000 modules.

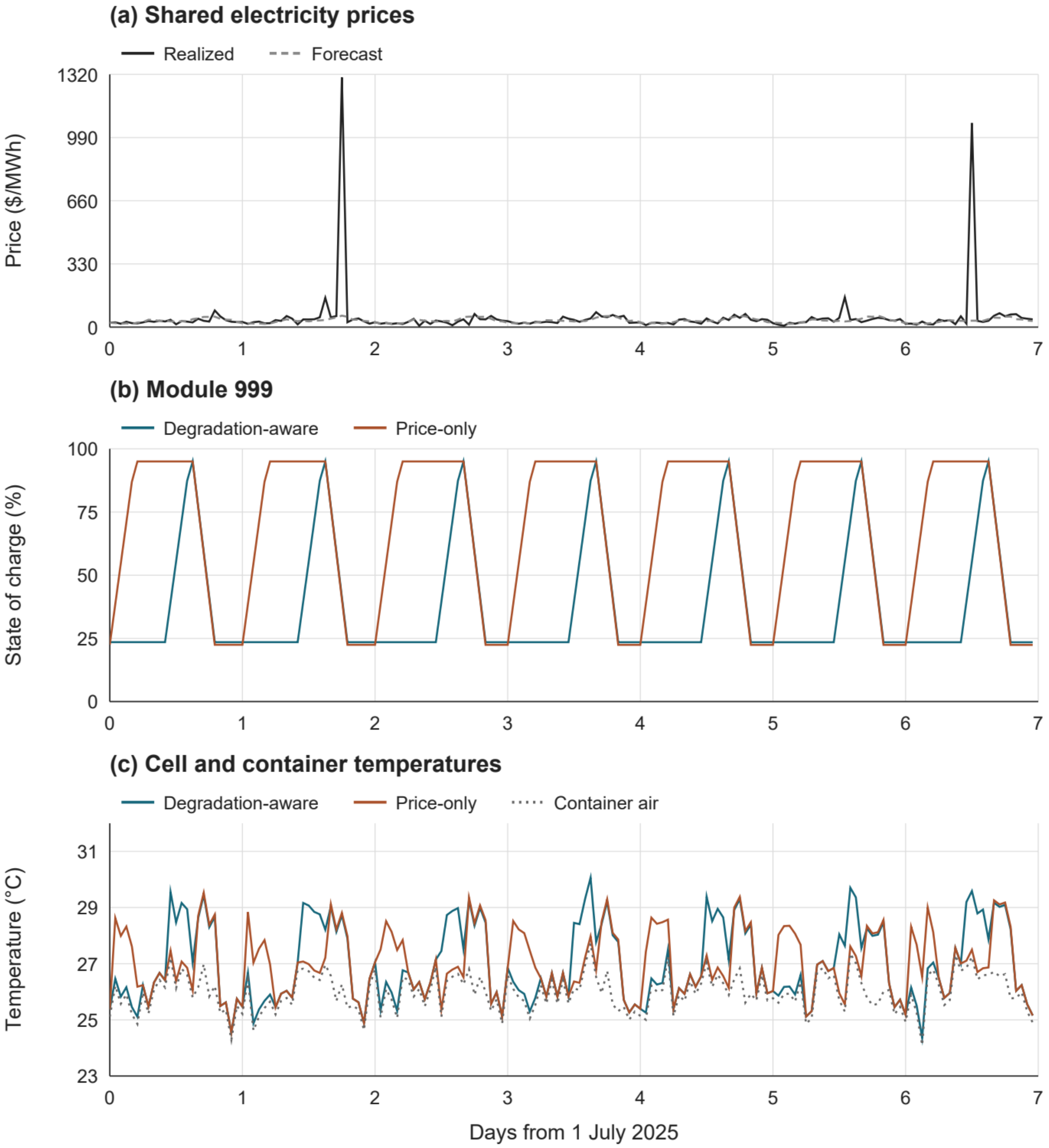

Figure 2. Hourly operation of matched module 999 from 1 to 7 July 2025. Both rules receive the same realized and forecast prices (a). Their different charging decisions give different states of charge (b) and cell temperatures (c). The container-air temperature is the same under both rules. The plotted values are the recorded hourly states, and the lines join successive hours.

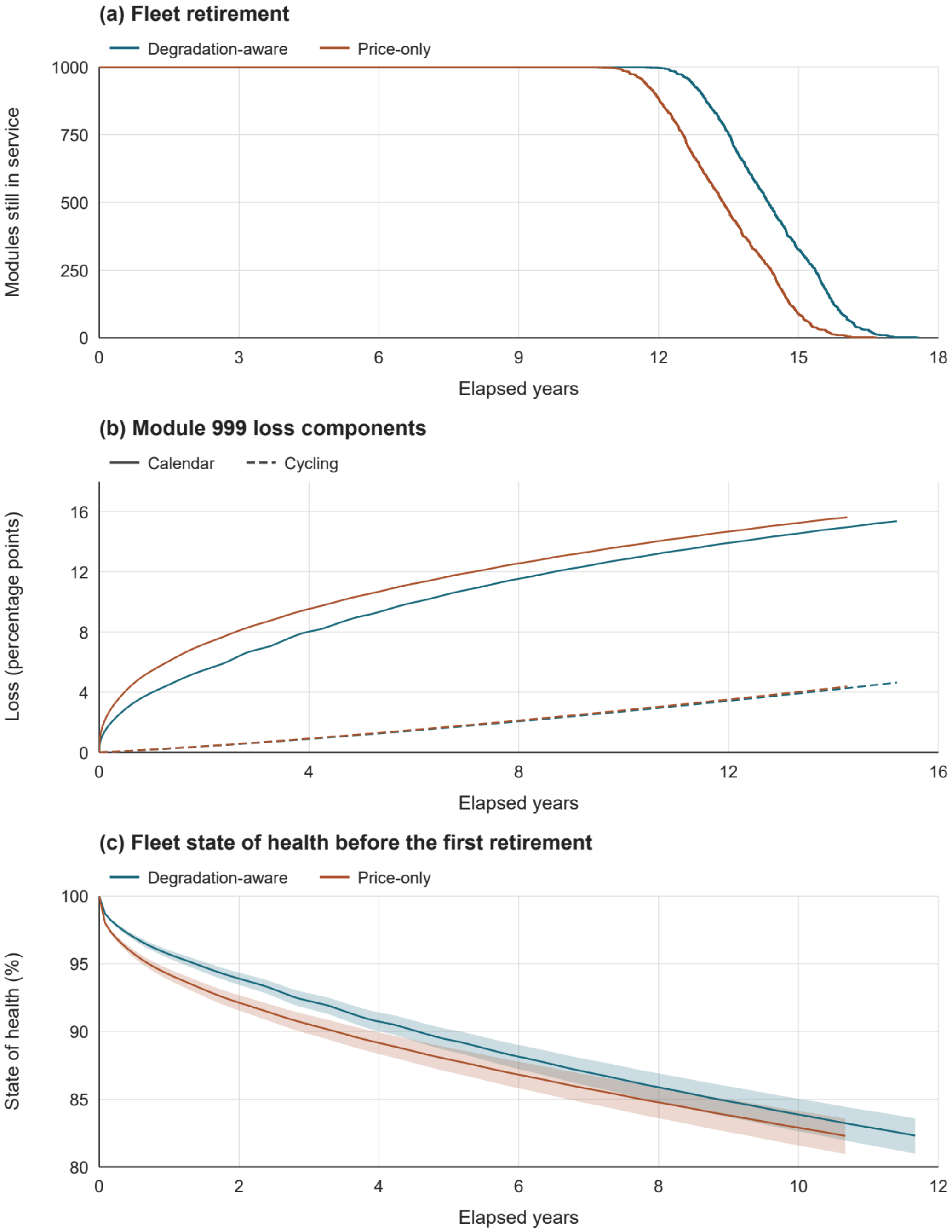

Figure 3. Four-hour operation under the two charging rules. (a) Number of modules still in service, starting from 1,000 under each rule. (b) Calendar and long-term cycling losses of matched module 999, in percentage points of initial capacity. Colors identify the rules as in (a), and each line ends when the module retires under that rule. Break-in loss is zero. (c) Mean state of health of the 1,000 modules under each rule, with a band from the 5th to the 95th percentile, shown until the first retirement under that rule.

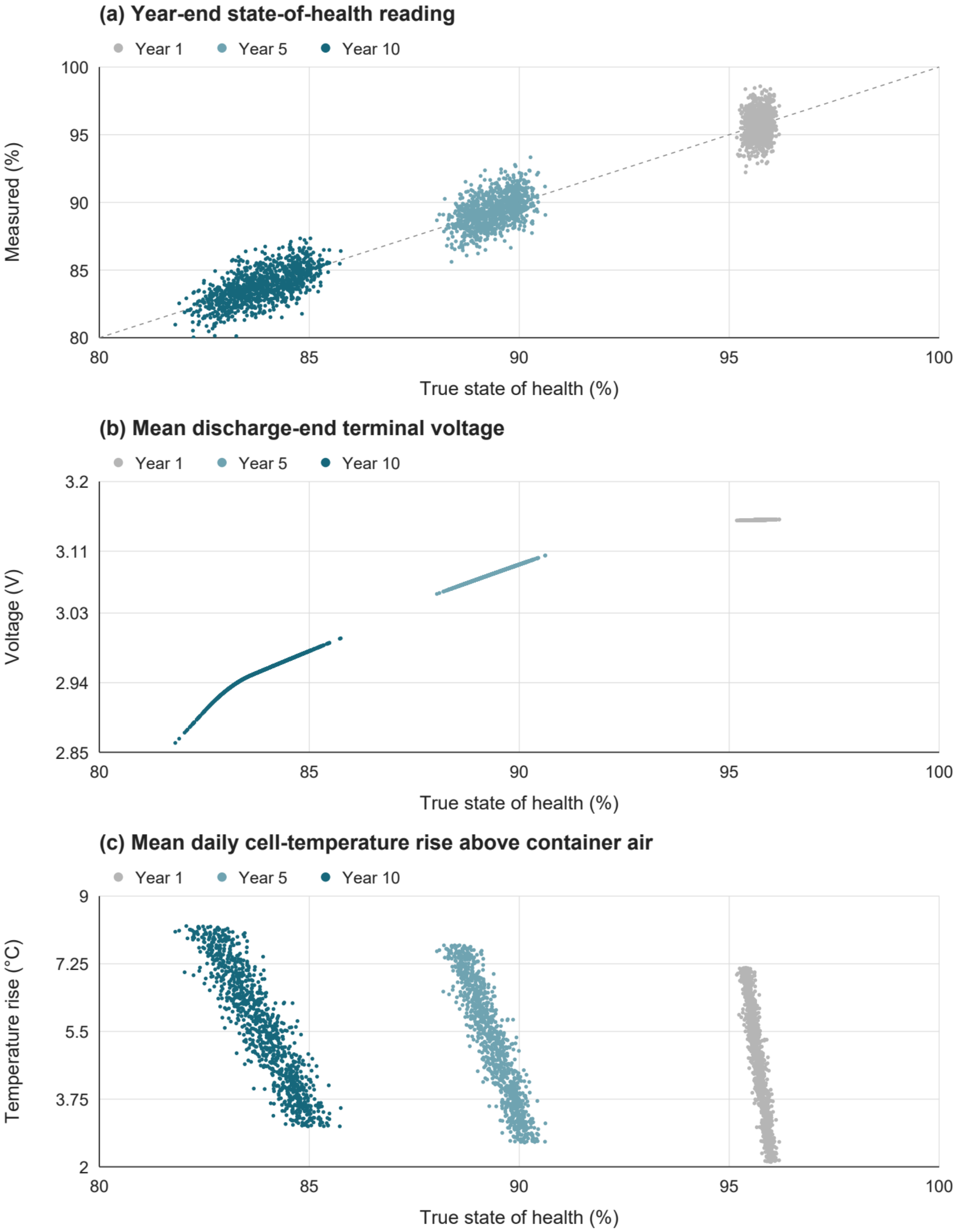

(a) Year-end state-of-health reading
Year 1
Year 5
Year 10
Measured (%)
100
95
90
85
80
80
85
90
95
100
True state of health (%)
(b) Mean discharge-end terminal voltage
Year 1
Year 5
Year 10
Voltage (V)
3.2
3.11
3.03
2.94
2.85
80
85
90
95
100
True state of health (%)
(c) Mean daily cell-temperature rise above container air
Year 1
Year 5
Year 10
Temperature rise (°C)
9
7.25
5.5
3.75
2
80
85
90
95
100
True state of health (%)

Figure 4. Measured quantities against true state of health across the degradation-aware fleet at years 1, 5 and 10; each point is one of the 1,000 modules. (a) The state-of-health reading at the end of the year, which includes the measurement noise of Table 2; the dashed line marks equal reading and true value. (b) The mean over the year of the terminal voltage at the last discharging hour of each day. The voltage follows the prescribed signal rules of Section 2.13, so the relation shows the exported signal rather than an independent measurement. (c) The rise of each day's maximum cell temperature above container air, averaged over the year. This rise is set by rack position (Section 2.12) and the heat rate. Hotter modules age faster. Panels (b) and (c) show the simulated values without measurement noise.

Hours in which SAGE keeps the accumulated calendar loss unchanged (Section 2.9.1) make up 29 of 126,098,158 module-hours under degradation-aware charging and 194 of 117,619,011 module-hours under price-only charging, in 22 and 51 modules, respectively. The calibration reference alone would not have shown them, because such an hour does not occur in its own 125,712 hours. Section S8.2 distinguishes them from the separate hold of the planning reference at retirement (Section 2.6).

A separate test of discharge duration changes only the daily discharge from four hours to two. Every other input is that of the four-hour baseline, including the 6,100 kWh, 1,000 kW hardware, the degradation-aware charging and the matched modules. The shorter discharge lengthens the observed service life. Forty-two of the 1,000 two-hour modules are still above 80% state of health at the 25-year horizon. Their retirement times are right-censored (Section 2.11), so we do not report a mean lifetime. Since fewer than half of the modules are censored, the median service life is still observed. It is 20.39 years, compared with 14.34 years for the four-hour baseline. In the 958 pairs in which both modules retire, the two-hour module stays in service 6.13 years longer on average. Mean operating revenue per year of observed service is $21,800 for the two-hour fleet and $37,200 for the four-hour baseline. Section S12.4 compares the two fleets' calendar and cycling losses and gives the checks.

## 3.2 Implementation and Output Verification

Each verification report identifies the notebook and parameter file it checked. The current notebook passed 31 checks with the 6,100 kWh release parameters as they stood before calibration. Separate checks on the final calibrated file reconciled its source hashes, schedules, component losses and retirement. They also checked the remaining difference between the accepted degradation price and the revenue divided by capacity loss that this price produces (Section 2.2.7). Revenue recalculated from the saved daily energies and the realized hourly prices matched the calibration reference's revenue to the cent. Table 6 and Section S12.2 separate these checks of the code before calibration from the checks of the accepted calibration and of the completed fleets.

For the degradation-aware, price-only and two-hour fleets, independent reader programs compared each module's saved records with the exported lifetimes and summaries. All three fleets have the same module draws and the same price and weather history. The parameters each fleet actually used differ only in the declared charging rule or discharge duration. The hourly records of selected modules reproduce their component losses, retirement, energy and revenue. For the two-hour fleet, the checks also confirm the 42 censored modules, and a scan of its 180,588,283 module-hours finds zero hours in which SAGE keeps the calendar loss unchanged (Section 2.9.1). They detect two deliberate errors, module pairs offset by one module and a price and weather history offset by one hour. These checks show that the outputs of the reported runs are consistent with one another.

Table 6. Verification of the 6,100 kWh implementation and of its reported outputs. The tests of the code, the checks of the calibration and the checks of the completed fleets each have their own scope.

| Check | Configuration | Comparison | Result | Scope |
| --- | --- | --- | --- | --- |
| Current release | 6,100 kWh; 25 °C / 80%; pre-calibration | Input identity, candidate scoring and physical accounting | 31 checks pass | Identified release configuration |
| Accepted calibration | Final calibrated 6,100 kWh reference | Schedules, losses, retirement and reconstructed revenue | Reconciled; Section S12.2 | Saved reference calculation |

| Check | Configuration | Comparison | Result | Scope |
| --- | --- | --- | --- | --- |
| Completed fleets | Paired degradation-aware, price-only and two-hour fleets | Module draws, price and weather histories and selected hourly records | Reconciled; Sections S12.2 and S12.4 | Outputs of the reported runs |

## 3.3 Field Observations and the Fade Rate of the Calibration Reference

Comparing SAGE with a field record requires that both use the same measure of capacity over comparable periods of observation. It also requires that the chemistry, temperature and operating history of the field system be known.

Published field records report different rates of capacity loss under different operating conditions. Periodic capacity tests by Figgener et al. showed that their lithium iron phosphate home storage systems lost an average of 2.2 percentage points of usable *charge* capacity a year and the nickel manganese cobalt systems 3.2 points, at about 200 equivalent full cycles a year[6]. The Herdecke system, which also uses nickel manganese cobalt cells, is modeled to lose 1.55% a year at 280 equivalent full cycles a year[42]. For a lithium titanate system in Hawaii, Dubarry et al. estimated a loss of 5 to 10% of *charge* capacity after three years of frequency response and about 5,000 equivalent full cycles; this is not the loss of system *energy* capacity[9].

Gräf et al.[42] estimated the degradation of the Herdecke system from its measured operating records. The system provides frequency containment reserve, which regulates grid frequency through frequent adjustments of battery power. Packs near the top of its racks run hotter and are predicted to degrade faster than packs near the bottom.

Gräf et al. report 280 equivalent full cycles a year for Herdecke's frequency containment reserve operation, but they do not state the capacity on which that count is based. SAGE bases its cycle count on the module's nominal energy (Section 2.9.2), so the two counts cannot be matched exactly (Section S15).

At Herdecke, the annual average temperature exceeded 32 degrees Celsius in the hottest packs and was 23 to 24 degrees in the coolest rows. Gräf et al. inferred the degradation rates at these temperatures from the operating record with a model. The relation between rack temperature and predicted loss therefore provides context, but it does not independently validate SAGE's aging law[42].

The lithium iron phosphate home systems studied by Figgener et al.[6] include cells from the same family as those whose aging data were used to fit the source model (Section 2.9). Their study reports both charge-based and energy-based health estimates. The fade rates of Figgener et al. quoted above refer to usable *charge* capacity, the charge available within the limits set by the battery management system, expressed relative to the module's nominal capacity. SAGE reports the loss of *energy* capacity as a fraction of each module's initial energy capacity. Having the same chemistry and a similar number of cycles a year does not make these two measures interchangeable. A numerical ratio of the two fade rates would require the same measure of capacity, divided by the same reference capacity, over the same interval of age.

The SAGE calibration reference loses 1.39 percentage points of its initial energy capacity a year, averaged over its 14.35-year service life. Calendar aging accounts for 1.10 points a year and long-term cycling for 0.29 (Table 4). These are averages over one simulated history, and they describe a different capacity from the one to which the quoted rates of Figgener et al. refer.

Figgener et al. measured battery housing and room temperatures but did not measure cell temperature. The mean housing temperature of their lithium iron phosphate systems, read from their Figure 1f, was about 23 to 24 degrees Celsius. Their systems store energy generated at each home for use in that home, which gives state-of-charge histories different from those of daily arbitrage. These records alone cannot determine how much of a difference in fade is caused by temperature, by state of charge or by the choice of aging law.

Over four years near 25 degrees Celsius, Shamim et al.[89] compared the aging of nickel manganese cobalt cells with that of a 672-cell module made from the same cells. The cells followed thirteen standardized duty cycles, which included calendar aging at fixed states of charge, and the module performed peak shaving. The authors fitted each record with a power law, in which capacity loss grows with time raised to a fitted exponent, after allowing for a time offset and a constant. The cell exponents ranged from 0.25 to 0.46, with a mean of 0.35. They were larger for deeper discharge in peak shaving and for lower state of charge in storage during the calendar-aging tests. The module's exponent was 0.73 for its whole record and 0.47 for its first 1,400 days. A fit with an added term for the knee, the faster loss in the last hundred days, gave 0.44, the same as the cell tested under the same peak-shaving duty cycle. The cell and the module reached comparable total loss with different histories of degradation. The expression calibrated on the cell data underestimated the module's loss as the knee developed.

The fitted exponents therefore depend on the duty cycle, the period of observation and how the fit treats the module's late knee. They do not establish a separate physical law for each duty cycle, or for the cell and the module.

## 3.4 Verification Versus Validation

Verification tests whether the code calculates what the model's equations specify, as in Section 3.2. Validation compares the model's predictions with independent measurements from a real system. We have not performed that validation for the present SAGE configuration.

A validation test would use the measured operating history of a real system to predict its capacity. It would then compare that prediction with independent measurements of the same kind of capacity and report the uncertainty of both. Fitting an aging model to those measurements would be calibration, and validation would then require separate data. Even for systems with complete operating records[90], health is usually estimated from occasional reference tests, not from a continuous measurement of capacity.

SAGE measures accumulated cycling by energy throughput (Section 2.9.2). Throughput has a clear physical meaning, but that does not make it the most appropriate predictor of cycling aging. Different histories of current and voltage can produce the same total throughput.

The aging calculations can be replaced when a better-supported description of aging becomes available. Each replacement must be verified in the code and validated independently for its intended application.

## 3.5 Computational Requirements

SAGE runs as a Python notebook and does not require a graphics processor. To construct the shared schedule for each day, it simulates the physical operation of the reference battery for every candidate charging time. The fleet modules then follow that schedule independently of one another. The notebook simulates them one after another, but separate runs can execute at the same time.

The reported fleets ran on one laptop computer with an Intel Core Ultra 7 258V processor (8 cores) and 32 GB of memory, under Python 3.13 with NumPy 2.5, SciPy 1.18 and pandas 3.0. Calibrating the degradation price took six evaluations of the reference battery over its service life, 715 s in all. The degradation-aware, price-only and two-hour fleets then ran at the same time as separate processes, each simulating its own modules one after another. The fleet times below are elapsed times with the computer shared among the three, not times for a single process running alone. Each fleet took 130 to 163 s to construct its price and weather history and shared schedule. Simulating its 1,000 modules took 6,905 s for the price-only fleet, 7,340 s for the degradation-aware fleet and 10,291 s for the two-hour fleet, or 6.9 to 10.3 s per module at hourly resolution over service lives of up to 25 years. Writing the complete hourly records took longer than the simulation, 10,433 to 13,680 s per fleet. Peak memory was not measured.

# 4. FUTURE IMPROVEMENTS

Future work should first test the aging assumptions discussed in Sections 2.9 and 3.4. Experiments that vary the history of storage and cycling could establish whether calendar and cycling losses can be added independently, as SAGE assumes (Section 2.9.3).

Those tests should measure the loss of energy capacity under the operating conditions of a BESS, which are quite different from those in most published studies. They should also guide changes to the aging laws. Generating data over much longer periods, such as decades, should be a priority.

The operating histories could also be improved by retaining heat in the cells from one operating period to the next (Section 2.8.4) and by letting a scarcity event last for several successive hours (Section 2.4). These changes would let us test how rest periods and long price events affect dispatch and aging. Services faster than the hourly timestep would require shorter timesteps and suitable operating data. Section 3.1 uses paired fleets to value one equipment decision for an owner, an HVAC unit that keeps the container air closer to its setpoint. The companion paper (Section 2.14) ranks the container-air setpoint second among the inputs that affect average service life. Modeling the electricity that the cooling consumes would add its cost to the HVAC comparison of Section 3.1.

The scheduler could check the available energy and the expected operating limits before setting each discharge request, instead of always requesting rated power (Section 2.2.1). Coordinating charging and discharging among modules could also delay early retirements and narrow the spread of retirement times. Since faster degradation of the healthier modules could also narrow that spread, any benefit should be assessed together with the energy delivered and the revenue.

With delivery obligations added, a module's useful life could be judged by whether it still provides the power, duration and hours of service that are required. Contract payments and charges for any shortfall would then determine the earnings. Other services would need their own operating constraints and payment rules.

This study retires a module when its energy capacity reaches 80% of its initial value. Future SAGE work will offer retirement criteria for specific applications, based on the power and duration required, reliability, and the economics of continued operation. We will also compare retirement with augmentation, which adds storage to an existing installation later, and with replacement.

# 5. CONCLUSIONS

SAGE generates hourly operating histories for fleets of grid-scale battery modules, with a known simulated state of health for every module. It chooses one shared schedule using a simulated reference battery that remains the planning reference throughout, and each module follows that schedule within its own capacity, efficiency and temperature limits. These histories support controlled tests of algorithms and comparisons of operating choices under declared assumptions.

The specified scenario has a nominal energy capacity of 6,100 kWh and a power of 1,000 kW per module, with container air centered at 25 degrees Celsius. In this scenario, every module in both four-hour fleets reaches 80% state of health within 25 years. Compared with price-only charging, degradation-aware charging increases the mean simulated life by 0.97 years, from 13.4 to 14.4 years, and the mean energy delivered per module by 1.41 GWh. Mean operating revenue per service year falls from $40,900 to $37,200. Under these conditions, the calibrated degradation price therefore lengthens service life but lowers operating revenue.

We checked the identity of the inputs, the scheduler's candidate scoring, the accounting of the loss components, the agreement of forecast and executed days, the physical limits and the saved outputs (Sections 3.2 and S12.2). These checks are separate from comparisons with field observations. SAGE uses the aging coefficients of the source model without adjustment. Applying the source model's fractional loss of charge capacity to energy capacity remains an assumption, as does using its fitted curves outside the range of the source experiments. SAGE makes those assumptions explicit.

Funding

This material is based upon work supported by the U.S. Department of Energy, Office of Electricity (OE), Energy Storage Division.

# Data Availability Statement

The SAGE code, the parameter files of the three fleets, the parameter provenance record, the calibration record and the scripts used for the reported runs are available at https://github.com/Steve-Harris-LBL/SAGE and archived at Zenodo (DOI 10.5281/zenodo.25431387). The simulated fleets reported here, with the calibration and scoring outputs, are archived at Zenodo (DOI 10.5281/zenodo.25431476). The complete hourly records of every module, 18 to 27 GB per fleet and about 64 GB in all, are not archived; the runs are seeded, and the archived code regenerates them.

# Acknowledgments

During the preparation of this manuscript and study, the authors used Claude and Claude Code (Anthropic) and ChatGPT and Codex (OpenAI) for drafting and editing text, for writing and checking analysis code, and for verifying reported numbers against the simulation records. They used Undermind for literature search. The authors have reviewed and edited the output and take full responsibility for the content of this publication.

# Conflicts of Interest

The authors declare no conflicts of interest.

# SAGE: Synthetic Aging for a Grid Environment

**Supplementary Information**

Stephen J. Harris, Paolo Esquivel, and Paul Gasper

## S1. Role and scope of this Supplementary Information

This Supplementary Information states the governing equations, parameter values and numerical conventions. It identifies the executed model and the evidence supporting each reported calculation. Section S12.3 describes how to reproduce the reported runs with the archived code.

The configured values appear in Table S1. Derived quantities follow from those settings and equations; measured quantities come from executed simulations. The reference capacity model retains Gasper et al.'s fitted calendar and cycling coefficient groups from the authors' released implementation. Physical and operating settings define a hypothetical system. SAGE does not fit that system's aging coefficients to field capacity records.

Every C-rate in this document names the capacity it is referenced to. Rates referenced to nominal energy and rates referenced to the usable state-of-charge window differ by about 11% at beginning of life, and by far more at end of life (Section S6).

The state-of-charge, state-of-health and temperature channels pair simulated truth with configurable noise. They allow a proposed measurement or estimation procedure to be tested within that declared model. The voltage and current channels have the physical restrictions of Section S10.

The market structure and the operator's belief about that structure are set separately. A controlled comparison can vary either setting, but in the static price model changing market volatility also changes forecast noise, and in the evolving model changing the scarcity probability settings does (Section S4). The comparison must identify which forecasts or error distributions remain fixed.

Fleet outcomes describe modules sharing one price and weather history and one schedule. A module still in service at the observation horizon has a known simulated retained capacity and a censored retirement time. The retirement indicator must accompany any summary of service duration.

SAGE combines prescribed equations with retrieved, fitted and chosen parameter values. It can generate conditions outside historical records, such as a different price structure or weather year. Generating such a scenario does not establish the validity of its aging laws or parameters there.

## S2. Complete parameter specification

Table S1 gives every supplied parameter in the calibrated baseline bundle, including values that the loader requires for inactive legacy inputs. The parameter_provenance.csv file assigns each parameter a provenance class (retrieved, fitted, chosen, assumed, convention or defined) and records its source and any derivation. Section S12.3 identifies the executable and parameter files. All source coefficient groups are retained at full precision.

**Table S1. Complete parameter specification.** Names are the identifiers used in the configuration file sage_params.csv. Values are the baseline configuration.

### *Battery specification and sizing*

| Name | Type | Value | Description |
| --- | --- | --- | --- |
| capacity_kwh | float | 6100 | Chosen nominal energy capacity, kWh; rounded above the four-hour service minimum at 80% state of health (Section S6). |
| export_years | int | 25 | Number of years of hourly record to export |

| Name | Type | Value | Description |
| --- | --- | --- | --- |
| initial_soc | float | 0.5 | Initial state of charge when the module is turned on |
| num_discharge_hours | float | 4 | Number of hours in a single discharge |
| P_ch | float | 1000 | Nameplate charging power kW. Equal to P_dis in the baseline configuration; the equality is a configured value and is not enforced by the code |
| P_dis | float | 1000 | Nameplate discharging power kW |
| simulation_start_date | str | 1/1/2025 0:00 | Simulation start timestamp |
| simulation_years | int | 25 | Duration of the simulation in years |
| SoC_max_BOL | float | 0.95 | Maximum allowed SOC at BOL |
| SoC_max_EOL | float | 0.95 | Maximum allowed SOC at EOL |
| SoC_min_BOL | float | 0.05 | Minimum allowed SOC at BOL |
| SoC_min_EOL | float | 0.05 | Minimum allowed SOC at EOL |
| SoH_EOL | float | 0.8 | State of health at service retirement; chosen operational convention, not a safety boundary. |

### ***Round-trip efficiency***

| Name | Type | Value | Description |
| --- | --- | --- | --- |
| eta_charge_bol | float | 0.95 | Charge efficiency at beginning of life. Assumed symmetric with the discharge side; it is not based on a charge-side measurement. |
| eta_charge_eol | float | 0.9166666666666666 | Charge efficiency at 80% state of health; endpoint of a linear decline with state of health from eta_charge_bol (main Section 2.10 gives the origin of the value). |
| eta_discharge_bol | float | 0.95 | Discharge efficiency at BOL |
| eta_discharge_eol | float | 0.9166666666666666 | Discharge efficiency at 80% state of health; efficiency declines linearly with state of health from eta_discharge_bol to this value (Section S6; main Section 2.10 gives the origin of the value). |

### ***Calendar aging***

| Name | Type | Value | Description |
| --- | --- | --- | --- |
| alpha_cal | float | 0.0 | Inactive legacy input in the complete Gasper mode; loader requires the displayed value. |

| Name | Type | Value | Description |
| --- | --- | --- | --- |
| beta_cal | float | 1.0 | Inactive legacy input in the complete Gasper mode; loader requires the displayed value. |
| calendar_anchor_horizon_years | float | 1.0 | Inactive legacy input in the complete Gasper mode; loader requires the displayed value. |
| calendar_fade_at_horizon | float | 0.0 | Inactive legacy input in the complete Gasper mode; loader requires the displayed value. |
| E_a_cal | float | 0.0 | Inactive legacy input in the complete Gasper mode; loader requires the displayed value. |
| SoC_ref | float | 0.5 | Inactive legacy input in the complete Gasper mode; loader requires the displayed value. |
| t_formation_hours | float | 0.0 | Inactive legacy input in the complete Gasper mode; loader requires the displayed value. |
| calendar_model | str | gasper2022 | Calendar formulation selector; gasper2022 selects the complete source model. |

| Name | Type | Value | Description |
| --- | --- | --- | --- |
| calendar_loss_scale | float | 1.0 | Dimensionless multiplier of the complete calendar-loss curve; source amplitude at 1. |
| gasper_q2 | float | 0.000130510034211874 | Calendar inverse-timescale coefficient, $day^{-1}$. |
| gasper_q1_b0 | float | 0.98968715129359 | Source calendar-amplitude coefficient in $q_1(T,U_a)$; Section S8.1. |
| gasper_q1_b1 | float | -2881067.56019324 | Source calendar-amplitude coefficient in $q_1(T,U_a)$; Section S8.1. |
| gasper_q1_b2 | float | 8742.06309157261 | Source calendar-amplitude coefficient in $q_1(T,U_a)$; Section S8.1. |
| gasper_q3_b0 | float | 0.000332850281062177 | Source calendar-shape coefficient in $q_3(T,U_a)$; Section S8.1. |
| gasper_q3_b1 | float | 734553185711.369 | Source calendar-shape coefficient in $q_3(T,U_a)$; Section S8.1. |
| gasper_q3_b2 | float | -2.8216157562078e-06 | Source calendar-shape coefficient in $q_3(T,U_a)$; Section S8.1. |
| gasper_q3_b3 | float | -3284991315.45121 | Source calendar-shape coefficient in $q_3(T,U_a)$; Section S8.1. |

| Name | Type | Value | Description |
| --- | --- | --- | --- |
| gasper_q3_b4 | float | 0.0012722759365729 | Source calendar-shape coefficient in $q_3(T,U_a)$; Section S8.1. |
| gasper_anode_x0 | float | 0.0085 | Source graphite anode-potential mapping coefficient; Section S8.1. |
| gasper_anode_x1 | float | 0.78 | Source graphite anode-potential mapping coefficient; Section S8.1. |
| gasper_anode_offset | float | 0.6379 | Source graphite anode-potential mapping coefficient; Section S8.1. |
| gasper_anode_exp_amp | float | 0.5416 | Source graphite anode-potential mapping coefficient; Section S8.1. |
| gasper_anode_exp_rate | float | -305.5309 | Source graphite anode-potential mapping coefficient; Section S8.1. |
| gasper_anode_tanh1_amp | float | -0.044 | Source graphite anode-potential mapping coefficient; Section S8.1. |
| gasper_anode_tanh1_center | float | 0.1958 | Source graphite anode-potential mapping coefficient; Section S8.1. |

| Name | Type | Value | Description |
| --- | --- | --- | --- |
| gasper_anode_tanh1_width | float | 0.1088 | Source graphite anode-potential mapping coefficient; Section S8.1. |
| gasper_anode_tanh2_amp | float | -0.1978 | Source graphite anode-potential mapping coefficient; Section S8.1. |
| gasper_anode_tanh2_center | float | 1.0571 | Source graphite anode-potential mapping coefficient; Section S8.1. |
| gasper_anode_tanh2_width | float | 0.0854 | Source graphite anode-potential mapping coefficient; Section S8.1. |
| gasper_anode_tanh3_amp | float | -0.6875 | Source graphite anode-potential mapping coefficient; Section S8.1. |
| gasper_anode_tanh3_center | float | -0.0117 | Source graphite anode-potential mapping coefficient; Section S8.1. |
| gasper_anode_tanh3_width | float | 0.0529 | Source graphite anode-potential mapping coefficient; Section S8.1. |
| gasper_anode_tanh4_amp | float | -0.0175 | Source graphite anode-potential mapping coefficient; Section S8.1. |

| Name | Type | Value | Description |
| --- | --- | --- | --- |
| gasper_anode_tanh4_center | float | 0.5692 | Source graphite anode-potential mapping coefficient; Section S8.1. |
| gasper_anode_tanh4_width | float | 0.0875 | Source graphite anode-potential mapping coefficient; Section S8.1. |

### ***Cycling aging***

| Name | Type | Value | Description |
| --- | --- | --- | --- |
| beta_cyc | float | 1.0 | Inactive legacy input in the complete Gasper mode; loader requires the displayed value. |
| E_a_cyc | float | 0 | Inactive legacy input in the complete Gasper mode; loader requires the displayed value. |
| k_cyc | float | 0 | Inactive legacy input in the complete Gasper mode; loader requires the displayed value. |
| gasper_a0 | float | -6.81260579372875e-06 | Long-term cycling offset $a_0$ in Equation (16); source coefficient. |
| gasper_a1 | float | 2.59615973160844e-05 | Long-term cycling depth coefficient $a_1$; source coefficient. |

| Name | Type | Value | Description |
| --- | --- | --- | --- |
| gasper_a2 | float | 2.11559710307295e-06 | Long-term cycling exponential coefficient $a_2$; source coefficient. |
| gasper_beta | float | 1.12847759334355 | Long-term cycling exponent β_g; dimensionless source coefficient. |
| cycle_model | str | gasper2022 | Cycling selector; gasper2022 includes long-term and gated break-in loss. |
| cycle_loss_scale | float | 1 | Dimensionless multiplier of both cycling-loss curves; source amplitudes at 1. |
| gasper_breakin_efc_per_day | float | 2.0 | Inclusive daily exposure threshold for break-in, in equivalent full cycles per day, as in the source paper. |
| gasper_skew_center | float | 0.5 | Center of the two source skew factors in fractional SOC and depth. |
| gasper_q8 | float | 0.00303553871631028 | Break-in inverse-exposure coefficient, $EFC^{-1}$. |
| gasper_q9 | float | 1.43752162947637 | Break-in shape exponent; dimensionless. |
| gasper_q7_b0 | float | 0.582258029148225 | Source break-in amplitude or skew-factor coefficient; Section S8.3. |

| Name | Type | Value | Description |
| --- | --- | --- | --- |
| gasper_q7_soc_skew | float | 0.0583128906965484 | Source break-in amplitude or skew-factor coefficient; Section S8.3. |
| gasper_q7_soc_width | float | 0.208738181522897 | Source break-in amplitude or skew-factor coefficient; Section S8.3. |
| gasper_q7_dod_skew | float | -3.80744333129564 | Source break-in amplitude or skew-factor coefficient; Section S8.3. |
| gasper_q7_dod_width | float | 1.1612626042821 | Source break-in amplitude or skew-factor coefficient; Section S8.3. |
| gasper_q7_dod_growth | float | 25.4130804598602 | Source break-in amplitude or skew-factor coefficient; Section S8.3. |

### *Container and rack thermal model*

| Name | Type | Value | Description |
| --- | --- | --- | --- |
| calibrated_temp_rise_rated | float | 2 | Declared beginning-of-life cell temperature rise in degrees Celsius at rated grid-side discharge power and beginning-of-life efficiency. A site assumption for a thermally managed container; the provenance record does not cite a measurement. That condition is C/5.80 referenced to nominal energy and C/5.22 referenced to the usable state-of-charge window. The thermal resistance coefficient of Section S7.2 is derived from it. |
| container_attenuation | float | 0.0833 | Fraction of outdoor swing that penetrates container |
| container_baseline | float | 25 | Chosen container-air setpoint, degrees Celsius; Section S7.1. |
| T_BPT | float | 18.333 | Balance point where HDDs and CDDs are zero, °C |

| Name | Type | Value | Description |
| --- | --- | --- | --- |
| T_cell_max | float | 55 | Assumed cell temperature limit, °C. Charge and discharge power are derated so that operating heat does not raise the cell temperature above it (Section S7.3); the cell temperature is not clipped and is above the limit when the container temperature and rack offset alone exceed it. A declared typical limit without a chemistry-specific source |
| vertical_temp_gradient_C | float | 5 | Temperature gradient bottom to top of rack, °C |

### *Outdoor weather*

| Name | Type | Value | Description |
| --- | --- | --- | --- |
| beta_weather_cdd | float | 0.5 | Price increase in $/MWh per degree by which the hour's outdoor temperature exceeds T_BPT |
| beta_weather_hdd | float | 0.1 | Price increase in $/MWh per degree by which the hour's outdoor temperature is below T_BPT |
| cdd_shift_threshold | float | 4 | CDD threshold to classify as hot day |
| hdd_shift_threshold | float | 4 | HDD threshold to classify as cold day |

| Name | Type | Value | Description |
| --- | --- | --- | --- |
| hot_day_threshold | float | 32 | Temperature threshold for hot-day effects (°C) |
| seasonal_peak_day | float | 200 | Day of year of the seasonal temperature peak |
| sigma_outdoor_forecast | float | 1.5 | Day-ahead outdoor forecast error °C |
| sigma_outdoor_noise | float | 2 | Weather noise std dev °C |
| sigma_temp_forecast | float | 0.5 | Noise added to the day-ahead container-temperature forecast, °C, in addition to the attenuated outdoor forecast error |
| sigma_temp_noise | float | 0.5 | HVAC control imprecision inside the container, such as setpoint hunting and door openings, applied to the container temperature the cells see. It is not weather (sigma_outdoor_noise) and not sensor error (the export-time term sigma_temp_meas). |
| T_outdoor_amp_diurnal | float | 6 | Daily swing ±°C (afternoon vs night) |
| T_outdoor_amp_seasonal | float | 12 | Seasonal swing ±°C (summer vs winter) |
| T_outdoor_mean | float | 22 | Annual mean outdoor temperature °C |

| Name | Type | Value | Description |
| --- | --- | --- | --- |
| T_phase_shift_hours | float | 14 | Peak temperature hour (2PM) |

### *Price inputs: monthly and hourly baseline*

| Name | Type | Value | Description |
| --- | --- | --- | --- |
| base_price_profile | list | 45, 40, 38, 35, 35, 40, 55, 75, 70, 65, 60, 55, 50, 50, 55, 70, 90, 110, 120, 115, 95, 80, 70, 60 | Hourly price profile hours 0 to 23 |
| price_baseline_monthly | list | 30, 28, 25, 30, 35, 40, 55, 65, 45, 35, 30, 32 | Monthly baseline price level January to December ($/MWh) |
| price_mean_monthly | list | 21.5, 21.0, 21.5, 22.5, 24.0, 25.5, 26.5, 27.0, 26.5, 25.5, 24.0, 22.5 | Target monthly mean prices January to December |
| price_model | str | legacy | Price model selector. legacy is the static-peak model and is the baseline value; basis is the nonstationary basis-function model with secular evolution and a lagged-belief forecast. |

| Name | Type | Value | Description |
| --- | --- | --- | --- |
| target_volatility_monthly | list | 0.30, 0.30, 0.30, 0.30, 0.30, 0.30, 0.30, 0.30, 0.30, 0.30, 0.30, 0.30 | Target coefficient of variation of the ordinary noise about the hour's weather-adjusted base price, static (legacy) price model. Scarcity spikes and clipping also affect the realized price distribution. This input is not its measured coefficient of variation. |

### *Price inputs: evening peak and its drift*

| Name | Type | Value | Description |
| --- | --- | --- | --- |
| A_eve | float | 40 | Baseline amplitude of evening peak ($/MWh) |
| delta_mu_eve_max | float | 4 | Maximum later drift of evening peak hour |
| hot_day_eve_amp_boost | float | 15 | Additional evening-peak amplitude on hot days ($/MWh) |
| k_mu_eve | float | 0.15 | Rate constant for evening-peak drift |
| mu_eve_0 | float | 17 | Initial center hour of evening peak |
| sigma_eve | float | 2 | Width of evening peak (hours) |
| sigma_eve_hot_boost | float | 1 | Additional evening-peak width on hot days (hours) |

### *Price inputs: winter morning peak*

| Name | Type | Value | Description |
| --- | --- | --- | --- |
| A_morn | float | 25 | Amplitude of winter morning peak ($/MWh) |
| cold_activation_threshold | float | 5 | Temperature threshold for cold activation (°C) |
| cold_activation_width | float | 3 | Sigmoid width for cold activation (°C) |
| cold_day_peak_shift | int | -1 | Required by the loader but not used in any calculation; formerly shifted the daily peak earlier on cold days. Kept so that parameter files from earlier runs still load |
| hot_day_peak_shift | int | 3 | Required by the loader but not used in any calculation; formerly shifted the daily peak later on hot days. Kept so that parameter files from earlier runs still load |
| morning_peak_hour | int | 7 | Required by the loader but not used in any calculation; center hour of the removed legacy morning peak. Kept so that parameter files from earlier runs still load |

| Name | Type | Value | Description |
| --- | --- | --- | --- |
| morning_peak_magnitude | float | 0.3 | Required by the loader but not used in any calculation; height of the removed legacy morning peak as a fraction of base price. Kept so that parameter files from earlier runs still load |
| morning_peak_width | float | 2 | Required by the loader but not used in any calculation; width of the removed legacy morning peak in hours. Kept so that parameter files from earlier runs still load |
| mu_morn | float | 7 | Center hour of winter morning peak |
| sigma_morn | float | 1.5 | Width of winter morning peak (hours) |
| winter_gate_center_doy | float | 15 | Day-of-year center for winter gate |
| winter_gate_width_doy | float | 75 | Width of winter gate (days) |

### ***Price inputs: midday price suppression and evening shoulder***

| Name | Type | Value | Description |
| --- | --- | --- | --- |
| A_shoulder_0 | float | 2 | Initial amplitude of late-evening shoulder ($/MWh) |
| A_solar_0 | float | 5 | Initial amplitude of midday price suppression ($/MWh magnitude) |

| Name | Type | Value | Description |
| --- | --- | --- | --- |
| delta_A_shoulder_max | float | 20 | Maximum growth in late-evening shoulder amplitude |
| delta_A_solar_max | float | 30 | Maximum growth in midday price suppression amplitude |
| k_shoulder | float | 0.1 | Rate constant for shoulder growth |
| k_solar | float | 0.12 | Rate constant for growth of the midday price suppression |
| mu_shoulder | float | 21.5 | Center hour of late-evening shoulder |
| mu_solar | float | 13 | Center hour of midday price suppression |
| sigma_shoulder | float | 1 | Width of late-evening shoulder (hours) |
| sigma_solar | float | 2.5 | Width of midday price suppression (hours) |

### *Price inputs: volatility, scarcity and bounds*

| Name | Type | Value | Description |
| --- | --- | --- | --- |
| gamma_spike | float | 0.0025 | Mean hourly spike probability, static (legacy) price model |
| k_scarcity | float | 0.1 | Rate constant for scarcity-probability decay |
| k_vol | float | 0.08 | Rate constant for volatility decay |
| p_scarcity_0 | float | 0.015 | Initial hourly probability of scarcity spike |
| p_scarcity_floor | float | 0.003 | Asymptotic floor for scarcity probability |

| Name | Type | Value | Description |
| --- | --- | --- | --- |
| pareto_shape | float | 1.4 | Spike shape parameter |
| price_ceiling | float | 5000 | Maximum allowed price ($/MWh); ERCOT offer cap |
| price_floor | float | -50 | Lower clipping bound for realized and forecast prices under the evolving (basis) price model ($/MWh) |
| price_floor_static | float | 0 | Lower clipping bound for realized and forecast prices under the static (legacy) price model |
| scarcity_base_mag | float | 80 | Base magnitude for scarcity spikes ($/MWh) |
| scarcity_pareto_shape | float | 1.4 | Pareto shape parameter for scarcity spike magnitudes |
| sigma_vol_0 | float | 25 | Initial additive volatility sigma ($/MWh) |
| sigma_vol_floor | float | 8 | Asymptotic floor for volatility sigma ($/MWh) |
| spike_base_magnitude | float | 100 | Base multiplier for Pareto spike magnitudes $/MWh |
| spike_cdd_efold_k | float | 0.2878 | Spike probability e-folding per cooling degree-hour |

| Name | Type | Value | Description |
| --- | --- | --- | --- |
| spike_cdd_multiplier | float | 1.5 | Required by the loader but not used in any calculation; hot-day multiplier of the replaced spike process. Kept so that parameter files from earlier runs still load |
| spike_hdd_multiplier | float | 1.2 | Required by the loader but not used in any calculation; cold-day multiplier of the replaced spike process. Kept so that parameter files from earlier runs still load |
| spike_hour_amplitude | float | 33 | Peak-hour spike weight amplitude above the flat baseline |
| spike_hour_centre | float | 18.0 | Hour of day at the center of the spike-probability Gaussian |
| spike_hour_width | float | 2.75 | Width in hours of the spike-probability Gaussian |
| spike_temp_threshold | float | 4 | Required by the loader but not used in any calculation; degree-day trigger of the replaced spike process. Kept so that parameter files from earlier runs still load |

### ***Belief layer and forecasting***

| Name | Type | Value | Description |
| --- | --- | --- | --- |
| forecast_bias_shoulder | float | 0 | Additive forecast bias in shoulder season ($/MWh) |
| forecast_bias_summer | float | 2 | Additive forecast bias in summer ($/MWh) |
| forecast_bias_winter | float | -1.5 | Additive forecast bias in winter ($/MWh) |
| forecast_secular_lag_years | float | 1 | Lag in secular forecast model (years) |
| forecast_sigma_base | float | 8 | Base forecast noise sigma ($/MWh) |
| forecast_sigma_cold_mult | float | 1.5 | Forecast sigma multiplier on cold days |
| forecast_sigma_hot_mult | float | 1.8 | Forecast sigma multiplier on hot days |
| forecast_sigma_spike_mult | float | 2.5 | Forecast sigma multiplier in elevated spike-risk conditions |
| forecast_skill_fraction | float | 0.1766 | Forecast error width as a fraction of the local volatility width computed from forecast weather, static (legacy) price model |
| forecast_spike_risk_threshold_frac | float | 0.5 | Fraction of p_scarcity_0 used as spike-risk threshold |

### ***Dispatch***

| Name | Type | Value | Description |
| --- | --- | --- | --- |
| charge_scheduler | str | degradation_aware | Shared daily charging selector using the evolving state of the reference battery; Section S5.2. |
| degradation_price_usd_per_unit_fade | float | 2654783.9109476823 | Calculated degradation price, $ per fractional capacity loss, from operating revenue up to retirement or 25 years, whichever comes first; Section S5.2. |
| dispatch_window_end | int | 21 | Latest permitted end of the commanded discharge block. Forecast prices determine the selected start within the admissible window. The distribution of starts must be measured from the executed schedule. |
| dispatch_window_start | int | 0 | Earliest permitted start of the commanded discharge block; charging may begin before it |

### *Fleet heterogeneity*

| Name | Type | Value | Description |
| --- | --- | --- | --- |
| default_gradient_factor | float | 1 | Unreachable. Every call site passes the rack position explicitly, so this fallback is never read and its value does not affect any reported result. Listed for completeness because it is present in the configuration file. |
| fleet_seed | int | 43 | RNG seed for fleet heterogeneity |
| fleet_size | int | 1000 | Number of modules in the fleet |
| hourly_records_kept | int | 1000 | Number of modules, in fleet order, whose full hourly record a run writes, one compressed file per module in the hourly_records folder beside the parameter file; at most fleet_size |
| sigma_manufacturing_quality | float | 0.02 | Coefficient of variation of the per-module degradation-rate multiplier |

### ***Voltage and current export model***

| Name | Type | Value | Description |
| --- | --- | --- | --- |
| current_drift_step_frac | float | 5e-6 | Per-module current-sensor random-walk drift, the standard deviation of its hourly step as a fraction of full-scale current; the cumulative sum restarts at each module boundary |
| current_offset_frac | float | 0.002 | Per-module fixed current-sensor DC offset, drawn once per module from a zero-mean normal distribution whose standard deviation is this fraction of full-scale current, with a local RNG seeded fleet_seed + module index |
| lli_plateau_drop_v_at_eol | float | 0.03333333333333332 | Assumed high-SOC OCV plateau drop at end of life (volts) in OCV_aged = OCV - k[(1-soh)/(1-soh_eol)]w(soc). An order-of-magnitude choice without a source. It shapes the exported voltage and does not enter any degradation term. |
| ocv_aging_soc0 | float | 0.5 | SOC above which the SOH-dependent OCV deformation begins: w(soc) = clip((soc-soc0)/(1-soc0), 0, 1) |

| Name | Type | Value | Description |
| --- | --- | --- | --- |
| ocv_soc_breakpoints | list | 0.0, 0.1, 0.2, 0.3, 0.4, 0.5, 0.6, 0.7, 0.8, 0.9, 1.0 | SOC breakpoints for the LFP OCV interpolation |
| ocv_voltage_breakpoints | list | 2.50, 3.00, 3.20, 3.22, 3.25, 3.26, 3.27, 3.30, 3.32, 3.35, 3.40 | Full-cell LFP open-circuit voltage at the SOC breakpoints (volts, cell scale) |
| resistance_growth_frac_at_eol | float | 0.1466666666666666 | Assumed fractional resistance growth at end of life in R(soh) = terminal_r_ohms(1 + frac[(1-soh)/(1-soh_eol)]). An order-of-magnitude choice without a source. It shapes the exported voltage and does not enter any degradation term. |
| sigma_current_meas | float | 0.01 | Current sensor base fractional noise, multiplicative (fraction of reading) |
| sigma_voltage_meas | float | 0.01 | Voltage sensor base fractional noise, multiplicative (fraction of reading) |
| terminal_hysteresis_v | float | 0.025 | Per-direction latched hysteresis h for the exported terminal voltage (volts, cell scale) |

| Name | Type | Value | Description |
| --- | --- | --- | --- |
| terminal_r_ohms | float | 1.0e-7 | Internal resistance for the exported terminal-voltage IR term, in ohms at cell scale. This is a chosen signal parameter, not a measured resistance. Its voltage contribution depends on the current in the exported trajectory. Section S10 specifies the construction. |

### *Measurement noise and export*

| Name | Type | Value | Description |
| --- | --- | --- | --- |
| measurement_noise_seed | int | 123 | RNG seed for sensor noise in exports |
| sigma_soc_meas | float | 0.02 | SOC error std dev |
| sigma_soh_meas | float | 0.01 | SoH estimation error |
| sigma_temp_meas | float | 0.5 | Temperature sensor noise, °C |

### *Reliability*

| Name | Type | Value | Description |
| --- | --- | --- | --- |
| unscheduled_outage_hourly_prob | float | 0.0001 | Hourly probability of unscheduled outage |

### *Physical constants*

| Name | Type | Value | Description |
| --- | --- | --- | --- |
| phys_kelvin_offset | float | 273.15 | 0 °C in kelvin |
| phys_R_gas | float | 8.314 | Universal gas constant J/(mol·K) |

| Name | Type | Value | Description |
| --- | --- | --- | --- |
| phys_T_ref_kelvin | float | 298.15 | Reference temperature for Arrhenius terms, 25 °C |

### *Random seeds*

| Name | Type | Value | Description |
| --- | --- | --- | --- |
| random_seed | int | 43 | Master RNG seed for reproducibility |

### *Visualization and diagnostic thresholds*

| Name | Type | Value | Description |
| --- | --- | --- | --- |
| viz_cohort_high_percentile | float | 75 | Percentile threshold for high quality cohort |
| viz_cohort_low_percentile | float | 25 | Percentile threshold for low quality cohort |
| viz_efficiency_clip_max | float | 0.99 | Maximum efficiency for clipping |
| viz_efficiency_clip_min | float | 0.8 | Minimum efficiency for clipping |
| viz_hill_k_max | int | 500 | Hill estimator maximum k |
| viz_hill_k_min | int | 20 | Hill estimator minimum k |
| viz_hill_k_step | int | 10 | Hill estimator k step size |
| viz_lifespan_cap | float | 40 | Maximum projected lifespan for sensitivity analysis |
| viz_loglog_exclude_years | float | 0.5 | Years to exclude from log-log regression early transient |
| viz_position_threshold_high | float | 0.75 | Vertical position threshold for top rack cohort |
| viz_position_threshold_low | float | 0.25 | Vertical position threshold for bottom rack cohort |

| Name | Type | Value | Description |
| --- | --- | --- | --- |
| viz_revenue_display_start_year | int | 12 | Start year for revenue divergence plot |
| viz_spike_threshold_multiplier | float | 10 | Multiplier for extreme price detection |
| viz_sqrt_exclude_years | float | 0.1 | Years to exclude from sqrt(t) fits |

## S3. Stochastic generation of prices and weather

### S3.1 Ambient temperature

Outdoor temperature is generated as a deterministic seasonal and daily base with additive noise, computed from the parameters in Table S1 and the run's seed. The seasonal term is a cosine of amplitude T_outdoor_amp_seasonal whose maximum falls on the day of year seasonal_peak_day. The daily term is a cosine of amplitude T_outdoor_amp_diurnal whose maximum falls at hour T_phase_shift_hours.

The weather noise is independent from one hour to the next. This choice avoids specifying a correlation time, but it removes persistent weather fluctuations. We have not measured its effect on lifetime against a model with correlated weather noise.

### S3.2 Realized market price: two price models

The simulator implements two price models, selected by the parameter price_model, whose values are legacy for the static model and basis for the evolving one. The models do not read a price record; both compute the hourly price from the parameter values and the run's seed. The baseline configuration uses a static structural model in which the hourly price is built from a fixed hourly profile with weather coupling and stochastic spikes. The evolving structural model is described in Sections S3.3 to S3.5.

In the legacy model the hourly price is

$$p_t = m(t)\, p_{\text{base}}(h_t) + \beta_{\text{cdd}}\, \text{CDD}_t + \beta_{\text{hdd}}\, \text{HDD}_t + \epsilon_t + s_t$$

where $p_{\text{base}}(h_t)$ is the hourly base profile base_price_profile. $m(t)$ is a monthly scale factor, the month’s target mean price divided by the annual mean of the base profile, so that the monthly mean of the base profile follows price_mean_monthly. The realized monthly means are higher, because the weather adder and the scarcity component are added afterwards without renormalization. $\text{CDD}_t$ and $\text{HDD}_t$ are the cooling and heating degree excesses at that hour relative to the balance point T_BPT, entering additively with couplings in $/MWh per degree. $\epsilon_t$ is Gaussian noise whose width is the month’s coefficient of variation target_volatility_monthly times the local scaled price with its weather term added. $s_t$ is the scarcity component of Section S3.5. In the evolving model a winter morning peak is added on cold days and in the winter window, and a midday suppression term is subtracted, with the sign convention Section S3.3 states. The legacy model does not have a morning peak or a midday suppression term, and its daily peak no longer shifts with the day type.

### S3.3 Structural components on a circular clock

In the basis model the realized hourly price at hour $t$ is

$$p_t = p_{\text{base}}(t) + \sum_k A_k(y_t)\,\phi_k\big(h_t;\, \mu_k(y_t),\, \sigma_k\big) + \epsilon_t + s_t$$

where $p_{\text{base}}(t)$ is the monthly baseline price_baseline_monthly, $h_t$ is the hour of day, $y_t$ is the simulation year, $A_k$ is the amplitude of structural component $k$, $\mu_k$ its center hour, $\sigma_k$ its width, $\epsilon_t$ ordinary volatility and $s_t$ the scarcity component. This baseline is a different quantity from the hourly profile of the static model. On hot days the evening amplitude and width are larger than their base values. The morning amplitude is multiplied by the larger of the seasonal and cold-weather factors described below. The amplitudes are signed. Three components enter the sum positively; the midday suppression term enters with a negative amplitude, so it suppresses the midday price rather than raising it.

The structural components represent features (basis functions) that recur in the daily price shape. They are the evening peak, during which the module discharges; the winter morning peak; the midday suppression of price; and the late-evening shoulder, a smaller rise after the evening peak. Each is a Gaussian function of the hour of day on a circular 24-hour clock,

$$\phi_k(h; \mu_k, \sigma_k) = \exp\left[-\frac{d(h, \mu_k)^2}{2\sigma_k^2}\right]$$

with circular distance

$$d(h, \mu_k) = \min(|h - \mu_k|,\ 24 - |h - \mu_k|)$$

so that a component centered near midnight wraps smoothly rather than truncating at the day boundary.

The monthly baseline price_baseline_monthly runs from $25/MWh in March to $65/MWh in August, with the twelve baseline values listed in Table S1.

The evolving scenario starts with a $40/MWh evening peak at hour 17, a $25/MWh winter morning peak, a $5/MWh midday price reduction and a $2/MWh late-evening rise. When realized daily mean outdoor temperature exceeds hot_day_threshold = 32 degrees Celsius, the evening peak gains $15/MWh in amplitude and one hour in width. The forecast retains the base evening values. In the evolving model the dispatch audit labels apply the same threshold to the forecast daily mean outdoor temperature; the degree-day labels of Section S5.5 apply to the static model.

The winter morning peak is also controlled by a seasonal factor, and the model takes whichever of two factors is larger. One is a Gaussian in day of year centered on day winter_gate_center_doy, day 15, with a width winter_gate_width_doy of 75 days. It wraps at day 365 in the same way the hour-of-day components wrap at hour 24. The other is a term that rises in cold weather, so that a cold spell outside the winter window can produce the peak on its own. The morning peak is therefore largest in the season, or in the weather, where it is physically motivated. The two factors are never exactly zero, so a small morning peak is present on every day of the run.

### S3.4 Structural drift

The price structure changes from year to year because selected structural parameters are allowed to evolve. The evening-peak timing follows a drift that saturates,

$$\mu_{\text{eve}}(y) = \mu_0 + \Delta\mu_{\max}\left[1 - \exp(-k_\mu y)\right]$$

where $\mu_0$ is the initial evening-peak hour mu_eve_0, the maximum long-term shift is delta_mu_eve_max, and the rate of that shift is k_mu_eve. Midday suppression depth and shoulder strength follow the same functional form, each with its own amplitude and rate parameters.

The baseline drift settings are as follows. The evening peak starts at hour mu_eve_0, hour 17, and drifts as much as delta_mu_eve_max, four hours later, at a rate k_mu_eve of 0.15 per year. The midday suppression deepens by as much as delta_A_solar_max, $30/MWh, at a rate k_solar of 0.12 per year. The late-evening shoulder grows by as much as delta_A_shoulder_max, $20/MWh, at a rate k_shoulder of 0.1 per year. Three of the four components therefore evolve and the winter morning peak does not.

These values are not forecasts. They are simply choices that produce a market whose structure changes over the life of the module, parameterized so that the direction, the magnitude and the rate of each change are controlled separately.

The saturating form is a choice, not a requirement of the architecture. It provides one controllable and interpretable form of drift. Abrupt steps, reversals, oscillation and a peak that shifts between several hours can all be implemented within the same structure.

### S3.5 Volatility, scarcity and price bounds

Short-term variation enters through two separate stochastic terms, kept separate so that their effects can be isolated in matched conditions.

In the evolving model, ordinary volatility is zero-mean Gaussian,

$$\epsilon_t \sim \mathcal{N}\left(0,\ \sigma_{\text{vol}}(y_t)^2\right)$$

with a standard deviation that decays toward a positive floor rather than to zero, from sigma_vol_0, $25/MWh, toward sigma_vol_floor, $8/MWh, at a rate k_vol of 0.08 per year.

Scarcity events are infrequent positive spikes,

$$s_t = I_t X_t$$

where $I_t$ is a Bernoulli indicator, one in an hour with a spike and zero otherwise, and $X_t$ is a positive magnitude drawn as a Pareto-distributed multiplier applied to a base magnitude. This is the construction the main text describes when it says that SAGE adds positive spikes drawn from a scaled Pareto distribution. The product is added to the price rather than multiplying it.

The two price models have separate scarcity parameters. In the evolving model the hourly probability decays toward a positive floor, from p_scarcity_0, 0.015, toward p_scarcity_floor, 0.003, at a rate k_scarcity of 0.1 per year. The magnitude is drawn from a Pareto distribution of shape scarcity_pareto_shape, 1.4, applied to a base magnitude scarcity_base_mag of $80/MWh. The evolving model's spike probability does not have an hour-of-day term, so its spikes fall uniformly over the hours of the day.

In the legacy model, which is the baseline one, the hourly probability is a weight renormalized over the whole run. Before probability clipping, the expected number of spikes equals gamma_spike times the hours in the run. Probabilities above one are clipped, which can reduce that expectation. The realized count additionally varies with the random draws. Individual years differ with the temperatures they draw. The weight is the product of a temperature term and an hour-of-day term. The temperature term is exp of spike_cdd_efold_k times the hour's cooling degree-hours (the excess of that hour's temperature above the balance point, in degrees). The hour-of-day term is one plus spike_hour_amplitude times a Gaussian in the hour of day with center spike_hour_centre and width spike_hour_width.

The heating term is held at one. The static model uses pareto_shape = 1.4 and spike_base_magnitude = $100/MWh; the evolving model uses a base magnitude of $80/MWh.

The heavy tail, the property of a distribution in which very large values are far more likely than a Gaussian allows, is deliberate, and it is the reason a Gaussian residual is not used for this component.

The cited price-modeling study addresses heavy-tailed spot prices[1]. A Gaussian distribution alone does not represent the positive scarcity tail in hourly wholesale prices.

SAGE therefore models ordinary variation and positive scarcity events separately. Section S3.6 identifies the separate ERCOT record used for the price parameterization.

Rare scarcity events can contribute disproportionately to revenue. In PJM, the cold weather of January and February 2014 was probably responsible for about 38% of that year’s maximum potential arbitrage revenue for a five-hour battery[2]. During Winter Storm Uri in February 2021, real-time prices in ERCOT stayed near the $9,000/MWh cap of the time for several days[3]. Such concentration is not reliably repeatable, and it does not follow simply from the share of variable generation (generation whose output depends on the weather). In South Australia the contribution of prices above $300/MWh to the average price fell from 41% in financial year 2008 to 18% in financial year 2019, while the share of variable generation rose from below 10% to about half[4]. The contribution of scarcity therefore cannot be estimated from any single year of realized prices.

The synthetic prices are informed by day-ahead records. Forecasts determine the shared commands before the operating day, and realized prices settle the energy actually traded. The model does not include cleared bids, deviation settlements or shortfall penalties. Scarcity magnitudes are scenario choices. The fitted hour and temperature coefficients use the ERCOT day-ahead record identified in the provenance file.

Prices are clipped between price_floor and price_ceiling. The two bounds have different origins. The $5,000/MWh ceiling is the ERCOT system-wide offer cap that took effect on 1 January 2022, selected when constructing this scenario. It is held fixed throughout the simulated period. The floor, -$50/MWh, is a modeling choice and is not taken from any market’s negative price floor. Real markets do set negative floors by rule, and -50 is not one of them. The clip applies to both realized and forecast prices. The ceiling applies in both price models. The floor of -$50/MWh, price_floor, applies only in the evolving model. The static model clips at price_floor_static, which is zero in the baseline configuration.

### S3.6 Interpreting the generated static price series

Price statistics depend on the price configuration, seed and observation period. Statistics of selected trading hours also depend on the scheduler. Comparisons therefore identify the executed scenario, input hashes and observation window. The following distinctions separate properties of the price generator from properties of the module operating in it.

The static price parameterization uses the ERCOT Houston day-ahead record. Ordinary price variation and scarcity are represented separately; the parameter provenance identifies the fitted inputs and their source records.

The requested discharge block does not determine realized energy sales: incomplete charging, outages and physical limits can reduce delivery (Section S5). Any relationship between temperature and traded energy must therefore be evaluated from realized operating histories, rather than inferred from the price series alone.

In the ERCOT Houston day-ahead record from December 2010 to August 2025, the median daily price range rises from about $26/MWh in January to about $70/MWh in August. Within a single month, a day that is warmer than usual is not much more expensive and not much more volatile. The correlation between the daily anomaly of observed Houston temperature (NOAA hourly record) and the daily price anomaly is minus 0.12, and between the temperature anomaly and the daily volatility anomaly it is minus 0.05. The record therefore supports the seasonal part of the relationship between temperature and price, and not the day-to-day part.

The hourly noise in the static model is proportional to the price level, with a configured monthly volatility coefficient of 0.30. Negative values are clipped at price_floor_static. The resulting frequency of floor hours depends on the configuration and the random draw of prices.

Clipping a symmetric noise term can place hours exactly at the configured floor. This accumulation is a consequence of the generator, not a modeled market mechanism. Such hours can affect charging choices, but cheap purchase hours alone do not determine operating revenue.

Negative prices are real in some markets, but how often they occur depends on the market and on the product being priced, and the two are easy to conflate. Rai and Nunn[4] report that in South Australia, one of the regions with the highest share of variable generation in the world, prices were below zero in about 2% of five-minute dispatch intervals in financial year 2017. In July 2019 the share was about 6%. Those are real-time dispatch intervals in a market whose floor is far below zero, and this model produces hourly day-ahead prices.

The relevant product comparison is with the ERCOT day-ahead record used to declare the parameters. At the Houston load zone (LZ_HOUSTON), 3 of 129,180 hours between December 2010 and August 2025 settled below zero, about 0.002%. The static model excludes negative prices by construction. Its frequency of exactly zero prices is a separate quantity and cannot be equated with the frequency of negative prices in the record.

Whether real prices accumulate at an administrative floor is not something we can state, because the published analyses we have consulted do not report it.

Scarcity is drawn independently for each hour. Adjacent spike hours can occur, but the model does not have a state that prolongs an event. The hourly probabilities depend on weather and time of day, so clustering does not by itself establish persistence.

Persistence and hourly placement can affect both operating history and revenue. Their effects depend on the information available to the scheduler and on whether the module imports, exports or remains idle during expensive hours. The belief layer specifies that information; dispatch then uses it to set the commands.

## S4. The belief layer

Forecast prices retain the structural form of the realized prices but may include lag, bias and noise. In the baseline static model only the noise is active. That model's structure does not vary by year, so a lag does not act on anything, and its forecast does not contain a bias term. Both act only in the evolving model. This layer exists so that the consequences of operating on an outdated belief about the market can be separated from the consequences of the market changing.

For lagged structural beliefs the scheduler observes an outdated parameter vector,

$$\hat{\theta}(y) = \theta\big(\max(0,\, y - \ell)\big)$$

where $\theta(y)$ is the realized structural parameter vector and $\ell$ is the configured lag in years. Forecast prices are then

$$\hat{p}_t = p_{\text{struct}}\left(t; \hat{\theta}(y_t)\right) + b_t + \eta_t$$

with $b_t$ a persistent bias that depends on the season, $2.00/MWh in summer, minus $1.50 in winter and zero in the shoulder months, and $\eta_t$ forecast noise. The width of that noise is not constant in either price model. In the evolving model it varies with conditions, widening on hot and cold days and when the scarcity risk is elevated. In the static model it is set to forecast_skill_fraction of the volatility width computed from its own forecast weather for that hour. That is the same construction as the realized noise width, evaluated on forecast rather than realized degree-hours. Forecast error therefore grows with the price level exactly as realized volatility does, while the scheduler keeps a stated degree of skill. A fraction of 1 would give the added error the width of the market's own volatility. A fraction of 0 would remove that added error entirely without making the forecast perfect, because the realized price has volatility and spikes that the forecast does not include.

The baseline forecast_skill_fraction is 0.1766. It was retained from an earlier configuration and is a declared scenario choice, not a value fitted to forecast data.

The parameter sets only the noise the forecast adds to its own expected pattern.

Scarcity spike magnitudes are excluded from the forecast. The purpose is to isolate the effect of structural beliefs from the quite different problem of predicting rare events, and a scheduler that could foresee spikes would confound the two.

In the static model, the realized spike draws and their magnitudes do not enter the forecast. In the evolving model, scarcity probability enters through the forecast-noise scale: the noise multiplier is 2.5 while that probability exceeds half its initial value. The probability decays with elapsed time. This creates a configured transition in forecast uncertainty rather than foreknowledge of individual spikes.

The scheduler reads the noisy forecast, so a change in its variance can change the selected hours even when the noise has zero mean. Maximizing a block price or minimizing purchase cost is a nonlinear selection. This effect does not require knowledge of which future hour will contain a realized scarcity spike.

A forecast-noise transition can occur while some modules remain in service. The number exposed to it depends on the executed aging model, horizon and operating history.

The statistics of scarcity are specified by the generator, but its independent hourly event draws are excluded from the day-ahead forecast. A forecast supplied with realized spikes would receive information unavailable to the modeled operator. A model with persistent scarcity would need a corresponding belief about an ongoing episode.

One parameter, forecast_secular_lag_years, governs how out of date the scheduler's belief about the market structure is, by setting how many years the belief lags that structure. The bias and the noise width of the equation above are the layer's other parameters. The lag acts only in the evolving price model, whose daily structure changes from year to year. In the evolving model, a lag of zero gives the scheduler the structure of the current year, and the baseline lag of one year gives it the structure of the previous year. At a lag as long as the simulation the scheduler keeps the year-zero structure for the whole simulation. The code does not implement any other belief policy.

Forecast lag matters only for the case where the market structure is changing. If the structure were stationary, a lag would not change the forecast, so forecast quality and structural change should be interpreted together rather than as independent influences on performance.

Forecast and realized prices share structural and weather-related inputs, with forecast weather used where specified. Their separate noise draws do not make the resulting price series independent. The strength of their association depends on the price-model branch and configuration.

In the static model, the forecast noise width uses the monthly volatility coefficient, scaled by forecast_skill_fraction. Changing that coefficient therefore changes both market volatility and forecast error. Realized scarcity spikes are excluded from the forecast. In the evolving model, however, scarcity probability also enters the forecast noise scale, as described above. Independence from the scarcity settings cannot be assumed across both branches.

Setting forecast_skill_fraction to zero removes only the added forecast noise. It does not remove realized volatility, scarcity spikes or differences between forecast and realized weather. Their contributions to forecast error must be measured on the declared price and weather history; separate component removals need not add because absolute errors can cancel.

In the evolving model, the forecast evening peak uses the structural base amplitude and width. It omits the realized hot-day enhancement of $15/MWh and one hour in width. Forecast-noise hot and cold classification uses the forecast daily mean outdoor temperature. The scheduler's day labels also compare the forecast daily mean outdoor temperature with hot_day_threshold and cold_activation_threshold and do not change the dispatch window.

The forecast morning peak is rebuilt from its seasonal factor and forecast daily mean outdoor temperature. Its cold-weather enhancement therefore depends on the forecast temperature. The realized price retains its own dependence on realized weather.

The forecast calculations use their declared forecast inputs. This separation is checked by perturbing a realized input while preserving those forecast inputs. The daily charging calculation also treats future availability as available; realized outages enter the execution that updates the reference for the following day.

## S5. Dispatch

### S5.1 The one-block dispatch class

Each day has one contiguous charging permission interval followed by one contiguous discharge block. Charging permission begins at the selected start and ends when discharge begins. Each module stops charging at its own upper state-of-charge limit. Actual charging can therefore end earlier, and outages can interrupt it.

The daily block structure defines the dispatch class examined here. It separates commands from physical execution without reproducing the bidding rules of a particular market. It is not a claim that all storage operators use one block per day.

The dispatch window has fixed bounds dispatch_window_start and dispatch_window_end. The loader rejects a configuration in which a discharge block that begins after both the window start and the minimum charging time, counted from midnight, cannot end by the window end. The daily discharge start maximizes the sum of forecast prices over admissible blocks. Charging start times are then considered between midnight and the latest start that leaves the minimum charging time before discharge.

## S5.2 Scoring by the scheduler, and the price of degradation

For a charging start b, the selector simulates the entire day from a copy of the current state of the reference battery. Its degradation-aware objective is

$$J(b) = \sum_{h \in d} \hat{p}_h \, \hat{E}_{\text{grid,ch},h}(b) + \lambda \, \Delta \hat{q}_{\text{tot},d}(b)$$

Forecast price is in $/MWh and forecast grid charging energy is in MWh. The loss increment is the day's predicted total capacity loss on candidate b: calendar loss plus long-term cycling and break-in losses. It is expressed as a fraction of initial capacity, so both objective terms have units of $. Cost and all loss increments come from the same simulated candidate trajectory. The price rule uses the purchase-cost term alone.

Each candidate uses forecast prices and temperatures and the same start-of-day state, with unit quality and the mean rack position. Its physics includes state-of-charge bounds, efficiency loss, heat and available energy. The selected charging permission remains open until discharge begins; the reference stops drawing energy at its live upper state-of-charge limit.

Candidates that restore the reference to its upper state-of-charge limit before discharge are compared by the objective. A tolerance of $10^{-4}$ in fractional state of charge defines restoration. If every candidate fails to restore it, selection prioritizes predicted discharge energy, then pre-discharge state of charge, then the objective. A tie retains the first start encountered. The selected reference subsequently advances under realized conditions, so the following day's decision uses its actual accumulated losses and physical state.

The schedule is shared by the fleet. It is not separately optimized for each module's quality or rack temperature. Once the reference battery reaches the retirement threshold, its physical state of health is held at that threshold, fixing the associated capacity, efficiencies and state-of-charge limits. The accumulated loss states continue to advance and affect future marginal aging. This convention extends the planning reference for surviving modules; it does not delay their own retirement.

Following the revenue-based approximation of Kumtepeli et al.[5], we calibrate a fixed price for capacity loss from the reference battery's operating revenue. The accounting endpoint is retirement or the declared 25-year horizon, whichever comes first. The following relation defines the calibration target, accepted to the numerical tolerance stated below:

$$\lambda^* = \frac{R_{\text{net}}(\lambda^*; t_*)}{1 - \text{SOH}(\lambda^*; t_*)}, \qquad t_* = \min(t_{\text{retirement}}, 25 \text{ years})$$

For each evaluation, the shared schedule is rebuilt at the input price and the quality-one module at the mean rack position is executed under it. Its undiscounted net revenue divided by actual capacity loss supplies the next price in plain iteration. The relative residual is the absolute difference between these two prices divided by the larger of their absolute values. The calculation accepts a residual at or below $3 \times 10^{-4}$ and allows at most 20 evaluations. If an output repeats, subsequent evaluations bisect the interval between the last two input prices with oppositely signed residuals. At 6,100 kWh, plain iteration entered a two-cycle; evaluation six tested the midpoint, $2,654,783.9109476823 per unit fractional loss. Its revenue-to-fade ratio was $2,655,386.428508487, giving a residual of $2.269 \times 10^{-4}$. The evaluated input met the tolerance and was retained. These observations establish acceptance of that input, not the existence or absence of an exact fixed point. The calibration reference retires after 125,712 hours; the calibration does not adjust any capital cost or degradation coefficient.

Both the calibration denominator and the candidate penalty include total capacity loss. The fixed price remains a heuristic weight: minimizing this daily score does not maximize lifetime or finite-horizon net revenue. In all six calibration evaluations, adding the cycling penalty selected the same charging hour as a calendar-only penalty on every one of the 9,125 days, using the same candidate trajectories. At the accepted price, the largest within-day spread of the cycling penalty across feasible candidates was $0.0181. This is a result for the schedules tested; different operating conditions can change the selected hour.

### S5.3 Firm power

When a discharge block begins, the maximum constant power that can be sustained for the full block, the firm power, is

$$P_{\text{firm}} = \frac{E_{\text{avail}} \, \eta_{\text{dis}}}{H}$$

where $E_{\text{avail}}$ is the energy available within the current state-of-charge window, $\eta_{\text{dis}}$ is discharge efficiency, and $H$ is the block duration num_discharge_hours. Delivered power is the minimum of rated discharge power, this energy-limited power, and the power the temperature limit of Section S7.3 allows.

### S5.4 Physical realization and settlement separation

Each requested operation passes through state-of-charge, power, temperature and availability limits. Realized power determines energy, revenue and cycling exposure. Differences between commanded and delivered energy must be measured from the current trajectories, separately for charging and discharging.

The serialized export bundle retains the commanded dispatch alongside the physical trajectory and realized powers. The hourly records provide the realized operating history, while shared_schedule_audit.csv records the selected starts and the state of the reference battery. The available fields and their definitions are identified by the output schema.

Settlement uses realized grid energy and realized price. For charging, the purchase cost is the sum of imported MWh multiplied by the contemporaneous price. Discharge revenue uses exported MWh. Operating revenue is discharge revenue less purchase cost.

## S5.5 Interpreting the schedule

The price forecast alone determines the discharge start within the admissible window. The charging rule then evaluates its candidate starts using the persistent reference state. A fixed discharge duration does not imply fixed charging duration or identical realized energy every day.

A realized charging segment consists of consecutive hours with positive grid import. It need not fill the commanded permission interval, and an outage can split one permission interval into separate segments. Partial-power hours can occur through the state-of-charge or temperature limit. Counts of windows, realized segments and active hours therefore describe different quantities.

The latest admissible charging start leaves the minimum charging time before discharge. Once selected, permission continues until the discharge block starts. Actual charging stops earlier if the live upper state-of-charge limit is reached. The minimum charging time therefore does not impose a fixed duration on every realized segment.

As a module ages, its capacity and efficiencies change the energy required to restore its state of charge. Charging duration and the power in a partially filled hour can therefore change. Both purchased and delivered energy must be measured from the realized history; the commanded window alone does not fix either.

The price generator and the scheduler each label a day using cooling and heating degree-days, calculated from realized and forecast outdoor temperatures respectively. The thresholds cdd_shift_threshold and hdd_shift_threshold are both four degree-days. These audit labels do not change the dispatch window. These degree-day labels apply only in the static price model. In the evolving price model, the price generator and the scheduler instead compare the day's mean outdoor temperature with hot_day_threshold = 32 degrees Celsius, which also controls that model's evening enhancement (Section S3.3), and with cold_activation_threshold.

A mismatch between the forecast and realized day labels records a weather-forecast difference. It is not, by itself, evidence of a different dispatch command. Counts of such mismatches must identify the price and weather history and the horizon.

## S6. State of charge and efficiency

State of charge is confined to the window between SoC_min_BOL and SoC_max_BOL at beginning of life, and between SoC_min_EOL and SoC_max_EOL at end of life, with linear interpolation in state of health between them. In the baseline configuration these two windows are identical, so the usable window does not narrow with age. The parameters are retained because the capability is part of the model and other configurations use it.

Discharge efficiency fades linearly in state of health from eta_discharge_bol to eta_discharge_eol. Efficiency fade enters in three places that must be kept distinct. It reduces the energy delivered to the grid for a given energy drawn from the cells. It increases the heat generated per unit of delivered power. It increases the power the cells must supply, the battery-side power, to meet a given power at the grid connection, the grid-side power.

The chosen nominal energy is 6,100 kWh. At the 0.80 retirement threshold, its 0.90 state-of-charge window contains 4,392.0 kWh. A four-hour, 1,000 kW grid discharge requires 4,363.6 kWh from the cells at discharge efficiency 0.916667. The nominal energy is rounded upward from the 6,060.6 kWh minimum from this static calculation.

At rated grid power, the battery-side discharge rate is C/5.22 when new and C/4.03 at retirement, referenced to the usable state-of-charge window. Four-hour dispatch does not imply an exact rate of C/4 when installed energy exceeds the block's requirement.

Referenced to nominal energy instead, the same battery-side power is C/5.80 when new and C/5.59 at retirement. Referenced to all remaining energy capacity at retirement, before restricting the state-of-charge window, it is C/4.47.

The capacity denominator must accompany each rate. Nominal capacity, remaining capacity and the usable state-of-charge window give different rates for the same power.

Over service, both the decreasing capacity and the rising battery-side power needed at lower efficiency increase the rate against remaining capacity. Capacity is a supplied parameter; changing discharge duration alone does not resize the battery. The two-hour comparison retains the same hardware.

A laboratory C-rate divides electrical current by nominal charge capacity in ampere-hours. SAGE instead divides battery-side power by nominal energy in kilowatt-hours. The quantities coincide only under additional voltage and capacity assumptions. Grid power divided by nominal energy is a third quantity: 1,000/6,100 = 0.164 per hour in the baseline. The cycling model uses the daily active-hour battery-energy rate, including partial hours.

## S7. Temperature model

### S7.1 Container and rack

Cell temperature combines regulated container air, a static rack offset and operating heat. We choose a 25-degree Celsius container-air setpoint. Gräf et al.[6] report nearly constant inner-container air near 25 degrees at Herdecke (Section 3.1 of that paper). Their fitted cooling target is 23 degrees and their degradation reference temperature is 22 degrees; those are different quantities. The configured rack gradient in SAGE is 5 degrees. This installation motivates a scenario with spatial variation, without establishing an industry-wide baseline or calibrating SAGE's cell temperature.

Outdoor and container temperature spans depend on the seed and observation horizon. The container span combines attenuation of the outdoor signal with control noise. Component spans cannot be added to obtain the combined span, because their extrema need not occur in the same hour.

### S7.2 Thermal calibration

The thermal resistance coefficient $K_T$, in degrees Celsius per kW, is derived from a specified steady-state temperature rise rather than fitted to transient data,

$$K_T = \frac{\Delta T_{\text{cal}}}{P_{\text{rated}} \left( \frac{1}{\eta_{\text{ref}}} - 1 \right)}$$

with $\Delta T_{\text{cal}}$ the configured rise calibrated_temp_rise_rated, 2 degrees Celsius in the baseline configuration.

The thermal calibration is at rated grid-side power and beginning-of-life efficiency. This corresponds to C/5.22 of the usable state-of-charge window or C/5.80 of nominal energy. It does not depend on calling the discharge block four hours (Section S6).

This calibration is a lumped, system-level relationship between dissipation and cell temperature rise, used here for multi-year fleet simulation. It deliberately omits the individual heat-transfer paths and the thermal mass. A user modeling a specific enclosure or cooling architecture may set the configured rise to match it without altering any governing equation.

The quasi-steady model does not resolve warming at the start of operation or cooling after it ends. Actual cells can be cooler than the modeled steady state while warming and warmer while cooling. The net effect on cumulative aging depends on thermal response and operating history and has not been quantified here.

Residual heat can matter when charging and discharge are close together. The quasi-steady model discards that heat as soon as power changes. The magnitude and the sign of the resulting cumulative aging error are not established here. The daily separation between realized charging and discharge must be measured from the current operating history.

At rated discharge power, declining efficiency raises the modeled steady-state temperature increment from 2.0 degrees Celsius when new to 3.45 degrees at 80% state of health. The increase follows the prescribed efficiency relation. The 2.0-degree value is retained as a declared installation assumption when energy capacity is resized; the thermal model does not infer a per-cell heating change from installed energy. A change in power rating requires the efficiency and thermal assumptions to be reconsidered; duration alone does not alter the rated-power calibration.

### S7.3 Thermal derating

SAGE applies a temperature limit to both charging and discharging power. Forecast temperatures establish a discharge block's initial thermal commitment. Realized temperatures provide the hourly safety bound. For a positive thermal margin, the discharge bound is

$$P_{\text{therm}} = \frac{T_{\max} - T_{\text{amb}} - T_{\text{static}}}{K_T \left( \frac{1}{\eta_{\text{dis}}} - 1 \right)}$$

in which T_max is the cell temperature limit T_cell_max, T_amb is the container temperature and T_static is the static rack offset of Equation (8). The numerator is the temperature margin below the limit and the denominator is the steady-state temperature rise per kW of grid-side discharge power. Dispatch power is limited to the smallest of the commanded power, the stored-energy limit of Section S5.3 and this thermal limit, so the heat that operation adds is limited during extreme weather. The limit acts on operating heat alone. The model does not cool the cell, so when the container temperature and the rack offset alone exceed T_cell_max the cell temperature equals their sum, which is above the limit. Charging is limited in the same way and by a different expression. Charge heat is the grid power times one minus the charge efficiency, so the charge limit's denominator is K_T times one minus eta_charge. The discharge denominator above is K_T times one over eta_discharge minus one. The container temperature entering the value set when a discharge block begins is the maximum over the hours of the block rather than the temperature of a single hour. That makes the value deliberately conservative. The value computed for each hour, on discharge and on charge, uses the container temperature of that hour. When the container temperature and the rack offset alone reach T_cell_max, the temperature-limited power is zero and the module does not charge or discharge in that hour.

If the container-air temperature plus rack offset reaches or exceeds the configured limit, the permitted power is zero. Otherwise, the appropriate charge or discharge heating coefficient sets the bound. A block's firm-power choice does not override a tighter limit encountered during an individual hour.

The discharge counters do not measure reductions in charging power. Report charging and discharging limits separately when assessing operation near the temperature constraint. Endpoint temperatures also do not establish the maximum reached earlier in a record.

# S8. Degradation model derivations

This section specifies the complete source capacity model, its coefficients and the finite updates used under changing SAGE operating conditions. Calendar, long-term cycling and break-in losses are separate states. Their sum reduces energy capacity; the model's charge-to-energy and daily-exposure conversions are stated below.

## S8.1 Source calendar curve and coefficients

Gasper et al. (2022)[7] model capacity loss for Sony/Murata lithium iron phosphate cells using calendar and cycling data from Naumann et al.[8] and additional cycling data. SAGE retains the complete fitted capacity coefficient groups from the authors' BLAST implementation[9] at commit b093495b47dc40dd96dba865d91f553619501e94. Its calendar curve at constant temperature and state of charge is Equation (12), with time in days. The temperature T in the following coefficient functions is in kelvin and the graphite anode potential U_a is in volts.

$$q_1 = \left| b_{10} \exp\left( \frac{b_{11}\sqrt{U_{\mathrm{a}}}}{T^2} + \frac{b_{12}\sqrt{U_{\mathrm{a}}}}{T} \right) \right|$$

The amplitude coefficients $b_{10}$, $b_{11}$ and $b_{12}$ are gasper_q1_b0, gasper_q1_b1 and gasper_q1_b2 in Table S1. The shape exponent is

$$q_3 = \left| b_{30} \exp\left( \frac{b_{31}U_{\mathrm{a}}^{1/3}}{T^4} + b_{32}T^3U_{\mathrm{a}}^{1/4} + \frac{b_{33}U_{\mathrm{a}}^{1/3}}{T^3} + b_{34}T^2U_{\mathrm{a}}^{1/4} \right) \right|$$

Here $b_{30}$ through $b_{34}$ correspond to gasper_q3_b0 through gasper_q3_b4. These empirical expressions and their constants form one fitted model. Changing one coefficient can change amplitude, shape or both across the stress range; the coefficients are not independent measurements of physical mechanisms. The separate calendar_loss_scale multiplies the whole curve and is one in the baseline.

The source study describes approximately 900 days of observation, about 2.5 years. Static calendar groups span 0 to 60 degrees Celsius and 0 to 100% state of charge; these ranges do not establish every combination equally. The baseline reference retires after 14.35 years and the simulation permits records up to 25 years. Both extend the fitted time dependence far beyond the source observations. The upper limit of the saturating curve is a model property, not an observed long-term capacity limit.

The source anode mapping first converts fractional state of charge S to stoichiometry x, then computes U_a:

$$x = x_0 + (x_1 - x_0)S, \qquad U_{\mathrm{a}} = u_0 + A\exp(kx) + \sum_{j=1}^{4} a_j \tanh\left(\frac{x - c_j}{w_j}\right)$$

Table S1 maps $x_0$ and $x_1$ to gasper_anode_x0 and gasper_anode_x1. The constant $u_0$ and exponential coefficients A and k use the offset, exp_amp and exp_rate entries. Each hyperbolic-tangent term has its listed amplitude, center and width. The anode potential used here is independent of the full-cell voltage exported in Section S10. The complete fitted group is preserved; a parameter study that treats individual coefficients as statistical fit uncertainty would also need their joint uncertainty.

## S8.2 Continuation under changing stress

At each hour, the calendar calculation uses the mean of the current and previous cell temperatures and the current hour's ending state of charge. It evaluates $q_1$ and $q_3$ at those conditions. Here m_cal = calendar_loss_scale/q_f, where q_f is the module quality factor defined in Section S9. The normalized loss q_cal/m_cal is then inverted to find its virtual age on the current curve:

$$\tau_* = \frac{[2\mathrm{atanh}(q_{\mathrm{cal}}/(m_{\mathrm{cal}}q_1))]^{1/q_3}}{q_2}$$

When q_cal is below m_cal $q_1$, the next loss is Equation (12) evaluated at $\tau^* + \Delta t/24$, with $\Delta t$ in hours. This finite continuation follows the source's equivalent-exposure construction. Constant-stress increments reproduce the constant-stress curve, and changing stress preserves the accumulated loss instead of recomputing all previous exposure at the new coefficients.

If q_cal is at or above the new scaled upper limit m_cal $q_1$, SAGE keeps q_cal unchanged for that interval. This is the zero-increment convention in the paper-linked SimSES calendar implementation (DOI 10.14459/2021mp1633017)[10]. The existing loss is not reduced to the new upper limit. A later interval can resume calendar loss when its conditions admit continuation.

The source records serve distinct purposes. The BLAST commit supplies the fitted coefficient set. The archived SimSES calendar code supplies the continuation convention at and above a changed upper limit. SimSES has a different coefficient vintage and uses a derivative update below that boundary; SAGE retains the declared BLAST coefficients and finite update. This implementation is therefore identified by its equations and source hashes, not represented as an unchanged execution of either entire package.

In the accepted calibration evaluation, the calendar-law hold occurs in 938 of the planning reference's 219,000 hours, starting at hour 166,656. It does not occur in any of the actual calibration reference's 125,712 hours before retirement. In the completed four-hour fleets, it occurs in 29 of 126,098,158 module-hours (22 modules) under degradation-aware charging and 194 of 117,619,011 module-hours (51 modules) under price-only charging. An hourly-record scan did not find a decrease in calendar loss. Reconstruction from the source equations agreed with the scan for the ten modules with most hold hours in each arm, 17 and 135 hours respectively. The separate planning retirement hold keeps physical state of health at 0.80 while planning loss states continue to accumulate.

Calendar, long-term cycling and break-in states all start at zero. A finite first increment is well defined, including for an exponent below one, so the model does not use an arbitrary formation offset. Zero component scale suppresses future increments of that component. Quality divides the complete curves before their inversions and updates.

The complete calendar model replaces the earlier stress-weighted power law. The retained input names calendar_fade_at_horizon, calendar_anchor_horizon_years, beta_cal, alpha_cal, E_a_cal, t_formation_hours and SoC_ref are inactive in this mode. Table S1 records their required placeholder values, and the loader refuses changes that would otherwise appear to alter the model without changing its results.

The complete model does not have a separable calendar Arrhenius factor or constant exponent shared by all conditions. Temperature and anode potential enter both $q_1$ and $q_3$. A measured apparent temperature sensitivity of a fleet must therefore be interpreted over the actual states and histories used in that measurement.

For a constant-stress diagnostic at 25 degrees Celsius and 50% state of charge, the printed coefficients give an upper limit of approximately 0.334 and calendar loss of 0.166 after 25 years. These values come from Equation (12), including the square root in $q_1$. They are not a coupled SAGE trajectory or a prediction for an independently measured field system.

The scenario scales and module-quality factor act on complete loss curves. Changing a scenario scale alters both the reference battery and the fleet modules, so it can change the shared schedule as well as physical histories. Individual module-quality draws affect those modules under the shared schedule; they do not each trigger schedule optimization. A coupled trajectory therefore cannot generally be rescaled after execution to represent a different loss scale or quality factor.

A calendar-only control must be simulated with cycling increments disabled if the question concerns its resulting lifetime or operating history. Dividing a retirement loss by an average calendar rate measured with cycling present supplies only a constant-rate diagnostic.

## S8.3 Cycling curves and daily exposure

The long-term cycling curve at constant daily depth D and nominal-energy rate C uses cumulative equivalent-cycle exposure F and multiplier m_c = cycle_loss_scale/q_f:

$$q_{\ell}(F) = m_{\mathrm{c}}[a(D,C)F]^{\beta_{\mathrm{g}}}$$

The stress coefficient a(D,C) is Equation (16). Its full-precision values are $a_0 = -6.81260579372875 \times 10^{-6}$, $a_1 = 2.59615973160844 \times 10^{-5}$ and $a_2 = 2.11559710307295 \times 10^{-6}$; β_g = 1.12847759334355. These are the author-code values. The printed coefficient table omits the depth coefficient $a_1$, and the absolute-value convention comes from the implementation. Under changing stress, Equation (15) advances the independent long-term loss state by a finite increment.

Grid power determines electricity settlement and grid-side power limits. The efficiencies convert realized grid charging and discharging powers to energy entering and leaving the cells. SAGE uses that energy to approximate the source model's ampere-hour-based cycling exposure:

$$\Delta F_d = \frac{1}{2E_{\mathrm{nom}}} \sum_{h \in d} \left( \frac{P_{\mathrm{grid,dis},h}}{\eta_{\mathrm{dis},h}} + \eta_{\mathrm{ch},h} P_{\mathrm{grid,ch},h} \right) \Delta t$$

Both powers in this expression are nonnegative hourly-average realized powers and $\Delta t$ is one hour. A complete nominal-energy charge and discharge counts once. This definition is exported as battery_energy_efc_two_sided. It assumes that an energy-based equivalent cycle is an adequate proxy for the source's charge-based equivalent cycle; it does not integrate charge through a changing voltage curve.

Daily depth D is the maximum minus the minimum realized state of charge, including the start-of-day value. C is the arithmetic mean of the mean active-hour battery-side charge and discharge rates, each referenced to fixed nominal energy. When only one direction is active, that direction supplies C. A partial hour contributes its hourly-average power. These are the specified SAGE aggregation rules for one contiguous daily block in each direction.

Table A.I of the source paper lists static cycling depths from 1 to 100%, rates from 0.2C to 2C, and temperatures of 25 and 40 degrees Celsius. Its Data paragraph says 45 degrees for the higher cycling temperature, whereas the group table says 40; we use the explicit group table here. Average state of charge varies from 25 to 75% in the 20%-depth groups. Low SAGE rates extend below the static test range, in addition to requiring the charge-to-energy conversion.

The break-in term follows Equation (14), with $q_8 = 0.00303553871631028\ \mathrm{EFC}^{-1}$ and $q_9 = 1.43752162947637$. Its amplitude uses two skew factors. Define

$$H(x; \alpha, w) = \frac{\exp(-z^2/2)}{\sqrt{2\pi}} \left[ 1 + \operatorname{erf}\left( \frac{\alpha z}{\sqrt{2}} \right) \right], \qquad z = \frac{x - 0.5}{w}$$

$$q_7(S, D) = \left| b_7 H(S; \alpha_S, w_S) H(D; \alpha_D, w_D) \tanh(gD/2) \right|$$

The coefficients $b_7$, $\alpha_S$, $w_S$, $\alpha_D$, $w_D$ and g correspond to the six gasper_q7 entries in Table S1. The center is gasper_skew_center = 0.5. As in the source implementation, H does not have an additional 1/w prefactor. Within a day, SAGE averages $q_7$ over the hourly endpoint states of charge, using the same daily depth for each term.

Break-in advances when exposure divided by elapsed days is at least gasper_breakin_efc_per_day = 2. This follows the paper's inclusive threshold. The archived BLAST code uses more than three equivalent full cycles per day. That difference is explicit in the SAGE convention and matters for a duty that activates one threshold but not the other. Below the selected threshold, the existing break-in loss is retained.

All six calibration evaluations and all 2,000 modules in the completed four-hour fleets have zero break-in loss, measured from the component histories. Gasper et al. also omit this term in application simulations below two equivalent full cycles per day. SAGE retains it as part of the configurable source model; directed tests verify both sides of the selected threshold.

The break-in update uses its own virtual-exposure state and the current mean amplitude in Equation (13). Its inverse must remain within the current sigmoid domain; an inadmissible continuation is refused. The special calendar hold in Section S8.2 is not silently extended to break-in. Both cycling curves use the same cycle_loss_scale divided by module quality. The two curves do not include a separate temperature multiplier.

At an illustrative rate $C = 0.142$, the signed stress expression crosses zero near daily depth $D = 0.181$. Its absolute value increases again below that depth. This is an empirical feature of the selected coefficient set, not a general law of shallow cycling. Loss still requires nonzero exposure: a nonzero coefficient at $D = 0$ does not create cycling loss when throughput is zero. Daily depth, rate and exposure must be considered together when assessing an operating trajectory.

The engine requires consecutive hourly inputs grouped into complete days and at most one contiguous command block per direction. Calendar loss and physical state advance hourly; cycling loss is added at the daily endpoint. A module that retires within a day is charged for cycling exposure accumulated in that terminal partial day. The initial state, previous temperature and loss states persist between complete-day calls. Irregular multi-day duty requires a separately specified aggregation scheme.

### S8.4 Initialization and source conventions

At commissioning, state of health is one and all three loss states are zero. The initial state of charge comes from initial_soc. The previous temperature is initialized from the container temperature and module rack offset, then kept across all later boundaries. SAGE does not use an artificial age offset to represent a loss from manufacturing or storage before commissioning.

The optional legacy branches retain their own definitions for explicit comparisons. They are not used in the reported complete-model configuration. In gasper2022 cycling mode, k_cyc, beta_cyc and E_a_cyc must remain at their inactive values of zero, one and zero. Retaining these input names preserves explicit compatibility while refusing an ineffective sweep.

### S8.5 Mechanism independence and knees

The source capacity model adds calendar, long-term cycling and break-in losses. SAGE retains that decomposition and applies its fractional charge-capacity loss to energy capacity. Its efficiency-fade relation and thermal response are separate system assumptions. Resistance growth and voltage deformation belong only to the exported measurement channel and do not enter these capacity laws. The three component histories permit checks of this accounting without assigning each empirical term a unique electrochemical mechanism.

Knees are widely reported in laboratory cycling, including under fast charging. Severson et al.[11], for example, predicted the cycle life of 124 lithium iron phosphate cells from their first 100 cycles, before most of them had shown any capacity loss. Field evidence for a distinct knee in fleet-average capacity remains limited. Figgener et al. could not clearly identify capacity knees in their multi-year records of home storage systems[12]. Thingvad et al. reported apparent acceleration of capacity loss in a working fleet of electric vehicles[13]. Their analysis did not identify a formal breakpoint in fleet-average capacity. Differences in follow-up, operating conditions and replacement practices limit comparisons between field studies. Short observation periods may miss later acceleration, but they do not establish that a knee will eventually occur.

## S9. Fleet heterogeneity

Each module receives a lognormal manufacturing-quality factor. Its inverse multiplies the complete loss curves and has mean one and coefficient of variation sigma_manufacturing_quality, set to 0.02. A finite fleet need not reproduce those distribution moments exactly. The seed fleet_seed determines the draws.

The quality factor divides each whole source loss curve. A value above one reduces loss at fixed exposure and stress. The same draw applies to calendar, long-term cycling and break-in loss, making their manufacturing variation correlated by construction.

The inverse-quality distribution has mean one. This preserves the mean loss multiplier, not mean lifetime or terminal capacity in a coupled fleet. Nonlinear aging, efficiency and the execution of the shared schedule can change the operating histories as quality varies, so the resulting spread must be computed from the trajectories.

Each module is also assigned a vertical rack position drawn uniformly between zero and one, which sets its static temperature offset, the position times the rack gradient of Section S7.1 (Equation (8)). Fleet size is fleet_size, 1,000 modules in the baseline configuration, and heterogeneity is drawn from the seed fleet_seed, 43, so that a fleet is reproducible.

Rack position enters cell temperature through the static offset. Temperature changes calendar loss directly. It can also change cycling indirectly through capacity, efficiency, daily depth, throughput and service life. Quality and rack position are drawn independently, while their effects on the resulting trajectories interact.

Quality scales all three loss curves and also changes the physical trajectory through state of health. The independent draws of quality and rack position do not guarantee independent effects on final capacity or observed service life. A regression across fleet outcomes must state its response, averaging interval and treatment of censored modules.

## S10. Measurement and export model

The measured channels of the export are not the simulator’s internal state, which the export includes beside them as the truth columns. A run writes this record for every module whose index is below the parameter hourly_records_kept, 1,000 in the baseline, one compressed file per module under hourly_records beside the parameter file. Each file has the same columns as the single-module export file plus the module's index, quality factor and rack position. The cycling counter battery_energy_efc_two_sided follows Section S8.3 and does not contain a temperature weighting. The output schema is sage-ageaware-complete-gasper-v3. In the retained module files, measurement noise is seeded from measurement_noise_seed and the module index; the single-module export file uses measurement_noise_seed alone. Figures must identify which module and observation interval they display. Five exported channels have measurement noise and they do not share one noise model. State of charge, state of health and cell temperature take additive noise, a normal draw added to the true value, of standard deviations sigma_soc_meas, sigma_soh_meas and sigma_temp_meas. The first two are clipped to the interval from zero to one and the temperature is left unclipped. Current and terminal voltage take multiplicative noise instead. The true value is scaled by one plus a standard normal draw times sigma_current_meas or sigma_voltage_meas. The error on those two is therefore a fraction of the reading rather than an absolute amount. The current channel also has a per-module offset drawn once, of standard deviation current_offset_frac of the largest current in the exported record. A random walk whose hourly steps have standard deviation current_drift_step_frac of that same current is added to it, so the measured current is nonzero at rest.

The five noise draws come from the dedicated seed measurement_noise_seed, so, for a record of the same length, they are reproducible independently of the physics. The current offset and drift are not. They are drawn from a separate generator seeded by fleet_seed plus the module index, so changing the fleet seed changes the exported current channel. It changes the other four as well, through their true values and, when the module's record length changes, through the voltage noise, because the same seed sets the module's manufacturing quality and its position in the rack.

The voltage export additionally uses an open-circuit-voltage curve specified by the breakpoint pair ocv_soc_breakpoints and ocv_voltage_breakpoints, a terminal resistance terminal_r_ohms, and a latched hysteresis terminal_hysteresis_v. Aging enters the export as well. The open-circuit curve ages through lli_plateau_drop_v_at_eol and ocv_aging_soc0, and resistance grows through resistance_growth_frac_at_eol. Terminal voltage is computed from the aged curve with hysteresis and the resistance term rather than exported at a fixed value. The current is the realized grid power divided by the cell's open-circuit voltage, without any conversion from module to cell or any efficiency loss. So the product of the exported current and terminal voltage does not equal either the grid power or the battery-side power. The channel is not a closed electrical model, and an estimator that relies on power balance will find that structure rather than sensor error. The signals can test responses to their declared mathematical construction. They cannot establish the accuracy of a physical electrical estimator or of coulomb counting without a consistent charge-capacity scale.

Table S2 defines the exported fields and distinguishes modeled truth from measurements with added noise.

The open-circuit voltage curve itself deforms with age:

$$OCV_{aged}(SOC, SOH) = OCV(SOC) - k_{LLI} \frac{1 - SOH}{1 - SOH_{EOL}} w(SOC)$$

where $\mathrm{OCV(SOC)}$ is the beginning-of-life curve, interpolated from tabulated breakpoints, $k_{\mathrm{LLI}}$ is the plateau drop at end of life, applied in full when the module reaches the 0.80 retirement threshold. The weight $w(\mathrm{SOC})$ rises linearly from zero at a configurable state of charge to one at full charge, so the deformation concentrates at the top of charge. Lowering the top of charge is the direction in which loss of lithium inventory shifts a real lithium iron phosphate curve.

Resistance growth and open-circuit-voltage deformation both depend on the same state-of-health variable. Their differing shapes do not establish two independently identifiable aging mechanisms. Comparing them can test their assumed signal construction, but cannot separate lithium-inventory loss from resistance growth without additional physical information.

The configured hysteresis amplitude is 25 mV per direction, giving a 50 mV separation between branches before the resistance term. Yan et al.[14] describe hysteresis in lithium iron phosphate cells. Here the resistance is a chosen coefficient acting on current constructed from module power and cell voltage. Without a module-to-cell conversion and a consistent charge-capacity scale, it is not a measured cell resistance. These signal choices do not establish a calibrated physical electrical model.

The electrical export uses the completed physical trajectory and is not used in its calculation. It therefore does not determine scheduling or accumulated capacity loss. Checks of signal generation must remain separate from verification of physical power and energy balance.

The deformation is exactly linear in one minus the state of health. The resistance term is very nearly so, and departs from it only because the exported current is divided by the aged open-circuit voltage, which the deformation itself lowers.

Figure S1 evaluates the specified open-circuit-voltage relationship at fixed states of health. These signal examples are independent of a realized operating trajectory. The 0.70 curve illustrates the algebra below the current 0.80 service threshold; the new baseline does not operate any module to that state. A quantitative detection claim also requires specified current, measurement noise and sampling conditions.

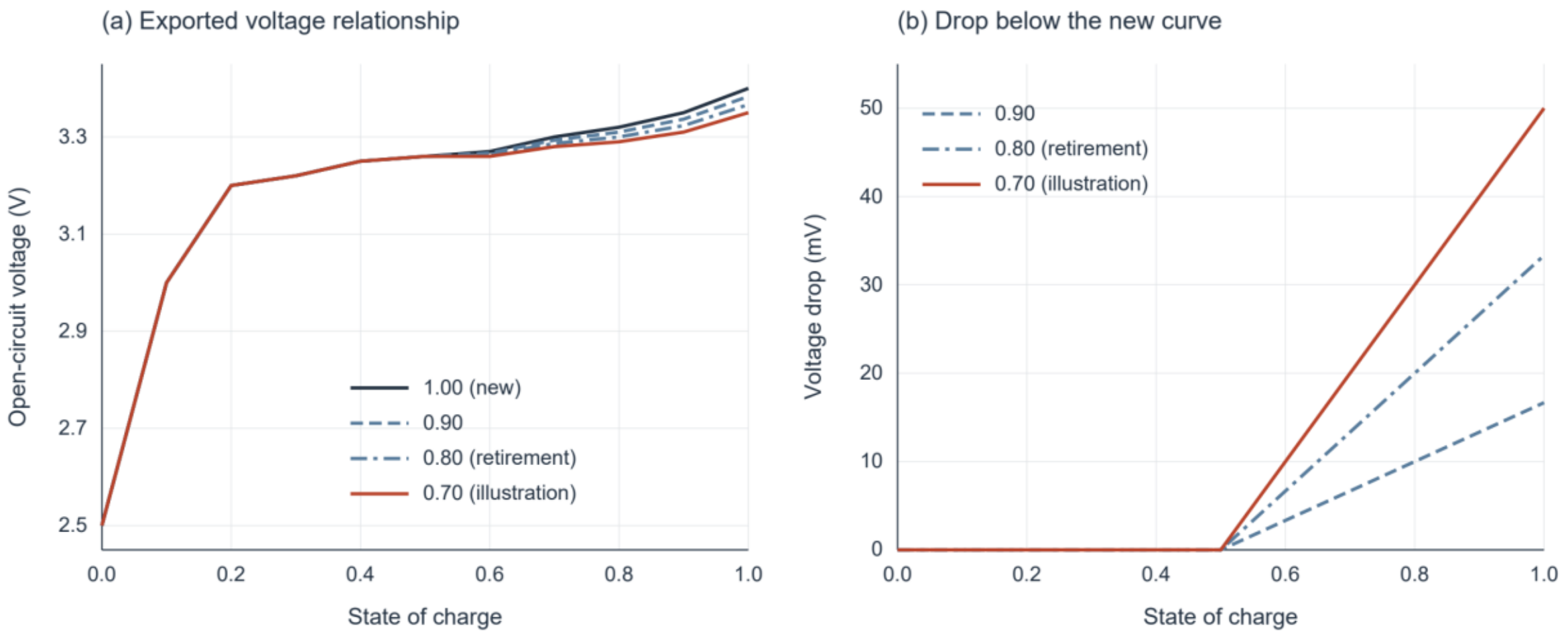

**Figure S1. The exported open-circuit-voltage relationship. (a) Curves at state of health 1.00, 0.90, 0.80 and 0.70. The current service threshold is 0.80; 0.70 is a below-threshold illustration. (b) The drop below the new curve, in millivolts. The drop is zero below state of charge 0.5 and rises linearly toward full charge. It is 33.33 mV at full charge and the current retirement threshold; algebraic extension to 0.70 gives 50 mV. Breakpoints and deformation are declared signal assumptions, not a measured electrical calibration. They affect only the exported current and voltage (main Section 2.13).**

Table S2. Hourly output fields. Truth fields are evaluation labels when testing an estimator. Inputs must be declared separately; supplying the target truth or its direct noisy copy changes the estimation problem being tested.

| Field | Units | Meaning |
| --- | --- | --- |
| t_timestamp | Time | Hour represented by the row; all model steps are one hour. |
| Price_Forecast; Price_Actual | $/MWh | Forecast supplied to the scheduler; realized settlement price. |
| Temp_Ambient; T_amb_forecast | degrees Celsius | Realized and forecast container temperatures. |
| T_outdoor; T_outdoor_forecast | degrees Celsius | Realized and forecast outdoor temperatures. |
| SOC_SAGE_Truth; SOC_Measured | fraction | Simulated state of charge and its noisy channel. |
| SoH_SAGE_Truth; SoH_Measured | fraction | Simulated energy-capacity retention and its noisy channel. |
| T_cell_SAGE_Truth; T_cell_Measured | degrees Celsius | Simulated cell temperature and its noisy channel. |

| Field | Units | Meaning |
| --- | --- | --- |
| P_dis; P_ch | kW | Realized grid-side discharge and charge power; both are nonnegative. |
| Revenue | $ | Net grid-energy revenue during the hour: realized price multiplied by exported energy minus imported energy. At negative prices, charging contributes positive revenue. |
| battery_energy_efc_two_sided | nominal energy cycles | Cumulative realized battery energy in both directions divided by twice nominal energy; not temperature weighted. |
| fec_grid_side_usable | cycles | Cumulative grid-side discharge throughput divided by usable energy when new. |
| Current_A_SAGE_Truth; Current_A_Measured | nominal A | Constructed current and its noisy channel; the physical scaling is inconsistent as explained above. |
| V_Terminal_SAGE_Truth; V_Terminal_Measured | V | Constructed cell-scale voltage and its noisy channel; not a closed electrical model. |
| q_loss_cal; q_loss_cyc_long_term; q_loss_cyc_breakin | fraction of initial capacity | Cumulative calendar, long-term cycling and break-in capacity losses. Their sum is total modeled capacity loss. |
| battery_index; quality_factor; vertical_pos | index; factors | Additional columns in each retained module file; identify the module, its quality factor and rack position. |

## S11. Sensitivity analysis design

A companion study addresses sensitivity to parameter choices and price structure. Its campaign design and Gaussian-process analysis are separate from the implementation checks and paired fleet comparisons reported here.

## S12. Reproducibility and implementation notes

The executed configuration contains 199 supplied entries, including model selectors and visualization controls. Table S1 records their values. The distribution families, hourly weather-noise independence, quasi-steady temperature relation and daily dispatch class remain structural choices. Named required inputs are checked when the configuration is loaded.

The loader derives usable energy and round-trip efficiency from configured quantities. The source coefficient functions, virtual exposures and daily stress variables are also calculated, not independent inputs. In complete calendar mode the retained k_cal quantity is zero and inactive; the old anchor-based calendar calibration is not performed.

Random draws use named seeds rather than a single global seed, so that independent parts of a run can be varied independently. The master random-number generator is seeded by random_seed, the fleet heterogeneity draw by fleet_seed, and the export noise by measurement_noise_seed. The current-sensor offset and drift, part of the export noise, use fleet_seed plus the module index. Holding the fleet seed fixed while varying the master seed changes the market history for a fixed fleet; varying the fleet seed instead gives different fleets in one market.

Revenue uses realized grid energy, cycling uses the specified battery-energy exposure, and conversion loss supplies operating heat. Candidate charging choices use the same physical transition calculation as execution, with copied reference states and forecast inputs. The economic penalty is calibrated over its stated accounting horizon and is distinct from the fitted capacity-model coefficients.

Each run records its notebook hash, parameter-file hash, effective parameter values and output schema. The effective-parameter identity distinguishes scenario overrides from the stored baseline file. These records must accompany numerical results.

## S12.1 State continuity and reproducibility

Table S3 summarizes checks of the 6,100 kWh implementation and its completed outputs. These checks do not estimate uncertainty across independent price and weather histories or establish field validity.

Table S3. Verification of the 6,100 kWh implementation and completed outputs. The pre-calibration test configuration and final calibrated fleet configuration have distinct scopes.

| Configuration | Check and sample | Result | Interpretation |
| --- | --- | --- | --- |
| 6,100 kWh pre-calibration file | Input identity, scoring, component accounting, physical limits and export compatibility | 31 checks pass. | Applies to the identified notebook and pre-calibration settings. |

| Configuration | Check and sample | Result | Interpretation |
| --- | --- | --- | --- |
| Final calibrated 6,100 kWh reference | Six evaluations, daily forecast loss sums and independent revenue reconstruction | Accepted calibration and saved outputs reconcile. | Checks the reference calculation; does not establish lifetime optimality. |
| Completed paired four-hour fleets | Module draws, full price and weather histories and selected hourly records | Pairing and output reconciliation pass; shifted controls are detected. | Checks the reported baseline and price-only outputs. |

Complete-day execution keeps the previous cell temperature and all accumulated loss states across daily and annual boundaries. These persistent states are part of the model configuration needed to reproduce a continued trajectory; resetting them would change the aging calculation.

Reproducibility establishes that the same inputs give the same outputs, and it does not say how much a reported quantity depends on which inputs were drawn.

The price and weather history is generated once per run and shared by every module in the fleet, so a fleet result depends on a single price realization however many modules it contains. Enlarging the fleet narrows the sampling uncertainty of the fleet's statistics and does not change the draw.

The simulation advances at hourly resolution with explicit calendar structure. Each simulation year is a fixed 8,760 hours. The calendar itself is Gregorian, so day-of-year reaches 366 in a leap year and month boundaries follow real dates. The evolving price model counts the years of its long-term drift in 365.25-day years. February 29 is present in the timestamps, but the simulation year is not lengthened for it, so the simulation year drifts against the calendar by about one day every four years, a cumulative shift of six days over 25 years.

The monthly_* summary arrays divide each 8,760-hour simulation year into twelve equal bins of 730 hours. These bins are not Gregorian calendar months. Statistics for named months must instead group hourly timestamps by calendar month. A comparison with a measured record must align timestamps explicitly, accounting for the difference between the fixed simulation year and the Gregorian calendar.

At commissioning, the previous cell temperature is initialized from container temperature plus the rack offset. Later daily and annual boundaries preserve the preceding cell temperature. This supports the calendar integrator's midpoint convention without introducing thermal mass.

The requested simulation length also affects reproducibility. Whole-array random draws can change the common prefix when the horizon changes, even with a fixed seed. The equal-horizon policy comparisons verify identical price and weather histories. A horizon extension must preserve the original price and weather history explicitly to remain a comparison on the same history.

### S12.2 Verification detail

The 6,100 kWh release passed 31 checks on notebook 433EE151D1EF1C3E with its pre-calibration parameter file D4D8B400D624783C. They cover input identity, total-loss candidate scoring, component sums, matched forecast and executed trajectories, physical limits, retirement and output compatibility. This test configuration is distinct from the final calibrated parameter file.

For the final calibrated 6,100 kWh file, a separate read reconciled all six calibration evaluations, the accepted price, final reference losses, retirement hour and all 9,125 daily forecast component sums. Revenue reconstructed from saved daily energies and realized hourly prices agreed to the cent; a known-answer record passed, and omitting outages failed that control. These are implementation and saved-output checks with the stated scope.

The completed four-hour fleets were checked independently from their raw saved per-module summaries, lifespan CSVs and selected hourly records. All 1,000 module identities, quality factors, rack positions and seeds matched across rules. The complete 219,000-hour price and weather histories matched, and the effective configurations differed only in charge_scheduler. The final values and totals for modules 0, 499 and 999 in each arm agreed with their hourly records, including retirement, capacity components, revenue and delivered energy. A one-module pairing shift and a one-hour shift of the price and weather history were detected by negative controls.

### S12.3 Reproducing the reported implementation

The calibrated baseline executable is identified by SHA-256 prefixes 433EE151D1EF1C3E for SAGE.ipynb and 3DAB9E4EA34F92CA for sage_params.csv. The price-only parameter file is D0CD35BDE56CF84D and differs only in charge_scheduler. The two-hour parameter file is 08DE3E24583D8584 and differs from the baseline only in num_discharge_hours. Effective-configuration hashes are 8907164C4C4A4546, 546E49CA1F742846 and F57F9D69EDA5FE79 for the baseline, price-only and two-hour arms, respectively. Full hashes accompany each run. The schema sage-ageaware-complete-gasper-v3 alone does not identify the configuration.

The internal frozen bundle is SAGE_production_6100kWh_total_loss_20260929/asus_run2/calibration/calibrated_baseline. It contains the executed notebook, parameters, provenance and calibration record. The campaign directory contains calibrate_bracketed.py, run_campaign_run2.py and run_revision.py. Calibration stops its actual reference at retirement or the declared horizon; for this baseline, retirement occurs first. The saved input price of the passing evaluation is used unchanged in the fleet arms.

The code, parameter files, provenance record, calibration record and the runner, calibration and verification scripts are archived at Zenodo (DOI 10.5281/zenodo.25431387) and maintained at https://github.com/Steve-Harris-LBL/SAGE. The archived runner, run_sage.py, is the production runner without its restriction to the production computer. A three-module run reproduces the first three modules of the degradation-aware fleet, and its expected output is included. The following command runs the degradation-aware fleet; the scenarios price and two_hour run the other two arms.

```
python run_sage.py --mode fleet --scenario baseline --out OUTPUT
```

The runner saves initialization, timing and completion records. Its outputs include fleet summaries, parameter snapshots, retained hourly records, the shared schedule audit and model metadata. CSV, compressed CSV and pickle outputs remain available. Component fields distinguish calendar loss, long-term cycling loss and break-in loss;

aggregate cycling loss is the sum of the long-term and break-in cycling losses. A completion record and the required output files establish that a run finished.

In each four-hour fleet, all 1,000 modules retire before the horizon. Main Table 5 reports their completed lifetimes. In other configurations, a module above the threshold at the horizon has an observed duration rather than an observed retirement time; its lifespan_years must be interpreted with the right_censored flag.

Preserve the effective configuration, random seeds, hashes, dependency record and completion manifest with every run. Price-only and shorter-duration comparisons must use the same declared aging formulation and identify all changed settings. The comparison arms retain the baseline capacity, seeds, horizon and calibrated degradation price. The price-only arm changes the charging rule; the two-hour arm changes discharge duration without resizing the battery or recalibrating the price. Calibration, planning and fleet trajectories have distinct roles.

### S12.4 Two-hour duration sensitivity

The two-hour arm changes only discharge duration while retaining the 6,100 kWh hardware, 1,000 kW power, degradation-aware charging, calibrated degradation price, seeds and 25-year horizon. Of 1,000 modules, 958 retire and 42 are right-censored above 80% state of health at the horizon. Median observed service life is 20.39 years, compared with 14.34 years for the paired four-hour baseline. Among the 958 pairs in which both modules retire, the two-hour module lasts 6.13 years longer on average and longer in every pair. Its mean operating revenue per observed service year is $21,808, or 58.6% of the four-hour value. These revenue totals are undiscounted and span unequal service lives.

The shorter daily duty reduces long-term cycling loss but allows more calendar loss to accumulate. At year ends 1 through 4, every two-hour module has less retained capacity than its paired four-hour module; the mean deficit ranges from 0.27 to 0.69 percentage points. At observed year ends 6 through 17, every remaining pair has more retained capacity in the two-hour arm. At retirement or the horizon, its mean losses are 19.05 calendar points and 0.939 cycling points, with zero break-in. This comparison shows why lower daily cycling does not imply higher retained capacity at every early age.

Independent checks reconcile the two-hour summaries with selected hourly records, verify all three arms' module draws and price and weather histories, and detect deliberately shifted controls. A separate scan of 180,588,283 two-hour module-hours does not find a calendar-hold hour or a decrease in calendar loss. The median remains observable because fewer than half the modules are censored; the capped 20.62-year mean mixes retirement times with horizon durations and is only a lower bound, so it is not reported as mean lifetime.

### S12.5 HVAC quality comparison

The tight-HVAC arm of Section 3.1 changes only the two container-air terms of Equation (6), container_attenuation from 0.0833 to 0.0375 and sigma_temp_noise from 0.5 to 0.225 °C (both scaled by 0.45), and keeps 100 of the 1,000 hourly records; hardware, charging rule, calibrated degradation price, seeds, prices and the 25-year horizon are those of the four-hour baseline. It ran on the production machine from the calibrated bundle, whose notebook and parameter file were verified against the calibration record before the start; the schedule, the 1,000 modules and the export took 101, 5,142 and 810 s. Container air spans 24.00 to 26.00 °C at the 0.5th and 99.5th percentiles (standard deviation 0.428 °C) against 22.78 to 27.23 °C (0.952 °C) in the baseline, and the tight arm's deviation from the setpoint equals 0.45 times the baseline's in every hour to within 0.0004 °C, so the noise draws are shared. Module draws and the shared price and weather history (prices, outdoor temperature and the forecasts of both) are identical by digest, with shifted controls detected; the scheduler's forecast noise was unchanged and the chosen charging hour differs on 84 of 9,125 days. All 1,000 modules retire. Paired differences, tight minus baseline, computed independently on both machines and agreeing to every digit: service life +0.0474 years (standard error 0.0001; 5th to 95th percentile +0.039 to +0.055; positive in all 1,000 modules), lifetime revenue +$1,662 (standard error $19; 5th to 95th percentile +$969 to +$2,832; positive in all), revenue per service year −$7.6, delivered energy +69,200 kWh; at retirement the calendar loss is lower by $1.5 \times 10^{-4}$ of initial capacity and the cycling loss higher by the

same amount. The revenue totals are undiscounted and the cooling electricity is not modeled. Four predictions registered before the run held: a longer mean life, a positive difference in more than 90% of modules, a higher mean lifetime revenue, and a mean life gain between 0.005 and 0.2 years.

### S12.6 Measured signals against true state

Figure 4 and the correlations below use per-module annual summaries read from the 1,000 hourly records of each four-hour fleet; Figure 4 plots the degradation-aware fleet. Year k of a module is hours $(k - 1) \times 8,760 + 1$ to $k \times 8,760$ of its own record; the year-end reading is the exported measured state of health at the year's last hour; the discharge-end voltage is the terminal voltage at the last discharging hour of each day, averaged over the year's days; the daily temperature rise is the day's maximum cell temperature minus the container air at that hour, averaged over the year; retirement years are excluded as partial. The true year-end state of health read this way agrees with the year-end tables and with the 730-hour bins used for Figure 3c to $2 \times 10^{-16}$. The comparison with the bins covers their fleet mean and 5th and 95th percentiles at years 1, 5 and 10. Across the 1,000 modules at ten years, the correlations with true state of health are 0.64 for the year-end reading, 1.00 for the mean of the year's readings, 0.98 for discharge-end voltage and −0.91 for temperature rise in the degradation-aware fleet. In the price-only fleet they are 0.66, 1.00, 0.98 and −0.91. The temperature rise correlates 1.00 with rack position. The standard deviation of true state of health across the fleet at ten years is 0.77 points; that of a single year-end reading about its true value is 0.97 points, the configured 1-point noise.

## S13. Code structure

The price and weather, scheduling, execution and export calculations are separate, but the scheduler uses physical and aging calculations to forecast candidate trajectories. Replacing an aging law can therefore change charging choices through the state of the reference battery as well as through the total-loss penalty. Settlement continues to use realized grid power and price.

Main Figure 1 shows the calculation sequence. The price and weather generator supplies prices, weather and forecasts. The scheduler compares reference trajectories and issues commands. The physical engine applies each module's limits and updates its state. Export code then generates measurement channels from those histories.

## S14. Model idealizations and limits

Some idealizations are parameter choices; others follow from the equations and require code changes. This section explains their consequences for interpreting the reported scenario and identifies comparisons that have not been established.

### S14.1 The price inputs

The baseline model places scarcity by hour as well as by temperature. That placement determines whether expensive hours coincide with charging or discharging.

The static scarcity process multiplies cooling-degree and hour-of-day weights and normalizes them over the requested horizon. It therefore concentrates events on hot days and in selected hours. The fraction of scarcity revenue earned must be measured from the current scheduler and realized module histories.

The value of a scarcity event depends on whether the module imports, exports or remains idle during that hour. Changing the charging rule can change that coincidence.

The static scarcity model changes event frequency with temperature but retains the same hour-of-day weighting across seasons. It does not represent seasonal movement of scarcity timing. A paired test against another placement rule would be needed to quantify the effect on degradation and revenue.

Scarcity draws are independent between hours conditional on their configured probabilities. Time-varying probabilities can nevertheless produce adjacent spikes and clustered expensive hours. The model does not contain a persistent episode state, so it cannot represent continued scarcity caused by an ongoing event.

The price model does not have an explicit day-of-week term. It cannot represent a systematic difference between weekdays and weekends in the opportunity for arbitrage.

Weekly duty statistics come from the generated daily histories rather than a separate weekly market structure.

## S14.2 The module and its retirement

The retirement threshold is a service convention coupled to installed capacity and required discharge energy. The reference source cell tests do not define that convention for every grid application. A simulated module is allowed to remain in service at the observation horizon; such a result is reported with its retained capacity and censoring flag.

The selected aging law does not have an explicit mechanism for the onset of a late-life knee. Its nonlinear curves and the changing operating history can still change the rate of loss.

At the 0.80 service threshold, a fully charged module could deliver 4,026 kWh across the configured window at the prescribed efficiency. The rated four-hour block requires 4,000 kWh. This static sufficiency calculation does not claim that every realized block is delivered in full.

The single-overbuild choice is one of the strategies the literature recognizes rather than an omission. Degradation is treated there as a lifecycle choice among initial overbuild (installing more capacity than the duty cycle requires), augmentation (adding capacity later), derating and replacement. The literature does not establish a typical overbuild fraction or augmentation interval. SAGE adopts the first of those and applies it once.

Before discharge, the engine computes the energy available above the lower state-of-charge limit and the power it could sustain for the requested duration at the current efficiency. Actual delivery also depends on temperature and availability. The margins below are arithmetic on the declared parameters, not measured discharge performance.

A stored-energy margin compares usable cell energy with grid duty divided by discharge efficiency. A grid-energy margin multiplies usable cell energy by efficiency before subtracting that duty. The two margins use different energy boundaries.

At retirement these margins are 28.4 kWh at the cells and 26.0 kWh at the grid. They follow from rounding the calculated minimum installed energy upward to 6,100 kWh.

Retirement is defined by the chosen state-of-health threshold rather than an exactly exhausted four-hour block.

Capacity, operating window, efficiency, duration and service threshold must be specified together. The 6,100 kWh scenario satisfies the static four-hour duty at the 80% service threshold. All arms retain this hardware, and fleet modules stop at their own threshold crossings.

For a fully charged module at the assumed efficiency, the selected capacity is sufficient for the commanded block at retirement. A realized shortfall can nevertheless follow incomplete charging, an outage or a temperature limit. Cause-specific discharge counters must distinguish insufficient stored energy from thermal limiting and unavailable hours. A zero count of thermally reduced discharge hours does not establish zero energy shortfall, and discharge counters do not describe charging limits.

### S14.3 Dispatch class

Charging and discharging permissions do not overlap. Each complete day has at most one contiguous command block in each direction. A fleet module can use less of a permission interval because it reaches a state-of-charge or power limit. A different duty class requires a corresponding exposure-aggregation definition.

Real fleets mix arbitrage with peak shaving, reserve provision and backup power on unrelated schedules. A study of eleven operating photovoltaic-battery hybrid plants[15] found three optimizing for wholesale market revenue, all three of them in ERCOT, the market on which the modeled prices are based. Modeling one business consistently is a stronger basis for a controlled experiment than averaging over several. So the revenue reported here is arbitrage revenue rather than a projection of what a particular plant would earn.

### S14.4 Refused configurations

The loader checks finite values, required positive scales, fractional bounds, state-of-charge windows and whether a discharge block that begins after both the window start and the minimum charging time, counted from midnight, can end by the window end.

Complete-model checks also require valid source coefficients, nonnegative component scales and the fixed inactive legacy values. The daily engine refuses nonconsecutive hours, incomplete input days and multiple command blocks in one direction. An invalid break-in sigmoid continuation is reported explicitly.

## S15. Interpreting the field comparisons

Field comparisons require aligned capacity definitions, operating histories and observation intervals. The Herdecke and home-storage records illustrate different sources of mismatch with the SAGE scenario; these records do not replay the simulated conditions.

We do not claim the Herdecke and SAGE duty cycles are equivalent, and the comparison cannot be made exact from the published record. Gräf et al.[6] state their duty cycle of 280 equivalent full cycles a year but do not define how it is counted. Their system's nominal capacity is given as 7.12 MWh and its modeled day-ahead profile as two full cycles a day, so a nominal-capacity basis is the natural reading. It is not stated, and on a different basis the comparison of cycling intensity in Section 3.3 of the main text would change. We therefore treat this as a rough comparison of operating intensity rather than as a validation with matched duty cycles.

Figgener et al.[12] report usable charge capacity relative to nominal module capacity, including the accessible battery-management-system window. SAGE reports energy capacity relative to its initial modeled value. A physical rate ratio requires those quantities and their observation intervals to be harmonized. The mean housing temperature of their lithium iron phosphate systems, read from their Figure 1f, is about 23 to 24 degrees Celsius; it is not a cell-temperature measurement and does not exclude cooler cells. Storing on-site generation for self-consumption also produces different state-of-charge histories from a scheduled arbitrage block. A field replay would require a defensible estimate of cell temperature and a comparison with the measured capacity observable. A qualifying validation of the present configuration has not been completed.

## S16. Complete equation catalog

Table S4 gives the complete battery-model equations, with symbol definitions or the main-text sections that define them. Equation numbers are shared with the main text: Table 2 and, for Equation (16), Section 2.9.2.

Table S4. Complete battery-model equations. Equations (5) to (23) retain their identifiers wherever they are cited in the main text or this Supplementary Information.

| Equation | Definition |
| --- | --- |
| $\mathrm{SOC}(t + \Delta t) = \mathrm{SOC}(t) - \frac{P_{\mathrm{grid,dis}}(t)\,\Delta t}{\eta_{\mathrm{dis}}(t)\,E_{\mathrm{cap}}(t)} + \frac{P_{\mathrm{grid,chg}}(t)\,\eta_{\mathrm{chg}}(t)\,\Delta t}{E_{\mathrm{cap}}(t)} \quad (5)$ | Equation (5) gives the state of charge as a function of time, where $P_{\mathrm{grid,dis}}$ is the power delivered to the grid during discharge. $P_{\mathrm{grid,chg}}$ is the power drawn from the grid during charge, and $\eta_{\mathrm{dis}}$ and $\eta_{\mathrm{chg}}$ are the discharge and charge efficiencies. $E_{\mathrm{cap}}$ is the module's current total energy capacity in kWh, the nominal energy multiplied by state of health, which normalizes the state of charge. |
| $T_{\mathrm{amb}}(t) = T_{\mathrm{setpoint}} + \alpha\left(T_{\mathrm{outdoor}}(t) - \overline{T_{\mathrm{outdoor}}}\right) + \varepsilon(t) \quad (6)$ | where $T_{\mathrm{setpoint}}$ is the container-air setpoint, 25 degrees Celsius in the baseline, and $\alpha$ is the fraction of the outdoor temperature deviation applied to container-air temperature, 0.0833 in the baseline. $\varepsilon(t)$ is noise representing control imprecision. Its standard deviation, the noise amplitude, is given in Table S1. Realized temperature spans depend on the seed and observation period (Section S7.1). The control noise is not sensor error: it enters the actual temperature of the cells, and therefore the aging, rather than only the temperature the operator reads. Setting $\alpha$ to zero removes the attenuated outdoor signal and leaves control imprecision, the rack offset and operating heat in place. Setting the noise amplitude to zero removes control imprecision only. A larger noise amplitude models noisier control rather than less cooling capacity. |

| Equation | Definition |
| --- | --- |
| $T_{\text{cell}}(t) = T_{\text{amb}}(t) + \Delta T_{\text{static}} + \Delta T_{\text{oper}}(t) \qquad (7)$ | Symbols are defined in main-text Section 2.8. |
| $\Delta T_{\text{static}} = g \, \Delta T_{\text{gradient}} \qquad (8)$ | where $g$ is vertical position within the rack, 0 at the bottom and 1 at the top, and $\Delta T_{\text{gradient}}$ is the total temperature difference between bottom and top. With a configured gradient of 5 degrees Celsius, a module at the top operates 5 degrees warmer than a module at the bottom, and a module at mid-height operates 2.5 degrees warmer. |
| $\Delta T_{\text{oper}}(t) = K_T \, P_{\text{heat}}(t) \qquad (9)$ | Symbols are defined in main-text Section 2.8.2. |
| $P_{\text{heat}}(t) = P_{\text{grid,dis}}(t) \left[ \frac{1}{\eta_{\text{dis}}(t)} - 1 \right] + P_{\text{grid,chg}}(t) \left[ 1 - \eta_{\text{chg}}(t) \right] \qquad (10)$ | Symbols are defined in main-text Section 2.8.2. |
| $\text{SOH}(t) = 1 - Q_{\text{loss,cal}}(t) - Q_{\text{loss,cyc}}(t) \qquad (11)$ | Total cycling loss is the sum of long-term and break-in states. Calendar loss advances hourly and cycling at the daily endpoint, including a final partial day. Fleet modules retire at their own threshold crossings; only the reference battery is held at retirement values. |
| $q_{\text{cal}}(\tau) = m_{\text{cal}} q_1 \tanh \left[ \frac{(q_2 \tau)^{q_3}}{2} \right] \qquad (12)$ | The constant-stress calendar curve uses time τ in days and m_cal = calendar_loss_scale/q_f. Temperature and anode potential determine $q_1$ and $q_3$ through Section S8.1; $q_2$ has units of inverse days. |
| $x_* = f_\theta^{-1}(q/m), \qquad q^+ = m f_\theta(x_* + \Delta x) \qquad (13)$ | The finite continuation preserves the existing loss q on the current source curve fθ, then adds exposure Δx. The calendar boundary convention is specified in Section S8.2. |

| Equation | Definition |
| --- | --- |
| $q_{\mathrm{b}}(F) = m_{\mathrm{c}} q_7 \tanh\left[\frac{(q_8 F)^{q_9}}{2}\right] \quad (14)$ | The break-in curve uses m_c = cycle_loss_scale/q_f, source amplitude $q_7$ and source shape $q_8$, $q_9$, numbered as in the source authors' implementation ($q_4$, $q_5$ and $q_6$ in their paper). Its daily gate and amplitude averaging are defined in Section S8.3. |
| $q_{\ell}^{+} = \left[q_{\ell}^{1/\beta_{\mathrm{g}}} + m_{\mathrm{c}}^{1/\beta_{\mathrm{g}}} a(D,C)\Delta F\right]^{\beta_{\mathrm{g}}} \quad (15)$ | The long-term update advances loss $q\ell$ with daily exposure $\Delta F$ and current depth D and rate C. Quality divides the entire curve through m_c. Both cycling components use this multiplier. |
| $a(D,C) = \lvert a_0 + a_1 D + a_2 \exp(D^2 C^3) \rvert \quad (16)$ | All coefficients are listed at source precision in Table S1. Daily depth and nominal-energy rate are extracted as stated in Section S8.3. The fitted absolute value is preserved and a separate cycling Arrhenius factor is not added. |
| $\eta_{\mathrm{dis}}(t) = \eta_{\mathrm{dis,BOL}} - \left(\eta_{\mathrm{dis,BOL}} - \eta_{\mathrm{dis,EOL}}\right) \frac{1 - \mathrm{SOH}(t)}{1 - \mathrm{SOH}_{\mathrm{EOL}}} \quad (17)$ | Symbols are defined in main-text Section 2.10. |
| $qfactor = exp(s^2/2 + s \cdot z),\ s^2 = ln(1 + \sigma qual^2),\ z \sim N(0,1) \quad (18)$ | Symbols are defined in main-text Section 2.12.1; qfactor is the q_f of Equations (12) and (14). |
| $g \sim \mathcal{U}(0, 1) \quad (19)$ | Symbols are defined in main-text Section 2.12.2. |
| $\mathrm{SOC}_{\mathrm{meas}}(t) = \mathrm{clip}(\mathrm{SOC}_{\mathrm{true}}(t) + \varepsilon_{\mathrm{SOC}}, 0, 1) \quad (20)$ | Symbols are defined in main-text Section 2.13. |
| $\mathrm{SOH}_{\mathrm{meas}}(t) = \mathrm{clip}(\mathrm{SOH}_{\mathrm{true}}(t) + \varepsilon_{\mathrm{SOH}}, 0, 1) \quad (21)$ | Symbols are defined in main-text Section 2.13. |

| Equation | Definition |
| --- | --- |
| $T_{\text{cell,meas}}(t) \; = \; T_{\text{cell,true}}(t) + \varepsilon_T \quad (22)$ | where $\varepsilon_{\text{SOC}} \sim \mathcal{N}(0, \sigma^2_{\text{SOC}})$, $\varepsilon_{\text{SOH}} \sim \mathcal{N}(0, \sigma^2_{\text{SOH}})$, and $\varepsilon_T \sim \mathcal{N}(0, \sigma^2_T)$. State of charge and state of health are clipped to the interval from 0 to 1 because values outside it are physically meaningless; temperature does not require clipping. Baseline noise levels of $\sigma_{\text{SOC}} = 0.02$, $\sigma_{\text{SOH}} = 0.01$, and $\sigma_T = 0.5$ degrees Celsius are assumed values chosen as plausible for commercial battery management systems; the provenance record does not cite a measurement as their source. |
| $V_{term}(t) \; = \; OCV_{aged}(SOC, SOH) + h\, s(t) - I(t)R_0[1 + r_{EOL} \frac{1-SOH}{1-SOH_{EOL}}] \quad (23)$ | The hysteresis amplitude h is per direction. Its branch s(t) is −1 during and after discharge, +1 during and after charge, and is held during rest; initially it is zero. $R_0$ is the beginning-of-life resistance. The fraction $r_{EOL}$ sets its growth at the retirement threshold $SOH_{EOL}$. Current is positive on discharge. The current is the module's grid power divided by the cell's open-circuit voltage, without a conversion from module to cell (main-text Section 2.13 and Section S10). |

# Funding

This material is based upon work supported by the U.S. Department of Energy, Office of Electricity (OE), Energy Storage Division.